\documentclass[aps,pra,reprint,amsmath,amssymb,floatfix,superscriptaddress,longbibliography]{revtex4-2}

\usepackage{graphicx}
\usepackage{bm}
\usepackage{amsthm}
\usepackage[colorlinks=true,linkcolor=blue,citecolor=blue,urlcolor=blue]{hyperref}

\newcommand{\rr}{\mathbf r}
\newcommand{\kk}{\mathbf k}
\newcommand{\Lz}{\hat L_z}
\newcommand{\Dens}{\mathcal D}
\newcommand{\Rtwo}{\mathbb R^2}
\newcommand{\dd}{\mathrm d}
\newcommand{\intR}{\int_{\Rtwo}}
\newcommand{\Etf}{\mathcal E_{\rm TF}}
\newtheorem{lemma}{Lemma}
\newtheorem{proposition}{Proposition}
\newtheorem{estimate}{Estimate}
\newtheorem{fact}{Fact}
\newtheorem{corollary}{Corollary}

\begin{document}
	
	\title{Critical rotation as a dimensional reduction for a self-bound Bose gas with $1/r$ attraction}
	
	\author{Bao-Duy Le}
	\email{24130012@student.hcmus.edu.vn}
	\affiliation{Faculty of Physics and Engineering Physics, University of Science, Ho Chi Minh City, Vietnam}
	\affiliation{Vietnam National University, Ho Chi Minh City, Vietnam}
	\author{Dinh-Thi Nguyen}
	\email{ndthi@hcmus.edu.vn}
	\affiliation{Faculty of Mathematics and Computer Science, University of Science, Ho Chi Minh City, Vietnam}
	\affiliation{Vietnam National University, Ho Chi Minh City, Vietnam}
	
	\date{December 31, 2026}
	
	\begin{abstract}
		A Bose gas with contact repulsion $\beta_2$ and a $1/r$ attraction $G_C$, in a harmonic trap that rotates at its
		radial frequency $\omega_\perp$, has a single interaction energy scale $\Lambda=G_C^2/\beta_2$ and is bound for every $G_C>0$.
		In the trap at rest such a gas is two dimensional only if $\Lambda\ll\omega_z$ and $\beta_2\ll\pi\omega_z^2$, where the axial
		frequency $\omega_z$ is in units of $\omega_\perp$ and energies are in units of $\hbar\omega_\perp$.  At critical rotation the centrifugal force cancels the radial trap and the
		second condition drops out, as for a free droplet.  What the rotation adds is the Landau gap: the lowest Landau level times the axial
		ground state lies $\Delta=\min(2,\omega_z)$ below the rest of the one-body spectrum.  We bound the weight outside this manifold
		by a quantity of order $\Lambda/\Delta$, however large $\beta_2$ is; the bound involves one function computed numerically.
		In three-dimensional Gross--Pitaevskii--Newton solutions with $\Lambda\le1$, $\beta_2\le400$, and $\omega_z\ge2.5$ this weight is
		below $2\%$, and its axial part agrees to within $15\%$ with that of a free droplet.  The ratio $\gamma=G_C/\beta_2$ sets the radius of the
		cloud and, when it is small, the number of its vortices.  The last vortex leaves when its energy reaches $\hbar\omega_\perp$, in the plane at
		$\Lambda_c\simeq0.076\,\beta_2/\ln(0.96\,\beta_2^{1/2})$.  Nonrotating droplets leave the plane once
		$\Lambda\sim\omega_z$, and we derive the leading corrections to their energy.
	\end{abstract}
	
	\maketitle
	
	\section{Introduction}
	
	When is a rotating, self-bound Bose gas two dimensional?  For a trapped repulsive gas the answer
	is set by the axial confinement: the quasi-two-dimensional reduction requires the axial level
	spacing to exceed the chemical potential~\cite{PetrovHolzmannShlyapnikov2000,Gorlitz2001}.  A planar cloud at rest in the
	trap, with contact coupling $\beta_2$, has the chemical potential $(\beta_2/\pi)^{1/2}\hbar\omega_\perp$ in the
	Thomas--Fermi (TF) limit, so the reduction requires $\beta_2\ll\pi(\omega_z/\omega_\perp)^2$.
	Rotation relaxes this condition: the centrifugal force opposes the radial trap, the cloud spreads, and its
	chemical potential falls.  Condensates rotating above $0.99\,\omega_\perp$ were brought close to the
	two-dimensional regime in this way~\cite{Schweikhard2004}.  For a repulsive gas near critical rotation the
	restriction to the lowest Landau level (LLL) and the axial ground state has been derived from the
	three-dimensional many-body Hamiltonian~\cite{LewinSeiringer2009}, and the Gross--Pitaevskii functional
	within that level has been justified~\cite{LiebSeiringerYngvason2009}.
	
	We study a gas bound by a $1/r$ attraction of strength $G_C$ in a trap that rotates at its radial frequency
	$\omega_\perp$.  Its interaction energy per particle is of order $\Lambda=G_C^2/\beta_2$ in units of $\hbar\omega_\perp$, and its radius is of
	order $1/\gamma$, with $\gamma=G_C/\beta_2$, in units of the radial oscillator length.  In the trap at rest the attraction and the trap both compress the gas, which is two dimensional
	only if $\Lambda\ll\omega_z/\omega_\perp$ and $\beta_2\ll\pi(\omega_z/\omega_\perp)^2$.  At critical rotation the
	centrifugal force cancels the trap, and the second condition drops out.  What remains is the condition of a free
	droplet, which has neither trap nor rotation: at a given $\Lambda\ll\omega_z/\omega_\perp$ the gas stays two dimensional however large $\beta_2$ is.  What the rotation
	adds is the Landau gap.  The lowest one-body manifold, the infinitely degenerate LLL times the axial ground state, lies
	$\Delta=\min(2,\omega_z/\omega_\perp)$ below the rest of the spectrum, so for $\Lambda\ll\Delta$ the in-plane motion
	is frozen as well, and the condensate wave function is an analytic function of $x+iy$ times a Gaussian.
	
	Rapidly rotating Bose gases connect superfluid vortex physics with Landau-level
	physics~\cite{AboShaeer2001,Cooper2008,Fetter2009,PitaevskiiStringari2016}.  Exactly at
	$\Omega=\omega_\perp$ the LLL is dispersionless, and a repulsive condensate spreads without
	bound~\cite{Ho2001,CooperKomineasRead2004,AftalionBlancNier2006PRA,AftalionBlancNier2006}.  A
	long-range attraction can restore binding.  Laser-induced dipole forces were proposed as a route
	to a gravitylike $1/r$ interaction~\cite{ODell2000,Giovanazzi2001}, which can hold a condensate together without a
	trap~\cite{Papadopoulos2007}.  For condensates bound in this way, Ghosh estimated the critical angular velocity of a
	vortex~\cite{Ghosh2002}, Kele\c{s}, Sevin\c{c}li, and Tanatar studied ground states, vortices, and collective modes in two
	dimensions~\cite{Keles2008}, and Zhao \emph{et al.}\ found stable three-dimensional vortex droplets with winding numbers as large
	as six~\cite{Zhao2025}.  Beyond-mean-field quantum
	droplets~\cite{Petrov2015,FerrierBarbut2016,Cabrera2018} and rotating or vortex
	droplets~\cite{Li2018,Nikolaou2024} are related self-bound states; vortex lattices at or
	near $\Omega=\omega_\perp$ were found for two-dimensional droplets bound by the
	Lee--Huang--Yang energy~\cite{Yogurt2023,GuCui2023,Nikolaou2024}, where the binding is local and
	the calculations start from a two-dimensional functional.  Droplets and droplet arrays in the LLL of a rapidly rotating condensate with contact interactions alone have been
	studied within the Gross--Pitaevskii equation as well~\cite{CaoSun2026,LiuSun2026}.
	
	Rotating self-gravitating condensates have been studied as models of ultralight dark matter.  Kain and Ling solved the TF problem
	of a single axisymmetric vortex in the polytrope of index one~\cite{KainLing2010}, and Rindler-Daller and Shapiro
	determined when vortex formation is energetically favored in rotating halos~\cite{RindlerDallerShapiro2012}.  Brax and Valageas
	found in two-dimensional simulations that a rotating soliton threaded by a regular lattice of
	dilute vortices forms from random initial conditions; the lattice rotates
	as a solid body, whose centrifugal term deforms the static profile and caps the rotation
	rate~\cite{BraxValageas2025}.  Their planar gravity is the logarithmic kernel of the
	two-dimensional Poisson equation, for which the TF profile is the Bessel function $J_0$; for the
	thin-sheet $1/r$ kernel considered here that profile is not the minimizer (Appendix~\ref{app:solver}).
	None of these works has an external trap, and none reaches the regime in which vortex cores fill
	the unit cell.  Here the trap rotating at $\Omega=\omega_\perp$ cancels the centrifugal term
	exactly, so the coarse-grained envelope is the nonrotating self-bound profile with a contact
	factor $b$, and the dense-core value $b\simeq b_A$ is reached in the LLL.
	
	No laboratory scheme yet produces a $1/r$ attraction that is long ranged on the scale of a
	vortex-rich droplet: the optically induced kernel is $1/r$ only within its near zone.  We therefore treat the kernel as a
	model and keep track of what depends on it (Sec.~\ref{sec:experiment}).  Without trap and
	rotation, the three-dimensional functional is the Gross--Pitaevskii--Newton model of self-gravitating
	condensates with short-range interactions~\cite{Chavanis2011}, a Choquard (Schr\"odinger--Newton)
	problem~\cite{Lieb1977,MorozVanSchaftingen2017}.
	
	For the planar model at critical rotation two limits are available.  In the LLL the magnetic
	kinetic energy is frozen at its zero-point value and vortex cores fill the cell, so the
	coarse-grained contact energy carries the Abrikosov factor
	$b_A$~\cite{Abrikosov1957,AftalionBlanc2006,NguyenRougerie2022,NguyenRougerie2025}.  In the TF limit of Bru,
	Correggi, Pickl, and Yngvason~\cite{BruCorreggiPicklYngvason2008}, the kinetic and magnetic
	energies are both of lower order and the energy is a functional of the density alone.  The two
	limits share one TF functional and differ only by the contact factor $b$.
	The planar model itself rests on the quasi-two-dimensional reduction~\cite{SchneeYngvason2007},
	$\hbar\omega_z\gg|\mu|=2e_0\Lambda/b$, which the compact droplets of the TF regime, with
	$|\mu|$ of several hundred $\hbar\omega_\perp$, violate for any realistic aspect ratio.  The
	two- and three-dimensional TF problems are, moreover, of different type: with a
	$1/r$ kernel the three-dimensional problem is local and gives the Lane--Emden droplet of index
	$1$~\cite{Chavanis2011,Chandrasekhar1939}, whereas the planar one is nonlocal and has no known closed
	form.  What happens between them has not been worked out.
	
	This paper answers these questions within mean-field theory.  The Landau-level structure of the critical-speed problem,
	the Lane--Emden droplet, and the Caffarelli--Silvestre extension are known, and we state them as Facts with references.
	The results are the following.
	(i)~At critical rotation, as for a free droplet, the condition for a two-dimensional gas is $\Lambda\ll\omega_z$.
	The weight outside the axial ground state $\chi_0$ is bounded by a quantity of order $\Lambda/\omega_z$ and the weight outside
	${\rm LLL}\otimes\chi_0$ by one of order $\Lambda/\Delta$ (Proposition~\ref{prop:uncond}).  The bounds contain one function that we
	compute numerically.  At fixed $\Lambda$ they stay finite as $\beta_2\to\infty$, because LLL states with a self-generated envelope reach the Abrikosov
	contact factor $b_A$ (Lemma~\ref{lem:recovery} and Corollary~\ref{cor:uniform}).  The computed three-dimensional states lie one to two orders of magnitude
	below them.  Free droplets have $0.85$--$1.09$ times their axial weight, a gas at rest in the same trap $6$--$68$ times
	(Sec.~\ref{sec:protect}).
	(ii)~For nonrotating droplets the planar half Laplacian is the exterior field of a sheet, and the
	thickness corrections to the planar TF energy follow to second order,
	$1-2\sqrt{2\pi}\,\eta+C_\eta\eta^2$ with $C_\eta=8\pi+c_\eta=40.37$; an exact frozen-axis computation
	reproduces the expansion to $4\times10^{-4}$ at $\eta=0.01$ (Sec.~\ref{sec:localfrac}).
	(iii)~Axial saturation leads to a second fractional plasma problem, with exponent $\frac32$ and
	constant $e_{3/2}=3.45281$, whose window of validity opens only as $\beta_2^{1/5}$
	(Sec.~\ref{sec:limits}).  Axisymmetric and three-dimensional solutions confirm the expansion of (ii) and follow the crossover
	from there through axial saturation to the sphere (Sec.~\ref{sec:dimresults}).
	(iv)~The size of the vortex cores is set by $\Lambda$ and, when $\gamma$ is small, the number of vortices by $\gamma$ [Fig.~\ref{fig:map}(a)].  At fixed $\gamma$, when
	atoms are added, their number decreases slowly, because the energy of a vortex grows with the logarithm of $\beta_2$.  The last vortex leaves the droplet when
	this energy reaches $\hbar\omega_\perp$.  In the plane this gives $\Lambda_c\simeq0.076\,\beta_2/\ln(0.96\,\beta_2^{1/2})$, which differs from the computed
	crossing of the single-vortex and vortex-free states by $12\%$ at $\beta_2=100$ and by $1.2\%$ at $\beta_2=1600$ (Sec.~\ref{sec:exchange}).  In three dimensions, for $\omega_z$ between $20$ and $200$, the finite thickness of
	the attraction raises $\Lambda_c$ and the relaxation of the axial state lowers it (Sec.~\ref{sec:exchangeshift}).  At $\beta_2=100$ both states keep more than $99.5\%$ of
	their weight in $\chi_0$, and the exchange is a change of in-plane structure, not of dimension.
	
	Section~\ref{sec:model} sets up the three-dimensional functional, its planar form at critical
	rotation, and the map of regimes (Fig.~\ref{fig:map}).  Section~\ref{sec:tf} treats the planar
	problem: the Landau threshold, the TF limit and its universal constant, and tests
	against the full Gross--Pitaevskii equation (GPE) in the LLL and for vortex-free droplets.  Section~\ref{sec:protect} proves the weight bounds and compares the rotating gas with the gas at rest in the trap and with the
	free droplet.  Section~\ref{sec:dimred} follows the
	nonrotating droplet from the
	sheet to the Lane--Emden sphere, and Sec.~\ref{sec:exchangesec} treats the exchange of the two branches, at which the last vortex
	leaves.  Section~\ref{sec:experiment} discusses experimental conditions.  The numerical
	methods are collected in Appendix~\ref{app:numerics} and the appendixes that follow it.
	
	\section{Model, scales, and regimes}
	\label{sec:model}
	
	\subsection{Planar functional at critical rotation}
	\label{sec:planarfunc}
	
	\begin{figure*}[t]
		\centering
		\includegraphics[width=0.95\textwidth]{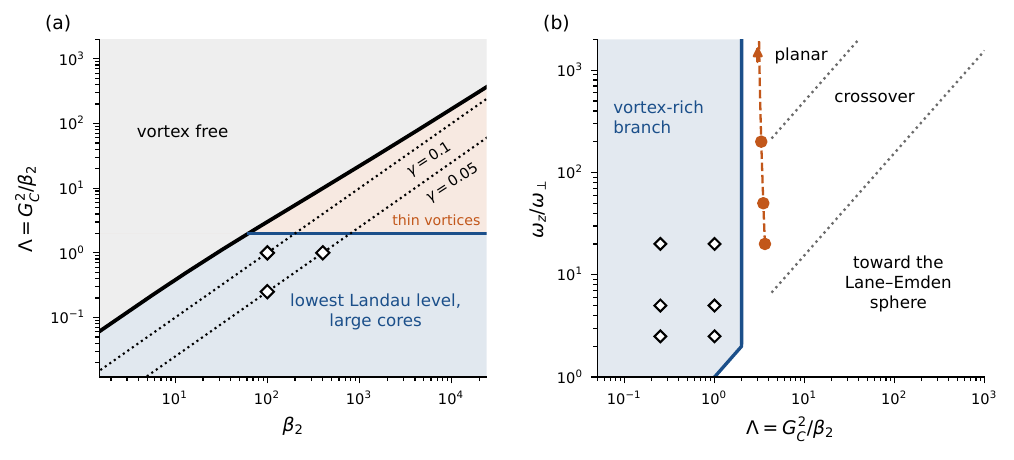}
		\caption{(a)~Planar gas at critical rotation.  Thick line: computed exchange of the single-vortex and vortex-free states, $\Lambda_c(\beta_2)$ (Sec.~\ref{sec:exchangesec});
			horizontal line: Landau gap, $\Lambda=2$; dotted lines: constant $\gamma$, along which the gas moves when atoms are added at fixed interaction
			strengths.  Diamonds: couplings of the three-dimensional states of Table~\ref{tab:corollary}.
			(b)~Regimes at $\beta_2=100$.  Shaded: the vortex-rich branch, protected by the gap of
			${\rm LLL}\otimes\chi_0$ for $\Lambda<\Delta=\min(2,\omega_z)$ (solid line, Sec.~\ref{sec:protect}); open
			diamonds are the three-dimensional states of Table~\ref{tab:corollary} at this $\beta_2$.  Circles: exchange
			between the single-vortex state and the compact droplet from three-dimensional GPE solutions; arrow: its planar
			value, $\Lambda_c=3.02$; dashed: interpolation in $\omega_z^{-1/2}$ through these four values
			(Sec.~\ref{sec:exchangeshift}).  The labels to the right of the exchange refer to the energy of the
			compact droplet: it is within $6\%$ of the planar value above the upper dotted line,
			$\theta=\Lambda/\omega_z=0.02$, and turns toward that of the Lane--Emden sphere below the lower one,
			$\theta=\theta_{\times\times}$ (Sec.~\ref{sec:dimred}).  Its weight outside the axial ground state
			is $0.9\%$ at $\theta=0.4$ and $2\%$ at $\theta=1$.}
		\label{fig:map}
	\end{figure*}
	
	We use oscillator units, $\hbar=m=\omega_\perp=1$, so lengths are in
	$a_\perp=(\hbar/m\omega_\perp)^{1/2}$ and energies in $\hbar\omega_\perp$.  Points of the plane
	are $\rr=(x,y)\in\Rtwo$, $r=|\rr|$, and every integral without further indication is over
	$\Rtwo$ with the Lebesgue measure $\dd\rr$.  The condensate wave function
	$\psi:\Rtwo\to\mathbb C$ is normalized, $\intR|\psi(\rr)|^2\dd\rr=1$, and has density
	$n(\rr)=|\psi(\rr)|^2$.  The rotating-frame energy per particle
	is~\cite{LiebSeiringer2006,AftalionBlanc2008,BaoCai2013}
	\begin{align}
		E_\Omega[\psi]={}&\intR\Big[\tfrac12|\nabla\psi|^2+\tfrac12r^2|\psi|^2\Big]\dd\rr
		-\Omega\intR\psi^*\Lz\psi\,\dd\rr\nonumber\\
		&+\frac{\beta_2}{2}\intR|\psi|^4\dd\rr-\frac{G_C}{2}\Dens[n],
		\label{eq:functional}
	\end{align}
	with $\Lz=-i(x\partial_y-y\partial_x)$, contact coupling $\beta_2>0$, attraction $G_C\ge0$, the
	attractive potential and self-energy
	\begin{equation}
		\Phi[n](\rr)=\intR\frac{n(\rr')}{|\rr-\rr'|}\,\dd\rr',\quad
		\Dens[n]=\intR n(\rr)\,\Phi[n](\rr)\,\dd\rr,
		\label{eq:Dens}
	\end{equation}
	and angular momentum $\langle L_z\rangle=\intR\psi^*\Lz\psi\,\dd\rr$.  The planar $1/|\rr|$
	kernel is the thin-disk limit of the three-dimensional Newton interaction
	(Appendix~\ref{app:q2d}).  Two combinations of the couplings recur, an inverse length $\gamma$
	and an energy $\Lambda$:
	\begin{equation}
		\gamma=\frac{G_C}{\beta_2},\qquad
		\Lambda=\frac{G_C^2}{\beta_2}=\beta_2\gamma^2.
		\label{eq:Lambda}
	\end{equation}
	
	At $\Omega=1$, with vector potential $\mathbf A(\rr)=(-y,x)$, i.e.\ a uniform field
	$B=\nabla\times\mathbf A=2$,
	\begin{align}
		E_1[\psi]&=K_A[\psi]+\frac{\beta_2}{2}\intR|\psi|^4\dd\rr-\frac{G_C}{2}\Dens[n],
		\label{eq:magneticE}\\
		K_A[\psi]&=\frac12\intR|(-i\nabla-\mathbf A)\psi|^2\dd\rr\nonumber\\
		&=\intR\Big[\tfrac12|\nabla\psi|^2+\tfrac12r^2|\psi|^2\Big]\dd\rr-\langle L_z\rangle .
		\label{eq:KA}
	\end{align}
	The second line, obtained by expanding the square, shows that $K_A$ contains the full trap
	energy and that only the rotation term $-\langle L_z\rangle$ can cancel it.  This is the
	harmonic, critical-speed counterpart of the combination $V-\frac14\Omega^2r^2$ in
	Ref.~\cite{BruCorreggiPicklYngvason2008}.
	
	The spectrum of the operator in $K_A$ consists of the Landau levels $2j+1$,
	$j=0,1,\dots$~\cite{Ho2001,Fetter2009,AftalionBlancNier2006}, so
	\begin{equation}
		K_A[\psi]\ge1,\qquad\text{with equality if and only if }\psi\in{\rm LLL}.
		\label{eq:landau}
	\end{equation}
	We denote by $P_{\rm LLL}$ the orthogonal projector onto the LLL.  The free-cloud threshold is
	$E=1$, and we measure all energies from it, $E_{\rm bind}=E_1-1$; the Landau excess
	$K_A[\psi]-1\ge0$ is the magnetic-kinetic energy above the LLL.  Writing $\psi=\sqrt n\,e^{iS}$
	away from vortex cores,
	\begin{equation}
		K_A[\psi]=\frac12\intR|\nabla\sqrt n|^2\dd\rr+\frac12\intR n\,|\nabla S-\mathbf A|^2\dd\rr .
		\label{eq:madelung}
	\end{equation}
	The first term is the quantum pressure.  For a vortex-free real state ($S=0$) the second term
	equals $\frac12\intR r^2n\,\dd\rr$, since $|\mathbf A|=r$: the trap energy is fully present.  A
	rotating state can cancel the mismatch $\nabla S-\mathbf A$ only on average, through a vortex
	lattice of density $B/2\pi=1/\pi$; in the LLL the cancellation is optimal and $K_A=1$
	irrespective of the size of the cloud.
	
	\subsection{Three-dimensional parent and dimensional parameters}
	\label{sec:3dmodel}
	
	The planar model descends from the rotating Gross--Pitaevskii--Newton functional in three
	dimensions.  With $\mathbf x=(\rr,z)$, axial trap frequency $\omega_z$ in units of
	$\omega_\perp$, $l_z=\omega_z^{-1/2}$, contact coupling $g_3$, and the Newton kernel
	$1/|\mathbf x-\mathbf x'|$ of strength $G_C$,
	\begin{align}
		E^{(3)}_\Omega[\Psi]={}&\int_{\mathbb R^3}\Big[\tfrac12|\nabla\Psi|^2+\tfrac12(r^2+\omega_z^2z^2)|\Psi|^2\Big]\dd\mathbf x
		-\Omega\langle L_z\rangle\nonumber\\
		&+\frac{g_3}{2}\int_{\mathbb R^3}|\Psi|^4\dd\mathbf x-\frac{G_C}{2}\Dens_3[\rho],
		\label{eq:E3}
	\end{align}
	with $\rho=|\Psi|^2$, $\int\rho\,\dd\mathbf x=1$, and
	$\Dens_3[\rho]=\iint\rho(\mathbf x)\rho(\mathbf x')|\mathbf x-\mathbf x'|^{-1}\dd\mathbf x\,\dd\mathbf x'$.
	At $\Omega=1$ the transverse part is $K_A$ of Eq.~\eqref{eq:KA}, now integrated over $z$, and the
	axial part is $K_z[\Psi]=\int[\frac12|\partial_z\Psi|^2+\frac12\omega_z^2z^2|\Psi|^2]\dd\mathbf x
	\ge\omega_z/2$.  The free-cloud threshold becomes $E_0=1+\omega_z/2$, and $E_{\rm bind}=E^{(3)}_1-E_0$.
	
	We keep the planar couplings of Sec.~\ref{sec:planarfunc}, defined with the axial ground state
	$\chi_0(z)=(\pi l_z^2)^{-1/4}e^{-z^2/2l_z^2}$:
	$\beta_2=g_3\int|\chi_0|^4\dd z=g_3/(\sqrt{2\pi}\,l_z)$, $\gamma=G_C/\beta_2$, and
	$\Lambda=G_C^2/\beta_2$.  Two new dimensionless numbers measure how far the gas is from the plane,
	\begin{equation}
		\theta=\frac{\Lambda}{\omega_z},\qquad
		\eta=\gamma\,l_z=\Big(\frac{\theta}{\beta_2}\Big)^{1/2}.
		\label{eq:thetaeta}
	\end{equation}
	The first compares the TF interaction energy with the axial level spacing, so that
	$|\mu^{\rm TF}|/\omega_z=2e_0\theta/b$; the second is the axial length in units of the TF
	length $\gamma^{-1}$.  The planar problem of Sec.~\ref{sec:tf} is the limit
	$\theta\to0$ at fixed $\beta_2$, which also sends $\eta\to0$.  Because $\eta^2=\theta/\beta_2$,
	in the TF regime $\beta_2\gg1$ the gas leaves the axial ground state, $\theta\sim1$, while its
	thickness is still small compared with its radius.
	
	\subsection{Regimes}
	\label{sec:regimes}
	
	Three quantities must be kept apart.  The weight of a state outside $\chi_0$ measures its axial
	excitation, and hence whether the gas is two dimensional.  The weight outside ${\rm LLL}\otimes\chi_0$ contains, in
	addition, the excitation of higher Landau levels, which is motion in the plane: a cloud can be two dimensional and far
	from the LLL.  The departure of the energy from its planar value contains, besides the axial excitation, the
	finite thickness of the attraction, which is of first order in $l_z$ (Lemma~\ref{lem:trace}), is
	present even in a product state $\psi\otimes\chi_0$, and acts on both branches.
	
	Figure~\ref{fig:map}(a) shows the planar problem.  The ratio $\gamma$ sets the radius of the cloud, $0.4384\,b/\gamma$ in the TF limit
	(Sec.~\ref{sec:tffunctional}), and, when it is small, the number of vortices, $N_v\simeq(0.4384\,b/\gamma)^2$ at the density $1/\pi$ of rigid rotation.  The energy
	$\Lambda$ sets the size of the vortex cores.  For $\Lambda\ll2$ the cores fill the unit cell and the gas is in the LLL.  For $\Lambda\gg2$ and small $\gamma$
	the cores are small compared with the cell, the contact factor $b$ tends to $1$, and the droplet carries a lattice of thin vortices, as rapidly rotating trapped gases
	do~\cite{BruCorreggiPicklYngvason2008,FischerBaym2003,Watanabe2004}.  As $\gamma$ grows the droplet holds fewer vortices than this estimate, and the last one leaves at a value $\gamma_c$ between $0.12$ and $0.20$ that depends on
	$\beta_2$ only logarithmically (Sec.~\ref{sec:exchange}).  At fixed $\beta_2$ an increase of $G_C$ raises $\Lambda$ and $\gamma$ together; at $\beta_2=100$ and $400$, where most of our computations are done,
	the last vortex leaves at $\Lambda_c=3.0$ and $9.9$, and only the onset of this regime is reached, with $b_{\rm eff}=1.08$ at $(\beta_2,\gamma)=(400,0.10)$, $\Lambda=4$ (Sec.~\ref{sec:lllresults}).  At fixed interaction strengths added atoms raise $\beta_2$ and $\Lambda$ at constant
	$\gamma$ (Sec.~\ref{sec:experiment}); Table~\ref{tab:nv} follows this path up to $\beta_2=6400$, where $b_{\rm eff}=1.01$ at $\gamma=0.10$ and $1.04$ at $\gamma=0.05$.
	
	Figure~\ref{fig:map}(b) shows where each description holds at $\beta_2=100$ when the axial frequency varies.  The vortex-rich
	branch occupies small $\Lambda$.  Below $\Delta=\min(2,\omega_z)$ the gap of
	Sec.~\ref{sec:protect} limits its weight outside ${\rm LLL}\otimes\chi_0$ to a fraction of
	$\Lambda/\Delta$, and the planar problem of Sec.~\ref{sec:tf} applies with $b\simeq b_A$, up to the
	thickness shift of Eq.~\eqref{eq:bshift}.  At the exchange (Sec.~\ref{sec:exchangeshift}) the compact nonrotating droplet
	becomes the lower computed branch.  The
	gap does not protect it.  Its TF energy stays within $6\%$ of the planar value only for
	$\theta\lesssim0.02$, crosses over for larger $\theta$, and turns toward the Lane--Emden droplet beyond
	$\theta_{\times\times}\simeq0.64$ (Sec.~\ref{sec:dimred}).  Its axial state changes later: the weight
	outside $\chi_0$ is $5\times10^{-5}$ at $\theta=0.02$, $0.3\%$ at $\theta=0.2$, and $2\%$ at $\theta=1$.
	At the exchange, $\theta=0.02$--$0.18$, the droplet is therefore still frozen along the axis although
	its energy has moved.
	
	\subsection{Numerical approach}
	\label{sec:numapproach}
	
	Five solvers test these statements; Appendix~\ref{app:numerics} and
	Appendixes~\ref{app:axial}--\ref{app:cartesian} describe them with their convergence tests.  The
	planar GPE at $\Omega=1$ is minimized without LLL projection by a normalized Sobolev-gradient method,
	and LLL states separately over the positions of their zeros.  A radial solver treats nonrotating
	planar droplets, single-vortex states, and the reduced functional of Sec.~\ref{sec:axialeos}.  An axisymmetric solver keeps
	the full axial structure and the exact Newton kernel, with the in-plane motion in the TF
	approximation, and a three-dimensional Cartesian solver adds the in-plane kinetic energy and the
	rotation.  The solvers normalize every iterate, so up to discretization error any computed energy is an upper bound on
	the minimum of the functional that the solver treats.  A planar state counts as converged when its normalized residual $\mathcal R$
	(Appendix~\ref{app:numerics}) is at most $10^{-3}$, the residual gate; states that miss it are used
	only as upper bounds.
	
	\section{Planar problem: threshold, Thomas--Fermi limit, and full-GPE tests}
	\label{sec:tf}
	
	\subsection{No collapse, and binding at every positive coupling}
	\label{sec:nocollapse}
	
	Set $X=\|(-i\nabla-\mathbf A)\psi\|_2$, so $K_A=X^2/2$, where
	$\|g\|_p=(\intR|g|^p\dd\rr)^{1/p}$.  The Hardy--Littlewood--Sobolev inequality~\cite{Lieb1983},
	the two-dimensional Gagliardo--Nirenberg inequality, and the diamagnetic
	inequality~\cite{LiebLoss2001} give, at unit norm,
	$\Dens[n]\le C_{\rm HLS}\|\psi\|_{8/3}^4\le C_0\|\nabla|\psi|\|_2\le C_0X$, with constants
	$C_{\rm HLS}$, $C_0$ independent of $\psi$.  Dropping the contact term,
	\begin{equation}
		E_1[\psi]\ge\tfrac12X^2-\tfrac12C_0G_CX\ge-\tfrac18C_0^2G_C^2 ,
		\label{eq:lowerbound}
	\end{equation}
	so $E_1$ is bounded below for every $G_C\ge0$ and no finite-coupling collapse threshold exists.
	Proposition~\ref{prop:bounds} sharpens this bound to $E_1-1\ge-e_0\Lambda$, with $e_0$ defined
	in Eq.~\eqref{eq:e0def}.
	
	\emph{Binding.}  At $G_C=0$ the infimum equals the threshold $1$ and is approached by increasingly broad LLL
	states, so no self-bound state exists~\cite{Ho2001,AftalionBlancNier2006,NguyenRougerie2022}.
	For $G_C>0$ binding follows from the single-angular-momentum LLL states
	$\varphi_\ell(\rr)=\zeta^\ell e^{-|\zeta|^2/2}/\sqrt{\pi\,\ell!}$, $\zeta=x+iy$,
	$\ell=0,1,\dots$, which have $K_A=1$ and a ring density of radius $\sqrt\ell$ and width $O(1)$.
	One finds
	\begin{align}
		\intR|\varphi_\ell|^4\dd\rr&=\frac{(2\ell)!}{\pi\,2^{2\ell+1}(\ell!)^2}
		=\frac{1+O(\ell^{-1})}{2\pi^{3/2}\sqrt\ell},\nonumber\\
		\Dens[|\varphi_\ell|^2]&\ge\frac{\ln\ell-C_r}{3\pi\sqrt\ell},
		\label{eq:ring}
	\end{align}
	with a constant $C_r$ independent of $\ell$ (Appendix~\ref{app:ring}).  The second line is a
	rigorous lower bound on the logarithmic self-energy of a thin ring; numerically the sharp
	asymptotics is $\Dens[|\varphi_\ell|^2]=(\ln\ell+O(1))/(2\pi\sqrt\ell)$ for
	$25\le\ell\le1600$.  Hence
	\begin{equation}
		\sqrt\ell\,\big(E_1[\varphi_\ell]-1\big)\le\frac{\beta_2\,[1+O(\ell^{-1})]}{4\pi^{3/2}}
		-G_C\frac{\ln\ell-C_r}{6\pi},
	\end{equation}
	which is negative once $\ln\ell>C_r+3/(2\sqrt\pi\,\gamma)$, up to the $O(\ell^{-1})$ correction.
	The infimum lies below the Landau threshold for every $G_C>0$.  This proves binding, not
	attainment; the ring gains only an exponentially small energy, and the true binding energy is
	set by the TF scale derived next.
	
	\subsection{Scaling of a TF trial state}
	\label{sec:scaling}
	
	Insert a trial state of radius $R$, $\psi_R(\rr)=R^{-1}\psi_1(\rr/R)$ with
	$\intR|\psi_1|^2\dd\rr=1$.  The contact energy scales as $\beta_2/R^2$, the attraction as
	$-G_C/R$, and the quantum pressure as $R^{-2}$; the Landau excess $K_A-1$ vanishes for an LLL
	state and, for a vortex-free state, is the quantum pressure plus a trap energy $\propto R^2$.
	Three conclusions follow.  (i)~Balancing contact and attraction gives $R\propto\beta_2/G_C
	=\gamma^{-1}$ and an energy $\propto G_C^2/\beta_2=\Lambda$, Eq.~\eqref{eq:Lambda}.
	(ii)~Quantum pressure scales exactly like the contact energy, so their ratio is $O(1/\beta_2)$
	for every $R$ and every $\gamma$: the kinetic energy is negligible if and only if
	$\beta_2\gg1$.  This is the small parameter $\varepsilon^2$ of
	Ref.~\cite{BruCorreggiPicklYngvason2008}.  (iii)~The trap part of $K_A$ either is canceled
	(LLL) or returns for a nonrotating state as $\frac12\intR r^2n\propto R^2\propto\beta_2/\Lambda$.
	Relative to $\Lambda$ this is
	\begin{equation}
		\tau=\frac{\beta_2}{\Lambda^2}=\frac{1}{\beta_2\gamma^4}=\frac{\beta_2^3}{G_C^4}.
		\label{eq:tau}
	\end{equation}
	The LLL is the appropriate sector when the interaction energy is below the Landau gap $2$,
	i.e.\ $\Lambda\lesssim1$.
	
	\subsection{TF functional and virial identities}
	\label{sec:tffunctional}
	
	Discarding $K_A-1$ leaves the TF functional of a density $n:\Rtwo\to[0,\infty)$,
	\begin{equation}
		\Etf^{(b)}[n]=\frac{\beta_2b}{2}\intR n^2\dd\rr-\frac{G_C}{2}\Dens[n],\qquad
		\intR n\,\dd\rr=1 .
		\label{eq:ETF}
	\end{equation}
	There is no trap, no kinetic, and no magnetic term.  The factor
	$b=\langle n^2\rangle_{\rm cell}/\langle n\rangle_{\rm cell}^2\ge1$, with
	$\langle\cdot\rangle_{\rm cell}$ the average over one vortex cell, accounts for vortex
	microstructure after coarse graining: $b=1$ for a vortex-free density and in the limit of thin vortices, and $b=b_A\simeq1.1596$
	for an ideal triangular LLL lattice~\cite{Abrikosov1957,CooperKomineasRead2004,
		AftalionBlanc2006,Watanabe2004,GermainSchwinteThomann2025}.  The Hartree term is not
	renormalized because $\Phi[n]$ varies on the envelope scale.
	
	\begin{lemma}[Virial identities]\label{lem:virial}
		Let $n$ minimize Eq.~\eqref{eq:ETF}, with multiplier $\mu$, so that
		$\beta_2b\,n(\rr)-G_C\Phi[n](\rr)=\mu$ for $n(\rr)>0$ and $\ge\mu$ for $n(\rr)=0$.  Then
		\begin{align}
			\beta_2b\intR n^2\dd\rr&=\frac{G_C}{2}\Dens[n],\nonumber\\
			\mu=2\Etf^{(b)}[n]&=-\beta_2b\intR n^2\dd\rr,\nonumber\\
			\frac{G_C}{\beta_2b}&=\frac{2\intR n^2\dd\rr}{\Dens[n]} .
			\label{eq:virial}
		\end{align}
	\end{lemma}
	\begin{proof}
		Multiplying the Euler--Lagrange relation by $n$ and integrating over $\Rtwo$ gives
		$\beta_2b\intR n^2\dd\rr-G_C\Dens[n]=\mu$.  Along the mass-preserving dilation
		$n_\lambda(\rr)=\lambda^2n(\lambda\rr)$,
		$\Etf^{(b)}[n_\lambda]=\lambda^2\frac{\beta_2b}{2}\intR n^2\dd\rr-\lambda\frac{G_C}{2}\Dens[n]$
		is stationary at $\lambda=1$.  Combining the two identities gives Eq.~\eqref{eq:virial}.
	\end{proof}
	
	These are the two Pohozaev-type identities of the problem, the analogs of pairing the soliton
	equation with $\bar P$ and with $x\cdot\nabla\bar P$ in Lemma~2.1 of
	Ref.~\cite{KillipOhPocovnicuVisan2014}.  They fix the coupling ratio from the state:
	$\mu<0$ always, and $G_C/(\beta_2b)$ is determined once the TF profile and its radius are known.
	
	With $\gamma_b=\gamma/b$, the substitution $n(\rr)=\gamma_b^2f(\gamma_b\rr)$ gives
	$\Etf^{(b)}[n]=\Lambda b^{-1}\,[\frac12\intR f^2\dd\mathbf s-\frac12\Dens[f]]$, with
	$\mathbf s=\gamma_b\rr$.  The minimizing $f$ therefore solves the parameter-free problem
	\begin{equation}
		-e_0\equiv\inf\Big\{\tfrac12\intR f^2\dd\mathbf s-\tfrac12\Dens[f]:\ f\ge0,\ \intR f\,\dd\mathbf s=1\Big\},
		\label{eq:e0def}
	\end{equation}
	which defines the universal constant $e_0$.  All energies are multiples of $\Lambda$:
	\begin{equation}
		E_{\rm bind}^{\rm TF}=-\frac{e_0\Lambda}{b},\quad
		\mu^{\rm TF}=-\frac{2e_0\Lambda}{b},\quad
		R_{90}^{\rm TF}=\frac{0.3461\,b}{\gamma}.
		\label{eq:universal}
	\end{equation}
	Here and below $R_{90}$ is the radius of the disk centered at the center of mass
	$\intR\rr\,n\,\dd\rr$ that contains $90\%$ of the mass, and $R_{\rm edge}$ is the radius of the
	support of the TF density.  Inverting the middle relation, $G_C^2/\beta_2=b|\mu|/(2e_0)$: the TF
	chemical potential determines $\Lambda$.
	
	The planar $1/r$ kernel is, up to the factor $2\pi$, the Green function of the half Laplacian
	$(-\nabla^2)^{1/2}$ on $\Rtwo$ (Appendix~\ref{app:solver}), so that
	\begin{equation}
		(-\nabla^2)^{1/2}\,\Phi[f]=2\pi f\qquad\text{on }\Rtwo .
		\label{eq:halflap}
	\end{equation}
	This is the planar counterpart of the three-dimensional self-gravitating condensate, where
	$1/r$ is the Green function of $-\nabla^2$ and the TF equation reduces to the Lane--Emden
	equation of index $1$ with the closed-form profile $\sin(kr)/kr$~\cite{Chavanis2011}.  In the
	plane no such local reduction exists (Appendix~\ref{app:solver}), but the identity turns the
	Euler--Lagrange equation of Eq.~\eqref{eq:e0def} into a fractional plasma problem, for which
	uniqueness is known.  The next lemma is a direct application of existence and uniqueness
	results of Refs.~\cite{CarrilloHoffmannMaininiVolzone2018,ChanGonzalezHuangMaininiVolzone2020};
	we include the short argument because it identifies the numerical solution.
	
	\begin{lemma}[Uniqueness of the TF minimizer]\label{lem:unique}
		Up to translation, Eq.~\eqref{eq:e0def} has exactly one minimizer.  It is radially symmetric
		and nonincreasing, and it is given by $f=(\Phi[f]-c)_+$ with $c=-\mu>0$.
	\end{lemma}
	\begin{proof}
		Equation~\eqref{eq:e0def} is the free energy of an aggregation--diffusion model with
		quadratic diffusion and Riesz kernel $|\mathbf s|^{-1}$, which lies in the diffusion-dominated
		regime $m=2>2-2s/N=\frac32$; a minimizer exists, and every minimizer is bounded and compactly
		supported (Theorems~5 and~7 of Ref.~\cite{CarrilloHoffmannMaininiVolzone2018}).  The
		symmetric decreasing rearrangement $f^*$ leaves $\intR f^2\dd\mathbf s$ unchanged and does not
		decrease $\Dens[f]$, with equality only if $f$ is a translate of $f^*$, because $1/|\mathbf s|$
		is strictly decreasing (Theorem~3.9 of Ref.~\cite{LiebLoss2001}).  Every minimizer is therefore a
		translate of a radially nonincreasing one.  For such an $f$ the Euler--Lagrange condition of
		Lemma~\ref{lem:virial} (with $\beta_2b=G_C=1$ in the scaled variables) reads $f=(\mu+\Phi[f])_+$,
		and $\mu=2E<0$ by Eq.~\eqref{eq:virial}.  The potential $u=\Phi[f]$ is positive, bounded,
		radially decreasing, and vanishes at infinity, and by Eq.~\eqref{eq:halflap} it solves
		\begin{equation}
			(-\nabla^2)^{1/2}u=2\pi\,(u-c)_+\quad\text{on }\Rtwo,\qquad c=-\mu>0 .
			\label{eq:plasma}
		\end{equation}
		This is the fractional plasma problem $(-\nabla^2)^su=a(u-c)_+^p$ with $N=2$, $s=\frac12$, $p=1$,
		and $a=2\pi$.  The exponent lies in the subcritical range $1\le p<(N+2s)/(N-2s)=3$, so for each
		$c>0$ Eq.~\eqref{eq:plasma} has exactly one ground state (Theorem~1.1 of
		Ref.~\cite{ChanGonzalezHuangMaininiVolzone2020}, which builds on the radial uniqueness methods
		of Ref.~\cite{FrankLenzmannSilvestre2016}).  Because the equation is homogeneous of degree one,
		the ground states are $u_c=c\,u_1$, so $f=c\,(u_1-1)_+$, and the constraint $\intR f\,\dd\mathbf s=1$
		fixes $c$.
	\end{proof}
	
\begin{figure}[t]
		\centering
		\includegraphics[width=\columnwidth]{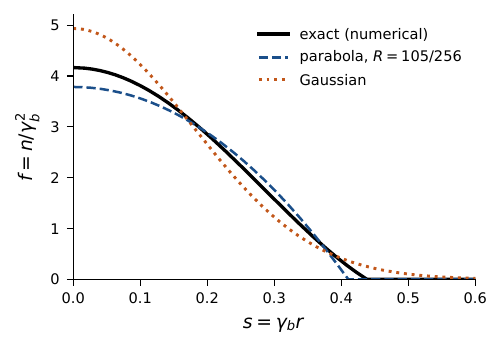}
		\caption{Universal TF profile of Eq.~\eqref{eq:e0def} compared with the parabolic and Gaussian
			trial states.  The density vanishes linearly at the edge.}
		\label{fig:profile}
	\end{figure}

	Lemma~\ref{lem:unique} makes $e_0$, the profile $f$, and the radii in Eq.~\eqref{eq:universal}
	properties of a single function, and guarantees that the numerical solution of
	Appendix~\ref{app:solver} is that function and not one of several stationary states.  The profile
	has no known closed form.  Equation~\eqref{eq:plasma} is nonlocal, and it does not reduce to a local
	Helmholtz-type equation on the support: the region outside the droplet, where $u<c$, contributes
	a source term (Appendix~\ref{app:solver}).  We solve Eq.~\eqref{eq:e0def} directly.  The
	parabolic trial state of radius $R$,
	\begin{equation}
		f_P(\mathbf s)=\frac{2}{\pi R^2}\Big(1-\frac{s^2}{R^2}\Big)_+,\qquad s=|\mathbf s|,
	\end{equation}
	gives
	\begin{equation}
		\intR f_P^2\,\dd\mathbf s=\frac{4}{3\pi R^2},\qquad \Dens[f_P]=\frac{2048}{315\pi R}.
	\end{equation}
	The second value follows from the two-dimensional Fourier transform
	$\hat f_P(k)=8J_2(kR)/(kR)^2$ and the identity $\Dens[f]=\int_0^\infty|\hat f(k)|^2\dd k$ for radial
	$f$, which holds because the transform of $1/|\mathbf s|$ is $2\pi/k$.  Minimizing
	$\frac{2}{3\pi R^2}-\frac{1024}{315\pi R}$ over $R$ gives $R_P=\frac{105}{256}$ and the value
	$e_P=393216/(99225\pi)=1.2614$, within $0.35\%$ of $e_0$ (Fig.~\ref{fig:profile}).
	
	\begin{lemma}[Bracket for $e_0$]\label{lem:e0}
		$393216/(99225\pi)\le e_0\le\pi/2$, i.e.\ $1.2614\le e_0\le1.5708$.
	\end{lemma}
	\begin{proof}
		The lower bound is the parabolic trial state inserted in Eq.~\eqref{eq:e0def}.  For the upper
		bound, the sharp Hardy--Littlewood--Sobolev inequality in dimension $2$ with kernel
		$|\mathbf s-\mathbf s'|^{-1}$ and exponent $p=4/3$~\cite{Lieb1983} gives
		$\Dens[f]\le2\sqrt\pi\,\|f\|_{4/3}^2$, and H\"older's inequality gives
		$\|f\|_{4/3}^2\le\|f\|_1\|f\|_2=\|f\|_2$.  Hence
		$\frac12\|f\|_2^2-\frac12\Dens[f]\ge\frac12\|f\|_2^2-\sqrt\pi\|f\|_2\ge-\pi/2$.
	\end{proof}
	
	The numerical value $e_0=1.26583$ lies inside this bracket, $0.35\%$ above its lower end.
	Statements called rigorous below involve $e_0$ itself or its analytic bracket; the five-digit
	value enters only in comparisons with the GPE data.
	
	\begin{table}[t]
		\caption{Constants of the universal TF profile $f$ of Eq.~\eqref{eq:e0def}, with
			$n(\rr)=\gamma_b^2f(\gamma_b\rr)$.  The exact column is the numerical solution, converged
			between $512^2$ and $2048^2$ grids and confirmed by the radial solver of Appendix~\ref{app:numerics}
			($e_0=1.265827$); the other columns are trial states and give rigorous lower
			bounds on $e_0$.  $s_e$ is the edge slope, $\langle s^2\rangle_f=\intR s^2f\,\dd\mathbf s$, and
			$c_\eta=\int_0^\infty k^2|\hat f(k)|^2\dd k/(4e_0)$ is the contribution of the $k$-linear term of
			Eq.~\eqref{eq:Kp} to the second-order thickness coefficient $C_\eta$, Eq.~\eqref{eq:ceta}.}
		\label{tab:constants}
		\begin{ruledtabular}
			\begin{tabular}{lccc}
				& exact & parabola & Gaussian\\ \hline
				$e_0$ & $1.26583$ & $1.2614$ & $1.2337$\\
				$\gamma_bR_{\rm edge}$ & $0.4384$ & $0.4102$ & --\\
				$\gamma_bR_{90}$ & $0.3461$ & $0.3392$ & $0.3854$\\
				$f(0)$ & $4.1645$ & $3.784$ & $4.935$\\
				$s_e=|f'(\gamma_bR_{\rm edge})|$ & $8.1$ & $18.5$ & --\\
				$\langle s^2\rangle_f$ & $0.05626$ & $0.0561$ & $0.0645$\\
				$c_\eta$ & $15.24$ & -- & --\\
				$C_\eta=8\pi+c_\eta$ & $40.37$ & -- & --\\
			\end{tabular}
		\end{ruledtabular}
	\end{table}
	
	\subsection{Role of \texorpdfstring{$K_A$}{K\_A}: bounds between the two TF forms}
	\label{sec:bounds}
	
	\begin{proposition}[Lower bound]\label{prop:bounds}
		Let $e_0$ be defined by Eq.~\eqref{eq:e0def} and $\Lambda=G_C^2/\beta_2$.  For every normalized
		$\psi$, $E_1[\psi]-1\ge-e_0\Lambda\ge-\frac{\pi}{2}\Lambda$.
	\end{proposition}
	\begin{proof}
		$K_A[\psi]\ge1$ by Eq.~\eqref{eq:landau}, and
		$\frac{\beta_2}{2}\intR n^2\dd\rr-\frac{G_C}{2}\Dens[n]=\Etf^{(1)}[n]\ge-e_0\Lambda$ for
		$n=|\psi|^2$ by the scaling that led to Eq.~\eqref{eq:e0def} with $b=1$.  The second inequality
		is Lemma~\ref{lem:e0}.  No numerical input is used.
	\end{proof}
	
	We match it with two upper bounds.  The first is an explicit evaluation rather than a theorem, and we state it as an
	estimate.
	
	\begin{estimate}[Vortex-free upper bound]\label{est:upper}
		Let $f_\delta$ be the TF profile $f$ with its edge smoothed on a width $\delta$, and
		$\psi_\delta(\rr)=\gamma\,f_\delta(\gamma\rr)^{1/2}$ the corresponding real, vortex-free state.
		Then
		\begin{equation}
			E_1[\psi_\delta]-1=-e_0\Lambda+\frac{\Lambda}{\beta_2}\kappa_\delta
			+\frac{\langle s^2\rangle_f}{2}\frac{\beta_2}{\Lambda}-1+O\Big(\frac{\Lambda}{\beta_2}\Big),
			\label{eq:upperBru}
		\end{equation}
		with $\kappa_\delta=\frac12\intR|\nabla\sqrt{f_\delta}|^2\dd\mathbf s$ and
		$\langle s^2\rangle_f/2=0.0281$.
	\end{estimate}
	
	The estimate contains numerically determined profile constants and is evaluated term by term in
	Appendix~\ref{app:constants}: for a real state
	$\langle L_z\rangle=0$, so by Eq.~\eqref{eq:KA} $K_A$ is the kinetic plus the trap energy,
	which scale as $\gamma^2\kappa_\delta=(\Lambda/\beta_2)\kappa_\delta$ and
	$\langle s^2\rangle_f/(2\gamma^2)=0.0281\,\beta_2/\Lambda$; the interaction terms give
	$-e_0\Lambda$ up to the smoothing error, which is $O(\Lambda\delta^3)$.  Because $f$ vanishes
	linearly at the edge with slope $s_e$, $\kappa_\delta$ grows logarithmically,
	$\kappa_\delta=a\ln(1/\delta)+O(1)$ with $a=\pi\gamma R_{\rm edge}s_e/4=2.8$.  The two balance
	for $\delta\propto\beta_2^{-1/3}$, the scaling of the width $(2\beta_2s_e)^{-1/3}$ of the
	Airy-type boundary layer of a condensate at a linearly vanishing TF
	edge~\cite{LundhPethickSmith1997,FetterFeder1998}; smoothing on the
	central healing length, $\delta\propto\beta_2^{-1/2}$, would give a larger coefficient.  Then
	$\kappa_\delta=\frac a3\ln\beta_2+O(1)$, and dividing Eq.~\eqref{eq:upperBru} by $-e_0\Lambda$,
	\begin{equation}
		1-\frac{E_{\rm bind}}{-e_0\Lambda}\simeq\frac{0.73\ln\beta_2+c_1}{\beta_2}+0.0222\,\tau
		-\frac{0.790}{\Lambda},
		\label{eq:error}
	\end{equation}
	where $0.73=a/(3e_0)$, $0.0222=0.0281/e_0$, $0.790=1/e_0$, and $c_1$ collects the $O(1)$
	terms.  The same coefficient governs the true minimizer: by the Hellmann--Feynman theorem the
	derivative of the scaled energy with respect to $1/\beta_2$ is the kinetic constant, whose
	growth $\frac a3\ln\beta_2$ integrates to the first term of Eq.~\eqref{eq:error}.
	Section~\ref{sec:strong} confirms it up to $\beta_2=25600$.  This is the same $(\ln g)/g$
	structure as the error term in Theorem~3.1 of Ref.~\cite{BruCorreggiPicklYngvason2008}.
	
	The second upper bound uses the triangular lattice.  Let $u$ be the LLL function with a triangular lattice of zeros, one per cell of area $\pi$, normalized to $\langle|u|^2\rangle_{\rm cell}=1$, so that
	$\langle|u|^4\rangle_{\rm cell}=b_A$~\cite{Abrikosov1957,AftalionBlancNier2006}.  It is bounded but not square integrable; an envelope makes it so.
	
	\begin{lemma}[Lattice states with a self-generated envelope]\label{lem:recovery}
		Let $\bar n(\rr)=\gamma_A^2f(\gamma_A\rr)$ with $\gamma_A=\gamma/b_A$, and let $\psi_\gamma$ be the normalized projection
		$P_{\rm LLL}(\bar n^{1/2}u)$.  Then, as $\gamma\to0$,
		\begin{equation}
			E_1[\psi_\gamma]-1=-\frac{e_0\Lambda}{b_A}\big[1+O(\gamma^{1/2})\big],
			\label{eq:recovery}
		\end{equation}
		with a constant that does not depend on $\beta_2$ or $\Lambda$.  In three dimensions $E_{\rm bind}[\psi_\gamma\otimes\chi_0]$ obeys the same relation
		with the relative error $O(\gamma^{1/2})+O(\eta)$.
	\end{lemma}
	\begin{proof}
		The kernel of $P_{\rm LLL}$ has the modulus $\pi^{-1}e^{-|\rr-\rr'|^2/2}$ and reproduces $u$~\cite{AftalionBlancNier2006}.  The profile $f$ is Lipschitz, because $\Phi[f]$ is continuously differentiable, so
		$g=\bar n^{1/2}$ obeys $|g(\rr)-g(\rr')|\le C\gamma(\gamma|\rr-\rr'|)^{1/2}$.  Hence $P_{\rm LLL}(gu)-gu$ is at most
		$C\gamma^{3/2}$ everywhere and decays as a Gaussian outside the support of $g$, whose radius is $O(\gamma^{-1})$.  In the norms $\|\cdot\|_p$, $2\le p\le4$, it is
		therefore smaller than $gu$ by a factor $O(\gamma^{1/2})$.  This controls the normalization, the contact energy, and, by the Hardy--Littlewood--Sobolev inequality of Sec.~\ref{sec:nocollapse}, the
		attraction, up to relative errors $O(\gamma^{1/2})$.  It remains to average over the cells.  Since $\bar n^2$ varies on the scale $\gamma^{-1}$,
		$\intR\bar n^2|u|^4\dd\rr=b_A\intR\bar n^2\dd\rr\,[1+O(\gamma)]$.  In $\Dens$ the density $\bar n(|u|^2-1)$ averages to zero over each cell up to the variation of $\bar n$, so its potential is
		$O(\gamma^2\ln\gamma^{-1})$, against $\Phi[\bar n]=O(\gamma)$.  With $K_A[\psi_\gamma]=1$ the energy is
		$\Etf^{(b_A)}[\bar n]\,[1+O(\gamma^{1/2})]$, and $\Etf^{(b_A)}[\bar n]=-e_0\Lambda/b_A$ by Eq.~\eqref{eq:universal}.  For $\psi_\gamma\otimes\chi_0$ the kernel $K_{l_z}$ of
		Appendix~\ref{app:q2d} replaces $1/|\rr|$; since $0\le1-l(k)\le(2/\pi)^{1/2}kl_z$ for $l(k)=k\widehat K_{l_z}(k)/2\pi$, this changes the attraction by at most a constant times
		$G_Cl_z\intR|\psi_\gamma|^4\dd\rr=O(\eta\Lambda)$.
	\end{proof}
	
	The construction is that of Refs.~\cite{AftalionBlancNier2006PRA,AftalionBlancNier2006} for a given envelope; the proof adds the
	estimate of the attraction.  Evaluated numerically, the states $\psi_\gamma$ have the contact factor $e_0\Lambda/(1-E_1[\psi_\gamma])=1.137$, $1.142$, $1.147$, and $1.151$ at
	$\gamma=0.10$, $0.07$, $0.05$, and $0.035$.  Whether other LLL states can do better than $b_A$ in the limit $\gamma\to0$ is the
	Abrikosov problem.  For the trapped gas the TF limit is proved with the constant of the homogeneous problem in place of $b_A$, and the equality of
	the two was conjectured there~\cite{NguyenRougerie2022,NguyenRougerie2025}.  Our results do not use it.
	
	Proposition~\ref{prop:bounds}, Estimate~\ref{est:upper}, and Lemma~\ref{lem:recovery} together settle what happens to
	$K_A$.  It never disappears.  In the
	LLL it is the constant $1$ and is absorbed by measuring energies from the Landau threshold; its
	only trace is the factor $b\simeq b_A$, because an LLL state cannot shrink its vortex cores.  The
	TF envelope is the same universal profile in both regimes.  What fails for $\Lambda\ll1$ is
	only the form $b=1$: reaching it would require leaving the LLL at a cost of order
	the Landau gap, which exceeds $\Lambda$.  Outside the LLL, $K_A-1$ generates the corrections in
	Eq.~\eqref{eq:error}.  We define the energy-based factor
	\begin{equation}
		b_{\rm eff}=\frac{-e_0\Lambda}{E_{\rm bind}},
		\label{eq:beff}
	\end{equation}
	which satisfies $b_{\rm eff}\ge1$ by Proposition~\ref{prop:bounds}.
	
	\subsection{Full GPE: energies in units of \texorpdfstring{$\Lambda$}{Lambda}}
	\label{sec:planargpe}
	
	The branch catalog, $44$ full-GPE continuation runs at $\beta_2=100$ and $400$
	(Appendix~\ref{app:numerics}), tests the statements above.
	
\begin{figure*}[tbp]
		\centering
		\includegraphics[width=0.95\textwidth]{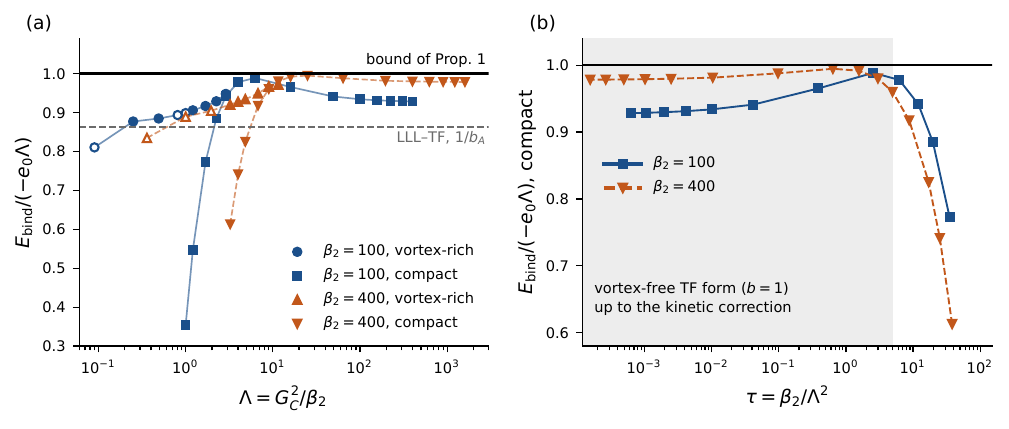}
		\caption{(a)~Binding energy of all full-GPE states in units of the TF energy $e_0\Lambda$,
			$\Lambda=G_C^2/\beta_2$.  The solid line is the bound of Proposition~\ref{prop:bounds}
			(TF with $b=1$), which no state can exceed in these units; the dashed line is the LLL--TF value
			$1/b_A$.  Circles and up triangles show the vortex-rich branch at $\beta_2=100$ and $400$, squares and down triangles the compact branch; open symbols did
			not meet the residual gate and are variational upper bounds.  Compact states with
			$\gamma\ge1$ are the resolved runs of Appendix~\ref{app:numerics}.  (b)~Compact branch as a function
			of $\tau=\beta_2/\Lambda^2$.  In the shaded region the vortex-free TF form holds up to the
			kinetic correction of Eq.~\eqref{eq:error}.  Compact states below the lower edge of a
			panel are not shown.}
		\label{fig:validity}
	\end{figure*}

\begin{figure*}[tbp]
		\centering
		\includegraphics[width=0.98\textwidth]{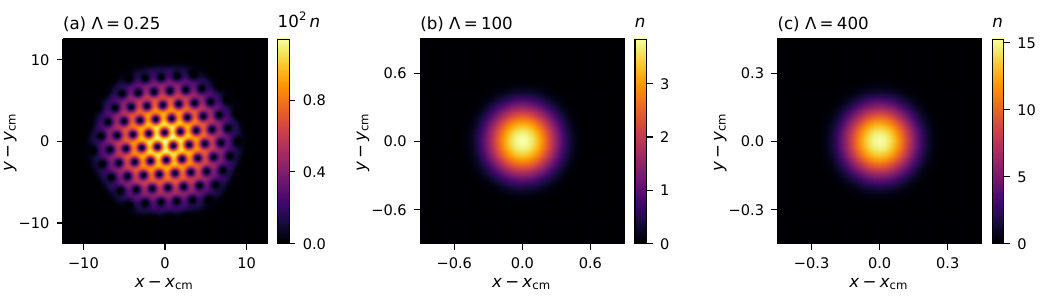}
		\caption{Full-GPE densities at $\beta_2=100$.  (a)~Vortex-rich state, $\Lambda=0.25$
			($\gamma=0.05$), obtained by GPE relaxation from the LLL minimizer ($\mathcal R=3\times10^{-4}$).
			(b)~Compact state, $\Lambda=100$ ($\gamma=1$), with numerically zero angular
			momentum.  (c)~Compact state, $\Lambda=400$ ($\gamma=2$), shown on the production grid for
			morphology only; the quantitative values in Appendix~\ref{app:numerics} are from the resolved
			runs.  Densities are interpolated linearly between grid points.  Coordinates are measured from the center of mass;
			length and color scales differ between panels.}
		\label{fig:morphology}
	\end{figure*}

	Figure~\ref{fig:validity}(a) shows $E_{\rm bind}/(-e_0\Lambda)=1/b_{\rm eff}$ for the branch
	catalog, with the vortex-rich states at $(\beta_2,\gamma)=(100,0.05)$, $(100,0.07)$, and
	$(400,0.05)$ replaced by their relaxations from the LLL minimizers (Sec.~\ref{sec:lllresults})
	and the compact states at $\gamma\ge1$ by the resolved runs (Appendix~\ref{app:numerics}).
	Proposition~\ref{prop:bounds} requires this ratio to be at most $1$; with the
	numerical $e_0$, every state satisfies it, the largest value being $0.9947$ at
	$(\beta_2,\gamma)=(400,0.25)$.  The ratio rises from $\simeq1/b_A$ on the vortex-rich side to
	within a few percent of $1$ on the compact side.  Representative densities are shown in
	Fig.~\ref{fig:morphology}.
	
	\subsection{LLL regime, \texorpdfstring{$\Lambda\lesssim1$}{Lambda <~ 1}}
	\label{sec:lllresults}
	
\begin{figure}[t]
		\centering
		\includegraphics[width=\columnwidth]{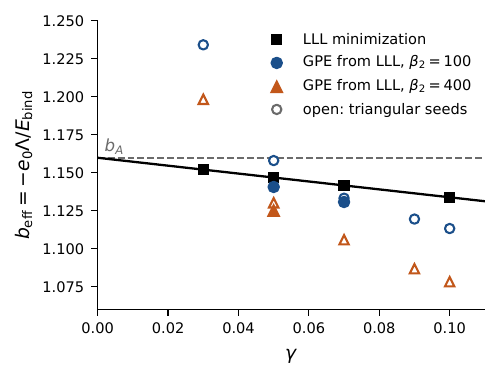}
		\caption{Energy-based contact factor in the vortex-rich regime.  Squares: variational LLL minimization,
			Eq.~\eqref{eq:bLLL}, with the linear fit~\eqref{eq:bLLLfit}; the dashed line is $b_A$.  Filled
			symbols: full-GPE states started from the LLL minimizers.  Open symbols: production states from
			triangular seeds (residuals between $10^{-3}$ and $6\times10^{-2}$).  Circles are for $\beta_2=100$, triangles for $400$; those lying above the LLL
			line at $\gamma\le0.05$ are not converged.  A converged GPE state lies on or below the LLL line.}
		\label{fig:lllbeff}
	\end{figure}

	Within the LLL, $E^{\rm LLL}_{\rm bind}=\beta_2F(\gamma)$ with $F$ depending on $\gamma$ only,
	because the admissible densities do not depend on the couplings.  The LLL contact factor
	$b^{\rm LLL}=e_0\Lambda/(-E^{\rm LLL}_{\rm bind})=e_0\gamma^2/[-F(\gamma)]$ is therefore a
	function of $\gamma$, i.e.\ of the droplet radius in units of the magnetic length.  The
	variational LLL minimization gives
	\begin{align}
		b^{\rm LLL}&=1.1519,\ 1.1467,\ 1.1416,\ 1.1337\quad\text{at}\nonumber\\
		\gamma&=0.03,\ 0.05,\ 0.07,\ 0.10.
		\label{eq:bLLL}
	\end{align}
	The first three values are from $N=512$ grids; for each $\gamma$ we ran five zero numbers $N_z$,
	spanning $\pm10\%$ about $(0.4384\,b_A/\gamma)^2$, with three initial arrangements each.  The
	fifteen runs lie within $1.2\times10^{-4}$ ($\gamma=0.03$), $4.3\times10^{-4}$ ($0.05$), and
	$2.3\times10^{-4}$ ($0.07$) of each other, the lowest value being reached by several $N_z$, which
	argues against trapping in distinct local minima.  The values at $\beta_2=100$ and $400$ coincide
	to all quoted digits, as the scaling requires.  Independent runs on $N=256$ and $384$ grids agree
	with the $N=512$ values to $3\times10^{-4}$; the point at $\gamma=0.10$ is from $N=256$.  Over
	$0.03\le\gamma\le0.10$ the values are linear in $\gamma$ to within $10^{-4}$,
	\begin{align}
		b^{\rm LLL}&\simeq b_\infty-b_1\gamma,\nonumber\\
		b_\infty&=1.1597\pm0.0001,\qquad b_1=0.260\pm0.002,
		\label{eq:bLLLfit}
	\end{align}
	where the uncertainties are formal least-squares errors.  A quadratic fit gives
	$b_\infty=1.1595\pm0.0003$.  The extrapolation agrees with the Abrikosov value $b_A=1.1596$ to
	$10^{-4}$ (Fig.~\ref{fig:lllbeff}).  The $\gamma=0.03$ point was computed after a three-point fit
	over $0.05\le\gamma\le0.10$ had been made, and lies $6\times10^{-4}$ from that fit's prediction.
	The fit describes a finite range of $\gamma$ and is not a proven asymptotic law; Lemma~\ref{lem:recovery} proves that the limit cannot exceed $b_A$.  The deficit
	$b_A-b^{\rm LLL}\propto\gamma\propto R^{-1}$ is an edge
	correction: the lattice is ideal in the bulk and distorted over a few magnetic lengths at the
	rim, a fraction of order $\ell_B/R$ of the droplet, with $\ell_B=B^{-1/2}=1/\sqrt2$ the
	magnetic length.  Within the LLL the numerics are thus consistent with a self-generated envelope that selects the
	triangular-lattice constant, up to an edge term linear in $\gamma$.
	
	The full GPE can only lower the energy, $b_{\rm eff}\le b^{\rm LLL}$, because LLL states are
	admissible.  Starting the GPE gradient flow from the LLL minimizers removes the slow lattice
	relaxation: after $2\times10^5$ iterations the states reach $\mathcal R=3.0\times10^{-4}$,
	$3.9\times10^{-4}$, and $1.02\times10^{-3}$ and give
	\begin{align}
		b_{\rm eff}&=1.1405,\ 1.1306,\ 1.1249\quad\text{at}\nonumber\\
		(\beta_2,\gamma)&=(100,0.05),\ (100,0.07),\ (400,0.05),
	\end{align}
	all below the corresponding $b^{\rm LLL}$, with $w_{\rm LLL}=\|P_{\rm LLL}\psi\|_2^2=0.9999$,
	$0.9995$, and $0.9984$.  The third state lies just above the residual gate; its energy changed by
	$4\times10^{-6}$ over the last $2\times10^4$ iterations.  The gap $b^{\rm LLL}-b_{\rm eff}$ is $0.006$ at $\Lambda=0.25$, $0.011$ at
	$\Lambda=0.49$, and $0.022$ at $\Lambda=1$: Landau-level mixing lowers $b$ in proportion to the
	interaction energy.  The production states from triangular seeds, by contrast, lay above the LLL
	line, e.g.\ $b_{\rm eff}=1.158$ at $(100,0.05)$ with $\mathcal R=2\times10^{-2}$; they had not
	converged and are superseded.  In the LLL regime the energy-based contact factor is therefore
	bracketed by $1\le b_{\rm eff}\le b^{\rm LLL}(\gamma)$, with the upper end approached as
	$\Lambda\to0$.
	
\begin{figure}[tbp]
		\centering
		\includegraphics[width=\columnwidth]{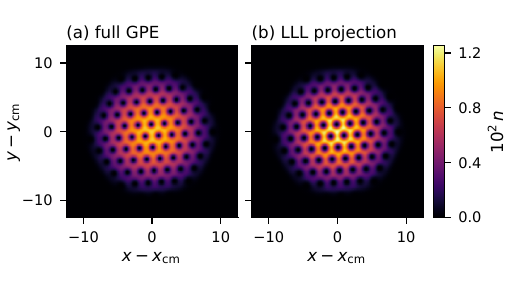}
		\caption{(a)~Density of the GPE state relaxed from the LLL minimizer and (b)~density of its normalized LLL
			projection at $\beta_2=400$, $\gamma=0.05$ ($\Lambda=1$), on one color scale; $w_{\rm LLL}=0.9984$.  Coordinates are
			measured from the center of mass.}
		\label{fig:projection}
	\end{figure}

	Figure~\ref{fig:projection} compares the state at $(\beta_2,\gamma)=(400,0.05)$, where Landau-level
	mixing is largest among the three, with its LLL projection; the projection retains the lattice and
	the envelope, with a maximal local density difference of $13\%$ of the peak.  The radii give a second estimate of the
	contact factor.  Along the vortex branch at $\beta_2=400$, $\gamma R_{90}$ decreases from $0.384$ at $\gamma=0.05$ to $0.362$
	at $\gamma=0.10$, which by Eq.~\eqref{eq:universal} corresponds to $b=1.11$ and $1.05$; the energies of the same states
	give $b_{\rm eff}=1.12$ and $1.08$.
	
	\subsection{Vortex-free droplets, \texorpdfstring{$\gamma\ge1$}{gamma >= 1}}
	\label{sec:strong}
	
\begin{figure*}[tbp]
		\centering
		\includegraphics[width=0.88\textwidth]{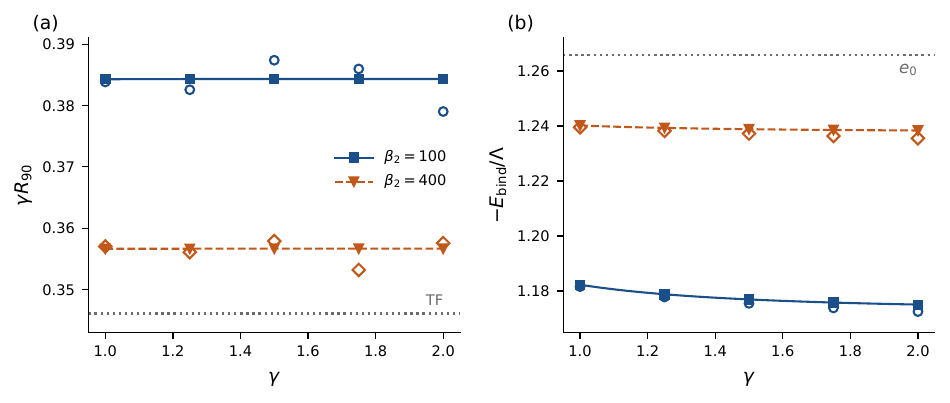}
		\caption{Compact branch for $1\le\gamma\le2$.  Filled symbols: resolved runs ($L=3/\gamma$,
			$N=768$, $R_{90}$ on $46$--$49$ grid intervals, $\mathcal R<10^{-5}$); open symbols: production
			runs ($L=6$, $N=512$).  (a)~$\gamma R_{90}$; the dotted line is the TF value $0.3461$.
			(b)~$-E_{\rm bind}/\Lambda$; the lines are the fits of Eq.~\eqref{eq:linearfit}, written as
			$A_\beta+B_\beta/\Lambda$, and the dotted line is $e_0$.}
		\label{fig:strongscaling}
	\end{figure*}

	For $\gamma=1$--$2$ the resolved compact states are nonrotating,
	$|\langle L_z\rangle|<2\times10^{-9}$, and satisfy $\mathcal R<10^{-5}$.  The droplet is exactly
	self-similar: $\gamma R_{90}=0.3843$ ($\beta_2=100$) and $0.3567$ ($\beta_2=400$) with relative
	spread below $10^{-4}$ over the five couplings, $11.0\%$ and $3.1\%$ above the TF value $0.3461$
	(Fig.~\ref{fig:strongscaling}), and a power-law fit of $R_{90}(\gamma)$ gives the exponent $-1.000$ for both couplings.
	The energies follow
	\begin{equation}
		-E_{\rm bind}=A_\beta\Lambda+B_\beta,
		\label{eq:linearfit}
	\end{equation}
	with $A_\beta=1.1727$ and $1.2378$ and intercepts $B_\beta=0.963$ and $0.968$, maximum
	deviation $5\times10^{-3}$.  The intercept is the Landau offset: the compact droplet's own energy
	$E_1$ scales as $-A_\beta\Lambda$ up to the small trap term, and $E_{\rm bind}=E_1-1$ shifts it by
	$1$.  This offset is why a power-law fit $-E_{\rm bind}\propto\gamma^q$ gives $q=1.991$ and $1.998$
	rather than $2$, and why $-E_{\rm bind}/\Lambda=A_\beta+B_\beta/\Lambda$ in Fig.~\ref{fig:strongscaling}(b)
	decreases with $\gamma$; the term $B_\beta/\Lambda\simeq1/\Lambda$ is the last term of
	Eq.~\eqref{eq:error}.
	
	The slopes give the deficits $1-A_\beta/e_0=0.0736$ and $0.0221$.  Two couplings cannot fix
	an asymptotic law, so we solved the trap-free compact problem, whose energy per $\Lambda$ is
	the slope $A_\beta$, with the radial solver of Appendix~\ref{app:numerics} up to $\beta_2=25600$
	(Table~\ref{tab:radial}).  It reproduces the two-dimensional results at $\beta_2=100$ and $400$:
	$A_\beta=1.17266$ and $1.23791$ against $1.1727$ and $1.2378$, $\kappa_\beta=7.840$ and $9.946$
	against $7.83$ and $9.93$, and $\gamma R_{90}=0.38428$ and $0.35671$ against $0.3843$ and
	$0.3567$.  Over the five couplings the increments of $\kappa_\beta$ per factor $4$ in $\beta_2$
	decrease, $2.11$, $1.72$, $1.53$, $1.43$, toward $\frac a3\ln4=1.29$, and the combination
	$\beta_2(1-A_\beta/e_0)-0.734\ln\beta_2$ levels off near $5$.  A fit
	$\beta_2(1-A_\beta/e_0)=a_1\ln\beta_2+a_2+a_3\beta_2^{-1/3}+a_4\beta_2^{-2/3}$ gives
	$a_1=0.739$, against $a/(3e_0)=0.734$; the same fit of $\kappa_\beta$ gives a logarithmic
	coefficient $0.936$, against $a/3=0.930$.  With the coefficient $a/(2e_0)=1.10$ of a smoothing
	on the central healing length, the corresponding combination would drift from $2.29$ to $1.15$.
	The compact branch therefore approaches the vortex-free TF limit as Eq.~\eqref{eq:error}
	predicts, with the boundary-layer coefficient; at $\beta_2=100$ and $400$ the corrections beyond
	the logarithm are still sizable.
	
	\begin{table}[tbp]
		\caption{Trap-free compact droplets from the radial solver (Richardson-extrapolated; residual
			below $10^{-11}$).  $A_\beta$ is the binding energy per $\Lambda$, i.e.\ the slope of
			Eq.~\eqref{eq:linearfit}; $\kappa_\beta$ is the kinetic energy times $\beta_2/\Lambda$; the last
			column is $c_1(\beta_2)=\beta_2(1-A_\beta/e_0)-0.734\ln\beta_2$.}
		\label{tab:radial}
		\begin{ruledtabular}
			\begin{tabular}{rcccc}
				$\beta_2$ & $A_\beta$ & $1-A_\beta/e_0$ & $\kappa_\beta$ & $c_1(\beta_2)$\\ \hline
				$100$ & $1.17266$ & $7.36\times10^{-2}$ & $7.840$ & $3.98$\\
				$400$ & $1.23791$ & $2.21\times10^{-2}$ & $9.946$ & $4.42$\\
				$1600$ & $1.25785$ & $6.30\times10^{-3}$ & $11.666$ & $4.66$\\
				$6400$ & $1.26361$ & $1.76\times10^{-3}$ & $13.194$ & $4.80$\\
				$25600$ & $1.26522$ & $4.82\times10^{-4}$ & $14.624$ & $4.88$\\
			\end{tabular}
		\end{ruledtabular}
	\end{table}
	
	\section{Dimensional reduction at critical rotation}
	\label{sec:protect}
	
	The one-body operator at $\Omega=1$ separates into the Landau Hamiltonian in the plane and the
	axial oscillator.  We record the resulting spectrum, which is
	standard~\cite{Ho2001,Fetter2009,AftalionBlancNier2006}.
	
	\begin{fact}[Lowest manifold at critical rotation]\label{fact:spectrum}
		Let $h=\frac12(-i\nabla_\perp-\mathbf A)^2+\frac12(-\partial_z^2+\omega_z^2z^2)$ on
		$L^2(\mathbb R^3)$, with $\mathbf A=(-y,x,0)$.  The spectrum of $h$ is
		$\{2j+1+\omega_z(k+\frac12):\,j,k=0,1,\dots\}$; its lowest eigenspace is
		${\rm LLL}\otimes\chi_0$, with eigenvalue $E_0$ and gap $\Delta=\min(2,\omega_z)$ to the rest of
		the spectrum.
	\end{fact}
	
	\begin{proposition}[Gap bound and product states]\label{prop:lllchi}
		(i)~For every normalized $\Psi$, with $P_0$ the projector onto
		${\rm LLL}\otimes\chi_0$ and $w_0=\|P_0\Psi\|_2^2$,
		\begin{equation}
			E_{\rm bind}[\Psi]\ge\Delta\,(1-w_0)+\frac{g_3}{2}\int\rho^2\,\dd\mathbf x-\frac{G_C}{2}\Dens_3[\rho].
			\label{eq:gapbound}
		\end{equation}
		(ii)~For $\Psi=\psi\otimes\chi_0$,
		\begin{align}
			E^{(3)}_1[\psi\otimes\chi_0]={}&\frac{\omega_z}{2}+K_A[\psi]+\frac{\beta_2}{2}\intR|\psi|^4\dd\rr\nonumber\\
			&-\frac{G_C}{2}\Dens_K[|\psi|^2],
			\label{eq:Eq2D}
		\end{align}
		where $\Dens_K$ is Eq.~\eqref{eq:Dens} with $1/|\rr-\rr'|$ replaced by the transverse-averaged
		kernel $K_{l_z}$ of Appendix~\ref{app:q2d}.  Since $K_{l_z}(\rr)<1/|\rr|$, every state of the form
		$\psi\otimes\chi_0$ obeys $E_{\rm bind}\ge-e_0\Lambda$.
	\end{proposition}
	\begin{proof}
		By Fact~\ref{fact:spectrum},
		$K_A+K_z=\langle\Psi,h\Psi\rangle\ge E_0w_0+(E_0+\Delta)(1-w_0)$, and (i) follows from
		Eq.~\eqref{eq:E3}.  For (ii), insert the product into Eq.~\eqref{eq:E3}: the axial energy is
		$\omega_z/2$, the contact term gives $\beta_2$, and the Newton term gives the averaged kernel.  The
		last statement repeats the proof of Proposition~\ref{prop:bounds} with $\Dens_K\le\Dens$.
	\end{proof}
	
	The lower bound $-e_0\Lambda$ of part~(ii) is proved only for product states.  A general $\Psi$
	obeys only the Lane--Emden bound of Fact~\ref{lem:LE} below, which in units of $\Lambda$ grows
	as $(\beta_2/\theta)^{1/4}$, because a state that leaves $\chi_0$ may compress along $z$.
	Combined with an upper bound on the minimum, Eq.~\eqref{eq:gapbound} nevertheless controls the
	weight outside the protected manifold.
	
	\begin{corollary}[Weight outside ${\rm LLL}\otimes\chi_0$]\label{cor:weight}
		Let $\Psi$ be a normalized state at $\Omega=1$ whose interaction energy obeys the planar bound,
		$\frac{g_3}{2}\int\rho^2-\frac{G_C}{2}\Dens_3[\rho]\ge-e_0\Lambda$, and let $\psi\otimes\chi_0$ be a
		product state with $E_{\rm bind}[\psi\otimes\chi_0]\le-e_0\Lambda/b'$.  If
		$E_{\rm bind}[\Psi]\le E_{\rm bind}[\psi\otimes\chi_0]$, in particular if $\Psi$ minimizes
		Eq.~\eqref{eq:E3}, then
		\begin{equation}
			1-w_0\le\frac{e_0\Lambda\,(1-b'^{-1})}{\Delta}.
			\label{eq:weight}
		\end{equation}
	\end{corollary}
	\begin{proof}
		$\Delta(1-w_0)-e_0\Lambda\le E_{\rm bind}[\Psi]\le E_{\rm bind}[\psi\otimes\chi_0]\le-e_0\Lambda/b'$,
		by Eq.~\eqref{eq:gapbound} with the planar bound, the energy ordering, and the choice of the
		product state.
	\end{proof}
	
	By Lemma~\ref{lem:recovery} and Eq.~\eqref{eq:bshift} below, LLL product states give
	$b'\simeq b_A+2\sqrt{2\pi}\,\eta$, so Eq.~\eqref{eq:weight} reads
	$1-w_0\lesssim0.14\,e_0\Lambda/\Delta$ for small $\eta$.  The hypothesis on the interaction energy holds for product states by
	Proposition~\ref{prop:lllchi}(ii) and is not proved for general $\Psi$.  It can be removed by spending part of the axial energy
	on the compression that a state leaving $\chi_0$ may undergo.  Let $\mathcal F(\theta,\eta)$ be minus
	the infimum, in units of $e_0\Lambda$, of Eq.~\eqref{eq:axisymE} without its first line.  This is the in-plane TF functional with the full axial structure and the exact Newton kernel;
	Table~\ref{tab:axisym} lists its values.  The resulting bounds do not need the rotation, and we state them
	also for the \emph{free gas}, defined by Eq.~\eqref{eq:E3} without the in-plane trap and the rotation term, with energies measured from
	$\omega_z/2$.
	
	\begin{proposition}[Weight bounds without a hypothesis on the interaction]\label{prop:uncond}
		Let $0<t<1$.  (i)~For every normalized $\Psi$ at $\Omega=1$,
		\begin{equation}
			E_{\rm bind}[\Psi]\ge t\,\Delta\,(1-w_0)-e_0\Lambda\,
			\mathcal F\Big(\frac{\theta}{1-t},\,\eta\Big).
			\label{eq:uncond1}
		\end{equation}
		(ii)~Let $w_{\rm ax}$ be the weight of $\Psi$ in $\chi_0$.  At $\Omega=1$ and for the free gas,
		\begin{equation}
			E_{\rm bind}[\Psi]\ge t\,\omega_z\,(1-w_{\rm ax})-e_0\Lambda\,
			\mathcal F\Big(\frac{\theta}{1-t},\,\eta\Big).
			\label{eq:axial1}
		\end{equation}
		Consequently, if $E_{\rm bind}[\Psi]\le E_{\rm bind}[\psi\otimes\chi_0]\le-e_0\Lambda/b'$ for a product
		state $\psi\otimes\chi_0$, then
		\begin{align}
			1-w_0&\le\inf_{0<t<1}\frac{e_0\Lambda\,\big[\mathcal F\big(\theta/(1-t),\eta\big)-b'^{-1}\big]}{t\,\Delta},\label{eq:uncond2}\\
			1-w_{\rm ax}&\le\inf_{0<t<1}\frac{e_0\Lambda\,\big[\mathcal F\big(\theta/(1-t),\eta\big)-b'^{-1}\big]}{t\,\omega_z},\label{eq:axial2}
		\end{align}
		the first at $\Omega=1$ and the second in both cases.
	\end{proposition}
	\begin{proof}
		Write $E_{\rm bind}=X_\perp+(K_z-\omega_z/2)+I$, with $I$ the interaction energy and $X_\perp$ the in-plane one-body energy, which is
		$K_A-1$ at $\Omega=1$ and $\frac12\int|\nabla_\perp\Psi|^2$ in the free gas.  In both cases $X_\perp\ge0$.  Split off the fraction $t$ of the
		one-body terms.  At $\Omega=1$, $X_\perp+K_z-\omega_z/2\ge\Delta(1-w_0)$ by Fact~\ref{fact:spectrum}; in both cases
		$K_z-\omega_z/2\ge\omega_z(1-w_{\rm ax})$.  What remains is at least $(1-t)(K_z-\omega_z/2)+I$, which depends on $\Psi$ only
		through $\int|\partial_z\Psi|^2$ and $\rho$, and $\int|\partial_z\Psi|^2\ge\int|\partial_z\sqrt\rho|^2$
		because $|\partial_z|\Psi||\le|\partial_z\Psi|$.  Replace $\rho(\cdot,z)$, for each $z$, by its
		symmetric decreasing rearrangement in the plane.  This leaves $\int\rho^2$ and $\int z^2\rho$
		unchanged.  It does not increase $\int|\partial_z\sqrt\rho|^2$, because the rearrangement is
		nonexpansive in $L^2$ (Theorem~3.5 of Ref.~\cite{LiebLoss2001}), so that difference quotients in $z$
		do not grow.  It does not decrease $\Dens_3[\rho]$, by Riesz's rearrangement inequality applied to
		each pair of slices $(z,z')$, whose kernel $[|\rr-\rr'|^2+(z-z')^2]^{-1/2}$ is symmetric decreasing in
		$\rr-\rr'$ (Theorem~3.7 of Ref.~\cite{LiebLoss2001}).  In the scaled variables of
		Appendix~\ref{app:axisym} the result is Eq.~\eqref{eq:axisymE} without its first line and with its axial
		terms multiplied by $1-t$.  At fixed $\eta=\gamma l_z$ this is the same functional at
		$\theta/(1-t)$, whose infimum is $-e_0\Lambda\,\mathcal F(\theta/(1-t),\eta)$.  The last statement
		follows as in Corollary~\ref{cor:weight}.
	\end{proof}
	
	For states even in $z$ the gap $\omega_z$ in Eqs.~\eqref{eq:axial1} and~\eqref{eq:axial2} becomes $2\omega_z$.
	The proof uses the $1/r$ kernel only through its positivity and
	its decrease with $|\rr-\rr'|$ at each axial separation, so the proposition holds for every
	kernel with these two properties, with $\mathcal F$ recomputed.
	
	\begin{corollary}[Limit of large $\beta_2$]\label{cor:uniform}
		For every $\eta\ge0$, $\mathcal F(\theta,\eta)\le\mathcal F(\theta,0)$, and $-e_0\mathcal F(\theta,0)$ is the infimum
		of the reduced functional~\eqref{eq:reduced} without its thickness term.  Hence, for every
		normalized $\Psi$ at $\Omega=1$ or in the free gas,
		\begin{equation}
			E_{\rm bind}[\Psi]\ge-e_0\Lambda\,\mathcal F\Big(\frac{\Lambda}{\omega_z},0\Big),
			\label{eq:floor}
		\end{equation}
		and Eqs.~\eqref{eq:uncond2} and~\eqref{eq:axial2} hold with $\mathcal F(\theta/(1-t),\eta)$ replaced by $\mathcal F(\theta/(1-t),0)$.
		At fixed $\Lambda$ and $\omega_z$ the bounds then depend on $\beta_2$ only through $b'$, and as $\beta_2\to\infty$ there are product states with $b'\to b_A$ at
		$\Omega=1$ and $b'\to1$ in the free gas.
	\end{corollary}
	\begin{proof}
		In Eq.~\eqref{eq:axisymE} without its first line, $\eta$ enters only the kernel
		$[|\mathbf s-\mathbf s'|^2+\eta^2(\xi-\xi')^2]^{-1/2}$, which decreases with $\eta$ at every pair of points.  The
		energy of every $\phi$ is therefore lowest at $\eta=0$, and so is the infimum.  At $\eta=0$ the attraction depends
		on the areal density alone and no in-plane derivative is present, so the axial minimization can be done at each point
		$\mathbf s$; by Eq.~\eqref{eq:halpha} it gives the first and last terms of Eq.~\eqref{eq:reduced}.  Equation~\eqref{eq:floor}
		is the case $t=0$ of the preceding proof, and the bounds follow from Eqs.~\eqref{eq:uncond2} and~\eqref{eq:axial2}.  At fixed $\Lambda$ and $\omega_z$ both
		$\gamma=(\Lambda/\beta_2)^{1/2}$ and $\eta=\gamma l_z$ vanish as $\beta_2\to\infty$.  The product states are those of Lemma~\ref{lem:recovery} at $\Omega=1$ and the smoothed TF profile of
		Estimate~\ref{est:upper} in the free gas, whose kinetic energy is $O(\Lambda\ln\beta_2/\beta_2)$.
	\end{proof}
	
	In this limit the radius of the cloud grows as $\beta_2^{1/2}$ and the local interaction energy $\beta_2n$ stays the same: the gas can be made arbitrarily large at a given $\Lambda$ without leaving the plane.  With $b'=b_A$ the limiting bound on
	$1-w_0$ is $0.07$, $0.05$, and $0.03$ at $\Lambda=0.25$ and $0.98$, $0.48$, and $0.20$ at $\Lambda=1$ for $\omega_z=2.5$, $5$, and
	$20$; at $(\Lambda,\omega_z)=(1,2.5)$ it carries almost no information.  The bound on $1-w_{\rm ax}$ is smaller by $\Delta/\omega_z$, a factor of $10$ at $\omega_z=20$.
	
	The function $\mathcal F(\theta,\eta)$ is computed with the axisymmetric solver of Appendix~\ref{app:axisym} and
	$\mathcal F(\theta,0)$ with the radial one (Appendix~\ref{app:axial}).  A computed minimum lies above the true infimum, up to
	discretization error, so incomplete minimization can only underestimate $\mathcal F$, and the bounds are evaluated here to numerical accuracy,
	not as rigorous numbers.  In Table~\ref{tab:corollary} the infimum is taken over $t=0.4,0.5,\dots,0.9$ at $\beta_2=100$ and over $t=0.5$, $0.6$, and $0.7$ at $\beta_2=400$; every
	$t$ gives a valid bound.  An error of $10^{-3}$ in $\mathcal F$ would move these bounds by about $10^{-3}$.
	
	\emph{Three-dimensional states.}  Table~\ref{tab:corollary} tests the bounds on states at $\Omega=1$ and
	$\omega_z=2.5$, $5$, and $20$, where $\Delta=2$, for $\Lambda=0.25$ and $1$ at $\beta_2=100$ and for
	$\Lambda=1$ at $\beta_2=400$.  At $\beta_2=100$ each case was started from an LLL lattice seed and from
	a compact seed, and the table lists the state of lower energy.  At $\beta_2=400$ only LLL seeds were
	used, because the lowest nonrotating state there is not bound (see below).  We call these the lowest computed states and do not claim that they are the ground states (Appendix~\ref{app:cartesian}).
	The bounds do not require the ground state: they apply to every state below the optimized product state, and every computed
	state is, by $0.002$--$0.10$ in $E_{\rm bind}$.  A better minimization can gain only a limited
	amount: Eq.~\eqref{eq:uncond1} at $t\to0$ places the infimum at most
	$11$--$14\%$ below the energies computed at $\beta_2=100$.
	At $\beta_2=400$ LLL minimizations from different numbers of zeros agree to $1.2\times10^{-5}$ in energy, and a finer grid changes the weights by less than
	$0.2\%$ (Appendix~\ref{app:cartesian}).
	The hypothesis of Corollary~\ref{cor:weight} also holds in all nine cases, but its margin shrinks with
	$\beta_2$.  Since $\mathcal F$ exceeds $1$ at large $\beta_2$, the hypothesis need
	not hold there, and Proposition~\ref{prop:uncond} is the statement to use.
	
\begin{figure}[tbp]
		\centering
		\includegraphics[width=\columnwidth]{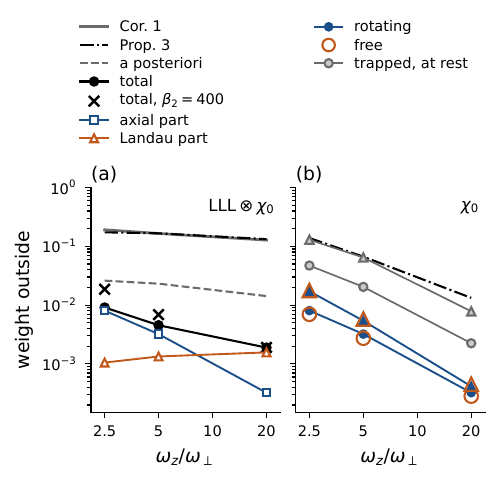}
		\caption{Weights at $\Lambda=1$ against the aspect ratio.  (a)~Weight of the states of
			Table~\ref{tab:corollary} outside ${\rm LLL}\otimes\chi_0$ at $\beta_2=100$: total $1-w_0$ (circles), axial part (outside
			$\chi_0$, squares), and Landau part (in $\chi_0$, outside the LLL, triangles); crosses: total at $\beta_2=400$.  Solid gray: bound of
			Corollary~\ref{cor:weight} with $b'$ from the LLL product state; dash-dotted: Eq.~\eqref{eq:uncond2}; dashed: Eq.~\eqref{eq:gapbound}
			with the computed interaction energy.  (b)~Weight outside $\chi_0$ at $\beta_2=100$ (circles) and $400$ (triangles): vortex-rich states at $\Omega=1$ (blue, filled),
			free droplets (orange, open), and the gas at rest in the trap (gray).  Dash-dotted: Eq.~\eqref{eq:axial2} at $\beta_2=100$.}
		\label{fig:weight}
	\end{figure}

	The weight outside ${\rm LLL}\otimes\chi_0$ lies $8$--$210$ times below the bounds~\eqref{eq:weight} and~\eqref{eq:uncond2}
	[Fig.~\ref{fig:weight}(a)].  It has two
	parts.  The axial part, the weight outside $\chi_0$, falls as $\omega_z^{-1.3}$ to $\omega_z^{-1.9}$
	between $\omega_z=2.5$ and $20$, approaching the $\omega_z^{-2}$ of second-order perturbation theory, and lies $14$--$120$ times below
	Eq.~\eqref{eq:axial2}.  The Landau part,
	the weight in $\chi_0$ outside the LLL, is $1.1$--$1.6\times10^{-3}$ at $\Lambda=1$ and dominates at
	$\omega_z=20$.  Between $\Lambda=0.25$ and $1$ at $\beta_2=100$ it grows by factors of $11$--$14$, close to
	the $16$ of second-order perturbation theory.  One reason why the bounds lie far above this part is that they use the gap $\Delta=2$, whereas the sixfold symmetry of the triangular lattice
	couples the LLL only to the Landau levels $j=6,12,\dots$, which lie at least $12$ above it.  For a large planar cloud with this lattice, second-order perturbation theory gives the Landau weight
	$2.25\times10^{-3}\Lambda^2$, i.e.\ $1.4\times10^{-4}$ at $\Lambda=0.25$, against $0.9$--$1.1\times10^{-4}$ in the computed states; at
	$(\beta_2,\Lambda,\omega_z)=(100,0.25,20)$ the level $j=6$ holds $75\%$ of it.  In second order both admixtures depend on the local
	interaction energy per particle, which is of order $\Lambda$, and not separately on $\beta_2$.  From $\beta_2=100$ to $400$ at $\Lambda=1$, $R_{90}$
	grows from $4.1$--$4.5$ to $7.5$--$7.9$ and the number of vortices inside it from about $20$ to nearly
	$60$, yet the Landau part, $1.4$--$1.5\times10^{-3}$, stays in the range found for the smaller cloud.
	
	\emph{What the rotation contributes.}  Table~\ref{tab:control} and Fig.~\ref{fig:weight}(b) compare the vortex-rich states with two nonrotating gases at the
	same couplings.  The first is the lowest real state in the trap, which has $\langle L_z\rangle=0$ and whose energy does not depend on $\Omega$.  It continues the compact branch to
	small $\Lambda$, where the trap and not the attraction confines it: $E_{\rm bind}>0$ at $\Lambda=0.25$
	and at $\beta_2=400$.  Its weight outside $\chi_0$ is $6$--$68$ times that of the vortex-rich states.
	The second is the free droplet.  Its weight outside $\chi_0$ is $0.85$--$1.09$ times that of the vortex-rich states at the nine parameter
	sets with $\Lambda\le1$, and its radius $R_{90}$ is within $7\%$ of theirs.  The low axial excitation at critical rotation is therefore not an effect of the
	vortices or of the Landau degeneracy.  It comes from the cancellation of the trap, which leaves the attraction to fix the density.  The two weights are close but not identical.  In second
	order the axial weight is proportional to $\int n^3$, and for $\beta_2\to\infty$ at $\Lambda\ll1\ll\omega_z$ the ratio of the vortex-rich to the free value tends to
	$c_3/b_A^4=0.79$, where $c_3=\langle n^3\rangle_{\rm cell}/\langle n\rangle_{\rm cell}^3=1.423$ for the triangular lattice.  At $\omega_z=20$ and $\Lambda=1$ the computed ratio is $1.14$ at $\beta_2=100$ and
	$0.92$ at $\beta_2=400$.
	
	The densities show the same.  The trap holds the gas at rest at
	$R_{90}=2.3$--$3.3$, against $4.1$--$8.6$ for the vortex-rich states.  Its contact energy per particle follows
	the TF law of a trapped gas, $\beta_2n(0)\to(\beta_2/\pi)^{1/2}$ for $\beta_2\to\infty$ at fixed $\Lambda$, whereas
	$\beta_2n(0)\simeq f(0)\Lambda/b^2$ after coarse graining on the vortex-rich branch and with $b=1$ in the free droplet, independent of $\beta_2$.  In second order the axial weight scales as
	$(\beta_2n/\omega_z)^2$.  In the trap at rest it should therefore grow in proportion to $\beta_2$, and from $\beta_2=100$ to $400$ at $\Lambda=1$ it grows by factors of $3.5$, $3.2$, and $2.7$ at
	$\omega_z=20$, $5$, and $2.5$, approaching $4$ as the admixture becomes perturbative.  This is the condition $\beta_2\ll\pi\omega_z^2$ of the gas at rest, which
	critical rotation removes.
	
	The condition that remains, $\Lambda\ll\omega_z$, still limits the atom number.  At fixed interaction strengths added atoms raise $\beta_2$ and $\Lambda$ in proportion and leave $\gamma$ unchanged
	(Sec.~\ref{sec:experiment}).  In second order the axial weight then grows with the square of the atom number at critical rotation and linearly in the trap at rest.  The rows
	$(\beta_2,\Lambda)=(100,0.25)$ and $(400,1)$ of Table~\ref{tab:control} have the same $\gamma=0.05$ and differ by a factor of four in atom number: the axial weight of the vortex-rich states grows by factors of $17$--$18$ between them, that
	of the gas at rest by $2.7$--$4.9$.  The rotating gas starts from a weight $49$--$68$ times smaller than that of the gas at rest and is still $7$--$19$ times below it at the larger number.
	
	At fixed $\Lambda$ the axial weight has not reached its limit within our range of $\beta_2$.  It grows by factors of $1.3$, $1.7$, and $2.1$ on the vortex-rich branch from
	$\beta_2=100$ to $400$ at $\omega_z=20$, $5$, and $2.5$, because the
	thickness shift of Eq.~\eqref{eq:bshift} below, which dilutes the cloud, decreases only as $\beta_2^{-1/2}$.  The free droplet, which is easier to compute,
	shows where this leads.  At $\Lambda=1$ and $\omega_z=20$ its axial weight is $2.8$, $4.5$, and $5.6\times10^{-4}$ at $\beta_2=100$, $400$, and $1600$ and tends to $6.9\times10^{-4}$,
	the value of the reduced functional~\eqref{eq:reduced} without its thickness term.  At $\omega_z=2.5$, where $\theta=0.4$ is not small, it is $0.7\%$, $1.8\%$, and $3.2\%$ and tends to $9.7\%$.  We expect the
	vortex-rich states to follow, so their weight of less than $2\%$ is a statement about $\beta_2\le400$ and not about the limit $\beta_2\to\infty$.
	
	\begin{table*}[tbp]
		\caption{\label{tab:corollary}Weight outside ${\rm LLL}\otimes\chi_0$ of the lowest computed
			three-dimensional GPE states at $\Omega=1$ ($\Delta=2$), split into the axial part (outside $\chi_0$)
			and the Landau part (in $\chi_0$, outside the LLL).  $I$ is the interaction energy
			$\frac{g_3}{2}\int\rho^2-\frac{G_C}{2}\Dens_3[\rho]$; ``a post.'' is Eq.~\eqref{eq:gapbound} solved for
			$1-w_0$ with the computed $I$, $(E_{\rm bind}-I)/\Delta$; ``Cor.'' is Eq.~\eqref{eq:weight} with $b'$
			from the LLL product state; ``uncond.'' is Eq.~\eqref{eq:uncond2} with the same $b'$.  Grids and
			stopping criteria are in Appendix~\ref{app:cartesian}; final residuals are $10^{-6}$--$2\times10^{-5}$ at
			$\beta_2=100$ and $1$--$2\times10^{-4}$ at $\beta_2=400$.}
		\begin{ruledtabular}
			\begin{tabular}{ccccccccccc}
				$\beta_2$ & $\Lambda$ & $\omega_z$ & $\eta$ & $1-w_0$ & axial & Landau & $I/(-e_0\Lambda)$ & a post. & Cor. & uncond.\\
				\hline
				$100$ & $0.25$ & $2.5$ & $0.032$ & $1.08\times10^{-3}$ & $9.9\times10^{-4}$ & $9.2\times10^{-5}$ & $0.805$ & $0.0031$ & $0.037$ & $0.039$\\
				$100$ & $0.25$ & $5$   & $0.022$ & $3.95\times10^{-4}$ & $3.0\times10^{-4}$ & $9.9\times10^{-5}$ & $0.819$ & $0.0021$ & $0.033$ & $0.034$\\
				$100$ & $0.25$ & $20$  & $0.011$ & $1.34\times10^{-4}$ & $2.4\times10^{-5}$ & $1.1\times10^{-4}$ & $0.843$ & $0.0011$ & $0.027$ & $0.028$\\
				$100$ & $1$    & $2.5$ & $0.063$ & $9.12\times10^{-3}$ & $8.1\times10^{-3}$ & $1.1\times10^{-3}$ & $0.783$ & $0.026$  & $0.192$ & $0.174$\\
				$100$ & $1$    & $5$   & $0.045$ & $4.55\times10^{-3}$ & $3.2\times10^{-3}$ & $1.3\times10^{-3}$ & $0.810$ & $0.023$  & $0.166$ & $0.167$\\
				$100$ & $1$    & $20$  & $0.022$ & $1.89\times10^{-3}$ & $3.2\times10^{-4}$ & $1.6\times10^{-3}$ & $0.844$ & $0.014$  & $0.128$ & $0.133$\\
				$400$ & $1$ & $2.5$ & $0.032$ & $1.87\times10^{-2}$ & $1.7\times10^{-2}$ & $1.4\times10^{-3}$ & $0.928$ & $0.052$ & $0.148$ & $0.297$\\
				$400$ & $1$ & $5$ & $0.022$ & $6.89\times10^{-3}$ & $5.4\times10^{-3}$ & $1.5\times10^{-3}$ & $0.905$ & $0.036$ & $0.132$ & $0.250$\\
				$400$ & $1$ & $20$ & $0.011$ & $1.90\times10^{-3}$ & $4.1\times10^{-4}$ & $1.5\times10^{-3}$ & $0.884$ & $0.017$ & $0.109$ & $0.159$\\
			\end{tabular}
		\end{ruledtabular}
	\end{table*}
	
	\begin{table}[tbp]
		\caption{Weight outside the axial ground state $\chi_0$, $1-w_{\rm ax}$, of rotating and nonrotating states at equal couplings.  Vortex: vortex-rich states of
			Table~\ref{tab:corollary} and, in the last two rows, single-vortex states of Sec.~\ref{sec:exchangeshift}, which lie next to the branch exchange.  At rest: lowest real
			state in the trap, $\langle L_z\rangle=0$.  Free: droplet without in-plane trap and rotation.}
		\label{tab:control}
		\begin{ruledtabular}
			\begin{tabular}{cccccc}
				$\beta_2$ & $\Lambda$ & $\omega_z$ & vortex & at rest & free\\ \hline
				$100$ & $0.25$ & $2.5$ & $9.9\times10^{-4}$ & $4.8\times10^{-2}$ & $9.2\times10^{-4}$\\
				$100$ & $0.25$ & $5$ & $3.0\times10^{-4}$ & $1.8\times10^{-2}$ & $2.8\times10^{-4}$\\
				$100$ & $0.25$ & $20$ & $2.4\times10^{-5}$ & $1.6\times10^{-3}$ & $2.3\times10^{-5}$\\
				$100$ & $1$ & $2.5$ & $8.1\times10^{-3}$ & $4.7\times10^{-2}$ & $7.0\times10^{-3}$\\
				$100$ & $1$ & $5$ & $3.2\times10^{-3}$ & $2.0\times10^{-2}$ & $2.7\times10^{-3}$\\
				$100$ & $1$ & $20$ & $3.2\times10^{-4}$ & $2.2\times10^{-3}$ & $2.8\times10^{-4}$\\
				$400$ & $1$ & $2.5$ & $1.7\times10^{-2}$ & $1.3\times10^{-1}$ & $1.8\times10^{-2}$\\
				$400$ & $1$ & $5$ & $5.4\times10^{-3}$ & $6.5\times10^{-2}$ & $5.8\times10^{-3}$\\
				$400$ & $1$ & $20$ & $4.1\times10^{-4}$ & $7.8\times10^{-3}$ & $4.5\times10^{-4}$\\ \hline
				$100$ & $3.6$ & $20$ & $2.8\times10^{-3}$ & $4.5\times10^{-3}$ & $2.3\times10^{-3}$\\
				$100$ & $3.4$ & $50$ & $5.7\times10^{-4}$ & $9.4\times10^{-4}$ & $4.8\times10^{-4}$\\
			\end{tabular}
		\end{ruledtabular}
	\end{table}
	
	In the plane the vortex-rich state and the free droplet differ completely, and this is what the rotation contributes.  In the free droplet the in-plane
	kinetic energy is $\kappa_\beta\Lambda/\beta_2$ (Table~\ref{tab:radial}), small because the cloud is large, and the in-plane one-body spectrum has no gap.  At critical rotation the
	one-body energy is quantized in units of $2$, the lowest level is infinitely degenerate, and a cloud of any radius fits into it at no one-body cost.  For
	$\Lambda\ll\Delta$ the gas is thus confined to ${\rm LLL}\otimes\chi_0$, a manifold on which the condensate wave function is determined by the zeros of an
	analytic function, and the price is the contact factor $b\simeq b_A$.  The compact droplet is not limited by the Landau gap: its
	$\Lambda$ can take any value, and its
	planarity must be required separately, $|\mu|\ll\omega_z$ or $\theta\ll1$; the compact droplets of
	Sec.~\ref{sec:strong}, with $|\mu|$ from about $250$ to several thousand, violate this for any
	realistic aspect ratio.  On ${\rm LLL}\otimes\chi_0$ the only
	trace of the third dimension is the kernel $K_{l_z}$, whose leading effect
	(Lemma~\ref{lem:trace} below) is the contact shift
	\begin{equation}
		b\;\to\;b+2\sqrt{2\pi}\,\gamma\,l_z=b+2\sqrt{2\pi}\,\eta .
		\label{eq:bshift}
	\end{equation}
	At $(\beta_2,\gamma)=(400,0.05)$ and $\omega_z=100$ the shift is $0.025$, larger than the edge
	deficit $b_A-b^{\rm LLL}=0.013$ of Eq.~\eqref{eq:bLLLfit}.  The energy is therefore a poorer measure
	of planarity
	than the weight on this branch too: at $\Lambda=1$ the states of Table~\ref{tab:corollary} bind less
	than $e_0\Lambda/b_A$ by $5\%$, $10\%$, and $14\%$ at $\beta_2=100$ and $\omega_z=20$, $5$, and
	$2.5$, and by
	$1$--$2\%$ at $\beta_2=400$, i.e.\ $b_{\rm eff}=1.17$--$1.35$.
	
	\section{Nonrotating droplets: from the sheet to the Lane--Emden sphere}
	\label{sec:dimred}
	
	For $\gamma>\gamma_c$ the lowest state at critical rotation does not rotate (Sec.~\ref{sec:exchangesec}).  The Landau gap does not limit this compact branch.  Its chemical
	potential, $|\mu|\simeq2e_0\Lambda$, exceeds $\omega_z$ once $\theta\gtrsim0.4$.  Its thickness enters the
	energy already at first order in $\eta$, long before its axial state changes, and both effects shift the coupling at which the last vortex leaves.  We follow its TF
	energy from the
	planar sheet to the Lane--Emden sphere.
	
	\subsection{Local and fractional Thomas--Fermi problems}
	\label{sec:localfrac}
	
	Dropping the kinetic, trap, and rotation terms of Eq.~\eqref{eq:E3} leaves the trap-free
	three-dimensional TF functional
	$\mathcal E_3[\rho]=\frac{g_3}{2}\int\rho^2\dd\mathbf x-\frac{G_C}{2}\Dens_3[\rho]$.  Its minimizer
	is classical: it is the polytrope of index $1$~\cite{Chandrasekhar1939}, whose role as the TF
	limit of a self-gravitating condensate is discussed in Ref.~\cite{Chavanis2011}.
	
	\begin{fact}[Lane--Emden droplet~\cite{AuchmutyBeals1971,Chandrasekhar1939,Chavanis2011,KainLing2010,RindlerDallerShapiro2012}]\label{lem:LE}
		Up to translation, $\mathcal E_3$ has exactly one minimizer at unit mass,
		\begin{equation}
			\rho_{\rm LE}(\mathbf x)=\frac{k^3}{4\pi^2}\,\frac{\sin k|\mathbf x|}{k|\mathbf x|}\ \
			(|\mathbf x|\le\pi/k),\qquad k^2=\frac{4\pi G_C}{g_3},
			\label{eq:LE}
		\end{equation}
		with $E_{\rm LE}=-G_C^{3/2}/(\pi g_3)^{1/2}$ and $\mu=2E_{\rm LE}$.  For every normalized $\Psi$,
		$E_{\rm bind}\ge E_{\rm LE}-\omega_z/2$.
	\end{fact}
	
	Existence and compact support are in Ref.~\cite{AuchmutyBeals1971}; rearrangement reduces to
	radial nonincreasing $\rho$~\cite{LiebLoss2001}, on whose support the Euler--Lagrange equation is
	$\nabla^2\rho+k^2\rho=0$, and the virial identities $g_3\int\rho^2=\frac13G_C\Dens_3$ and
	$g_3\int\rho^2-G_C\Dens_3=\mu$ give $E=\mu/2$ and $\Dens_3=3k/(2\pi)$.  The last statement follows
	from $K_A\ge1$ and $K_z\ge0$, i.e.\ from $K_A+K_z\ge E_0-\omega_z/2$.
	
	The three-dimensional problem is local: on the support the Euler--Lagrange equation is a
	Helmholtz equation and the exterior enters only through the matching of the Newton
	potential to $1/|\mathbf x|$.  The
	planar problem is not (Appendix~\ref{app:solver}).  Scaled to its central density and its support
	radius, the planar profile nevertheless differs from $\sin(\pi x)/(\pi x)$ by at most $0.012$
	[Fig.~\ref{fig:axial}(b)]: the nonlocal sheet problem and the local volume problem give almost the
	same shape and different constants.  They are the same Poisson problem, with the mass on a sheet
	in one case and in a volume in the other.  The first statement below is the
	Caffarelli--Silvestre extension~\cite{CaffarelliSilvestre2007} applied to the Newton potential of a
	sheet; the second, the thickness expansion, is what the reduction needs.
	
	\begin{fact}[Trace]\label{fact:trace}
		Let $n\ge0$ be integrable on $\Rtwo$ and
		$U(\rr,z)=\intR n(\rr')\,(|\rr-\rr'|^2+z^2)^{-1/2}\dd\rr'$, the Newton potential of the sheet
		$n(\rr)\delta(z)$.  Then $U$ is harmonic for $z\neq0$, even in $z$, $U(\cdot,0)=\Phi[n]$, and
		$-\partial_zU(\cdot,0^+)=2\pi n$ by Gauss's law.  Since
		$-\partial_zU(\cdot,0^+)=(-\nabla^2)^{1/2}U(\cdot,0)$
		for the bounded harmonic extension~\cite{CaffarelliSilvestre2007}, Eq.~\eqref{eq:halflap} is the
		jump condition of the three-dimensional Poisson equation across the sheet.
	\end{fact}
	
	\begin{lemma}[Thickness expansion]\label{lem:trace}
		Let the mass have the normalized even axial profile $p(z)$, $\rho=n(\rr)p(z)$.  The in-plane
		kernel has the transform
		\begin{align}
			\widehat K_p(k)&=\frac{2\pi}{k}\iint p(z)p(z')e^{-k|z-z'|}\dd z\,\dd z'\nonumber\\
			&=\frac{2\pi}{k}-2\pi d_p+\pi k\,m_p+O(k^2),
			\label{eq:Kp}
		\end{align}
		with $d_p=\iint p(z)p(z')|z-z'|\dd z\,\dd z'$ and $m_p=\iint p(z)p(z')(z-z')^2\dd z\,\dd z'$.  To
		first order the thickness adds the local term $+\pi G_Cd_p\intR n^2\dd\rr$ to the energy.  For
		$p=|\chi_0|^2$, $d_p=\sqrt{2/\pi}\,l_z$, which is Eq.~\eqref{eq:bshift}, and $m_p=l_z^2$.  For the
		planar TF profile $n=\gamma^2f(\gamma\rr)$, the two orders give
		\begin{gather}
			\begin{aligned}
				\frac{E_{\rm bind}}{-e_0\Lambda}&=\frac{1}{1+2\sqrt{2\pi}\,\eta}+c_\eta\eta^2+O(\eta^3)\\
				&=1-2\sqrt{2\pi}\,\eta+C_\eta\eta^2+O(\eta^3),
			\end{aligned}
			\label{eq:ceta}\\
			c_\eta=\frac{1}{4e_0}\int_0^\infty k^2|\hat f(k)|^2\dd k=15.24,\nonumber\\
			C_\eta=8\pi+c_\eta=40.37 .\nonumber
		\end{gather}
		The first term is exact for the contact part of the correction, including the relaxation of the
		profile; the $c_\eta$ term is evaluated on the unperturbed profile.  The expansion requires
		$\eta\ll1$.
	\end{lemma}
	\begin{proof}
		The two-dimensional transform of $(\varrho^2+z^2)^{-1/2}$ is $2\pi e^{-k|z|}/k$; expand the
		exponential.  The $k^0$ term multiplies $\intR n^2$ by Parseval's identity, so that to this order
		the scaled functional is $\frac12(1+2\sqrt{2\pi}\eta)\intR f^2-\frac12\Dens[f]$, whose minimum is
		$-e_0/(1+2\sqrt{2\pi}\eta)$ by the dilation of Sec.~\ref{sec:tffunctional}; its expansion contributes
		$(2\sqrt{2\pi})^2\eta^2=8\pi\eta^2$ at second order.  For the Gaussian,
		$z-z'$ has variance $l_z^2$.  With
		$\Dens_K[n]=\int|\hat n(\kk)|^2\widehat K_p(k)\,\dd\kk/(2\pi)^2$, the $k^1$ term changes the energy by
		$-\frac{G_C}{4}m_p\int_0^\infty k^2|\hat n(k)|^2\dd k=-\frac{\Lambda\eta^2}{4}\int_0^\infty k^2|\hat
		f(k)|^2\dd k$.
		Because $f$ vanishes linearly at its edge, $|\hat f(k)|^2=O(k^{-5})$ and the integral converges;
		the radial Hankel solver of Appendix~\ref{app:solver} gives $77.14$, unchanged when the upper
		cutoff is halved.  The $k^1$ term is of order $\eta^2$, so the change of the profile that it
		induces enters only at order $\eta^4$.
	\end{proof}
	
	Fact~\ref{fact:trace} locates the nonlocality of the planar problem: it is the exterior field of the
	sheet, which in the volume is accounted for by the local Poisson equation.  The thickness term is
	an attraction-induced repulsion, proportional to $G_C$ and not to $g_3$, and it is not small: the
	$1/r$ kernel weights wave numbers up to the inverse droplet radius, $k\simeq\pi/R_{\rm edge}$, and
	the relative correction $2\sqrt{2\pi}\eta$ reaches $5\%$ already at $l_z/R_{90}\approx0.03$.  The
	second-order coefficient is large, $C_\eta=40.37$, both because the contact part is large and
	because the edge of $f$ makes $\hat f$ decay slowly.  The exact frozen-axis problem
	(Sec.~\ref{sec:dimresults}) confirms it: the effective coefficient
	$[E_{\rm bind}/(-e_0\Lambda)-1+2\sqrt{2\pi}\eta]/\eta^2$ is $37.0$, $36.0$, and $33.4$ at
	$\eta=0.005$, $0.01$, and $0.02$, approaching $C_\eta$ with a correction of order $\eta$; the
	expansion deviates from the exact energy by $8\times10^{-5}$ at $\eta=0.005$, $4\times10^{-4}$ at
	$\eta=0.01$, and $2\%$ at $\eta=0.04$.
	
	\subsection{Axial equation of state}
	\label{sec:axialeos}
	
\begin{figure}[t]
		\centering
		\includegraphics[width=\columnwidth]{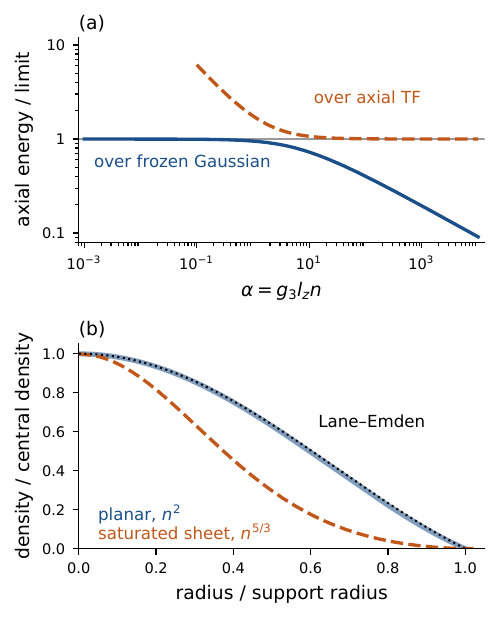}
		\caption{(a)~Axial energy per particle above the zero point, $h(\alpha)$, divided by its
			frozen-Gaussian limit $\alpha/(2\sqrt{2\pi})$ (solid), and $h+\frac12$ divided by the axial TF value
			$\frac3{10}(3\alpha/2)^{2/3}$ (dashed), from the one-dimensional problem~\eqref{eq:halpha}.
			(b)~Universal TF profiles scaled to their central density and support radius: planar problem
			($n^2$, Table~\ref{tab:constants}), saturated sheet ($n^{5/3}$, Lemma~\ref{lem:sat}), and the
			Lane--Emden sphere, Eq.~\eqref{eq:LE} (dotted).  The planar and Lane--Emden shapes differ by at most
			$0.012$; the saturated sheet vanishes as $d^{3/2}$ at its edge.}
		\label{fig:axial}
	\end{figure}

	For an in-plane density that varies slowly on the axial length, the axial profile at each point
	is the ground state of the one-dimensional problem with the local areal density $n$.  Writing
	$z=l_z\xi$ and $\Psi=(n/l_z)^{1/2}u(\xi)$ with $\int u^2\dd\xi=1$, the axial energy per unit area
	above the zero point is $\omega_zn\,h(\alpha)$, with
	\begin{align}
		h(\alpha)&=\min_u\Big\{\int\Big[\tfrac12u'^2+\tfrac12\xi^2u^2\Big]\dd\xi+\frac\alpha2\int u^4\dd\xi\Big\}-\frac12,
		\nonumber\\
		\alpha&=g_3l_zn=\sqrt{2\pi}\,\frac{\beta_2n}{\omega_z}.
		\label{eq:halpha}
	\end{align}
	The local coupling $\alpha/\sqrt{2\pi}$ is the planar chemical potential $\beta_2n$ in units of the
	axial spacing.  The two limits are the frozen Gaussian and the axial TF parabola,
	\begin{align}
		h(\alpha)&=\frac{\alpha}{2\sqrt{2\pi}}-c_2\alpha^2+O(\alpha^3),\nonumber\\
		h(\alpha)&=\frac{3}{10}\Big(\frac{3\alpha}{2}\Big)^{2/3}-\frac12+o(1),
		\label{eq:hlimits}
	\end{align}
	with $c_2=0.01096$ (Appendix~\ref{app:axial}) [Fig.~\ref{fig:axial}(a)].  The $-\frac12$ in the
	second line is the axial zero-point energy, released once the profile is a parabola.
	
	The mean axial separation in units of
	$l_z$, $\bar d(\alpha)=\iint u^2(\xi)u^2(\xi')|\xi-\xi'|\dd\xi\,\dd\xi'$, goes from $\sqrt{2/\pi}$ to
	$\frac{18}{35}(3\alpha/2)^{1/3}$.  The resulting
	energy per unit area interpolates between $\frac{\beta_2}{2}n^2$ and a term proportional to
	$n^{5/3}$: axial saturation softens the equation of state.  In the scaled variables of
	Eq.~\eqref{eq:e0def}, $n(\rr)=\gamma^2f(\gamma\rr)$, and with the thickness term of
	Lemma~\ref{lem:trace}, the reduced in-plane functional reads
	\begin{align}
		\frac{E_{\rm bind}}{\Lambda}\simeq{}&\frac1\theta\intR f\,h\big(\sqrt{2\pi}\theta f\big)\dd\mathbf s
		+\pi\eta\intR\bar d\big(\sqrt{2\pi}\theta f\big)f^2\dd\mathbf s\nonumber\\
		&-\frac12\Dens[f].
		\label{eq:reduced}
	\end{align}
	It is local in the plane and depends on $(\theta,\eta)$ only.  As $\theta\to0$ the first term tends to
	$\frac12\intR f^2$ and Eq.~\eqref{eq:e0def} is recovered.  Equation~\eqref{eq:reduced} omits three
	effects, each with a known order: the in-plane kinetic energy, of relative order
	$(\ln\beta_2)/\beta_2$ [Eq.~\eqref{eq:error}]; gradient corrections to the local axial equation of
	state, of relative order $(l_z/R)^2\sim\eta^2$; and the higher orders of Eq.~\eqref{eq:Kp}, of
	relative order $\eta^2$, Eq.~\eqref{eq:ceta}.  When $\eta$ is not small, the exact
	three-dimensional kernel must be used (Sec.~\ref{sec:dimresults}).
	
	\subsection{Three limits and their competition}
	\label{sec:limits}
	
	\emph{(I) Planar}, $\theta\ll1$: the fractional plasma problem~\eqref{eq:plasma} with exponent
	$p=1$, $E_{\rm bind}=-e_0\Lambda/b$, $\mu=2E$.  The two leading corrections have opposite signs.
	From Eqs.~\eqref{eq:hlimits}, \eqref{eq:reduced}, and~\eqref{eq:ceta},
	\begin{align}
		\frac{E_{\rm bind}}{-e_0\Lambda}&\simeq1-2\sqrt{2\pi}\,\eta+k_1\theta+C_\eta\eta^2,\nonumber\\
		k_1&=\frac{2\pi c_2}{e_0}\intR f^3\dd\mathbf s=0.410,
		\label{eq:twocorr}
	\end{align}
	with $f$ the profile of Eq.~\eqref{eq:e0def}, $\intR f^3\dd\mathbf s=7.536$, and $\eta^2=\theta/\beta_2$.
	The neglected terms are $O(\theta^2)$, $O(\eta^3)$, and the cross term $c_{\eta\theta}\,\eta\theta$
	from the axial swelling, which increases $d_p$; we do not compute $c_{\eta\theta}$ analytically, and
	the axisymmetric energies give $c_{\eta\theta}\approx-10$ (Sec.~\ref{sec:dimresults}); the
	$O(\theta^2)$ term, read off the reduced functional, is about $+0.4\,\theta^2$.  The thickness term
	weakens binding, axial saturation
	strengthens it.  Because the first grows as $\theta^{1/2}$, every quasi-two-dimensional gas first
	loses binding as $\omega_z$ is lowered.  With $B=k_1\beta_2+C_\eta$, the minimum of
	Eq.~\eqref{eq:twocorr} lies at
	\begin{equation}
		\theta_*=\frac{2\pi\beta_2}{B^2}=\frac{37.4\,\beta_2}{(\beta_2+98.5)^2},\qquad
		\text{depth }\frac{2\pi}{B}=\frac{15.3}{\beta_2+98.5};
		\label{eq:thetastar}
	\end{equation}
	for $\beta_2\to\infty$ these reduce to $37.4/\beta_2$ and $15.3/\beta_2$.  The minimum is a prediction only where the
	omitted cross term is small against the depth.  With $c_{\eta\theta}\approx-10$ it is $0.38$, $0.24$, and $0.08$ of the depth at
	$\beta_2=100$, $400$, and $1600$, so the prediction requires $\beta_2\gg10^2$; at $\beta_2=100$ and $400$ the computed energies have
	no minimum (Sec.~\ref{sec:dimresults}).
	
	\emph{(II) Axially saturated sheet}, $\theta\gg1$ with $\eta\to0$: the second line of
	Eq.~\eqref{eq:hlimits} turns the functional into
	$\frac35\intR f^{5/3}-\frac12\Dens[f]$ after rescaling.  Define
	\begin{equation}
		-e_{3/2}\equiv\inf\Big\{\tfrac35\intR f^{5/3}-\tfrac12\Dens[f]:\ f\ge0,\ \intR f=1\Big\}.
		\label{eq:e32def}
	\end{equation}
	
	\begin{lemma}[Saturated sheet]\label{lem:sat}
		Up to translation, Eq.~\eqref{eq:e32def} has exactly one minimizer; it is radial, nonincreasing,
		compactly supported, and equal to $f=(\Phi[f]-c)_+^{3/2}$, with $\mu=3E$.  The infimum of the reduced
		functional~\eqref{eq:reduced} without its thickness term is, for $\theta\to\infty$,
		\begin{equation}
			E_{\rm bind}=-\frac{16\,e_{3/2}}{9\pi}\,\frac{\Lambda^2}{\omega_z}-\frac{\omega_z}{2}\,[1+o(1)],
			\qquad e_{3/2}=3.45281 ,
			\label{eq:EII}
		\end{equation}
		and the right side without the $o(1)$ is a lower bound on it for every $\theta$.
	\end{lemma}
	\begin{proof}
		Existence and compact support follow as in Lemma~\ref{lem:unique}: the diffusion exponent $5/3$
		exceeds $3/2$~\cite{CarrilloHoffmannMaininiVolzone2018}.  Rearrangement reduces to radial
		nonincreasing $f$, for which the Euler--Lagrange condition is $f^{2/3}=(\mu+\Phi[f])_+$, so that
		$u=\Phi[f]$ solves $(-\nabla^2)^{1/2}u=2\pi(u-c)_+^{3/2}$, $c=-\mu$.  The exponent $p=\frac32$ is
		subcritical, $p<3$, and the ground state is unique for each $c$~\cite{ChanGonzalezHuangMaininiVolzone2020}.
		The equation is no longer homogeneous of degree one, but the dilation $u_c(\mathbf
		s)=c\,u_1(c^{1/2}\mathbf s)$
		maps ground states onto ground states, and the mass constraint fixes $c$.  The dilation
		$f_\lambda=\lambda^2f(\lambda\mathbf s)$ gives $\frac45\intR f^{5/3}=\frac12\Dens[f]$, and with
		$\intR f^{5/3}-\Dens[f]=\mu$ this yields $E=-\frac15\intR f^{5/3}$ and $\mu=3E$.  For
		Eq.~\eqref{eq:EII}, write $h(\alpha)=\frac3{10}(\frac{3\alpha}2)^{2/3}-\frac12+r(\alpha)$.  The first term is the minimum in
		Eq.~\eqref{eq:halpha} without the kinetic energy, so $r\ge0$, and $r$ is bounded and tends to zero as $\alpha\to\infty$.  Without $r$
		the functional scales to Eq.~\eqref{eq:e32def} with the factor $\frac{16}{9\pi}\Lambda^2/\omega_z$, minus
		$\omega_z/2$, which gives the lower bound.  On the rescaled minimizer of Eq.~\eqref{eq:e32def} $\alpha\to\infty$ at almost every point
		of the support, so by dominated convergence $r$ contributes $o(\omega_z)$, which gives the upper bound.
	\end{proof}
	
	Equation~\eqref{eq:EII} is a statement about the reduced functional.  By Corollary~\ref{cor:uniform} that functional
	bounds the full one, Eq.~\eqref{eq:E3}, from below; that the two infima agree for $\beta_2\to\infty$ at fixed $\theta$ is
	supported by the axisymmetric solutions of Sec.~\ref{sec:dimresults} and is not proved here.  The saturated sheet has the
	same half Laplacian as the planar droplet but a softer nonlinearity (Table~\ref{tab:three}).  In the variables of Eq.~\eqref{eq:e0def} its radius is
	$\gamma R_{90}=0.1197/\theta$: the sheet contracts as the axial confinement is relaxed, because
	the softer equation of state yields to the attraction.  Since $\Phi[f]-c$ vanishes linearly at the
	free boundary, the density vanishes as $d^{3/2}$, $d$ the distance to the edge; the radial
	solution gives a local exponent $1.56$ over $1$--$6\%$ of $R_{\rm edge}$, against $1.04$ for the
	planar profile.  Then $|\nabla\sqrt f|^2\propto d^{-1/2}$ is integrable, the logarithm of
	Eq.~\eqref{eq:error} is absent, and the in-plane kinetic correction becomes a pure power of
	$1/\beta_2$.  The ratio $\mu/E$, equal to $2$ in the plane and in the Lane--Emden sphere, is $3$
	in this regime.
	
	\begin{table}[t]
		\caption{The three universal TF problems.  Planar and saturated sheet: scaled variables of
			Eqs.~\eqref{eq:e0def} and~\eqref{eq:e32def}, both nonlocal through the half Laplacian.
			Lane--Emden: unit mass, lengths in $(g_3/G_C)^{1/2}$, energies in $G_C^{3/2}g_3^{-1/2}$; the problem is
			local, and $R_{90}$ is the radius of the sphere that contains $90\%$ of the mass.}
		\label{tab:three}
		\begin{ruledtabular}
			\begin{tabular}{lccc}
				& planar & saturated sheet & Lane--Emden\\ \hline
				nonlinearity & $n^2$ & $n^{5/3}$ & $\rho^2$\\
				$-E$ & $1.26583$ & $3.45281$ & $0.56419$\\
				$R_{90}$ & $0.3461$ & $0.06774$ & $0.7519$\\
				$R_{\rm edge}$ & $0.4384$ & $0.1025$ & $0.8862$\\
				edge behavior & $d^{1}$ & $d^{3/2}$ & $d^{1}$\\
				$\mu/E$ & $2$ & $3$ & $2$\\
			\end{tabular}
		\end{ruledtabular}
	\end{table}
	
	\emph{(III) Volume droplet}, $\eta\gtrsim1$: the in-plane radius is no longer large compared with
	the axial size and the kernel is three-dimensional.  For $\omega_z\to0$ the droplet is the
	Lane--Emden sphere of Fact~\ref{lem:LE}; in units of $\Lambda$,
	\begin{equation}
		\frac{E_{\rm LE}}{\Lambda}=-\frac{\beta_2}{(\pi\,\Pi)^{1/2}}
		=-\frac{\beta_2^{1/4}}{\pi^{1/2}(2\pi)^{1/4}\,\theta^{1/4}},\qquad
		\Pi\equiv G_Cg_3 .
		\label{eq:ELELambda}
	\end{equation}
	By Fact~\ref{lem:LE}, $E_{\rm bind}/(-e_0\Lambda)$ never exceeds the corresponding value, which decreases as $\theta^{-1/4}$, plus
	$1/(2e_0\theta)$.
	
	In units of $-e_0\Lambda$, regime II reads $F_{\rm II}(\theta)=A\theta+1/(2e_0\theta)$, with
	$A=16e_{3/2}/(9\pi e_0)=1.5436$; by Lemma~\ref{lem:sat}, $\mathcal F(\theta,0)\le F_{\rm II}(\theta)$ for every $\theta$.  Its leading term equals the planar value $1$ at
	$\theta_\times=1/A=9\pi e_0/(16e_{3/2})=0.648$.  This is a crossover scale and not a crossing:
	with the zero-point term, $F_{\rm II}\ge2[A/(2e_0)]^{1/2}=1.56$ for all $\theta$, so the two
	asymptotic forms never meet, and the reduced functional interpolates between them
	(Table~\ref{tab:axisym}).  Regime II ends where its energy reaches the Lane--Emden bound; the
	zero-point term $-\omega_z/2$ enters both in the same way and drops out,
	\begin{equation}
		\theta_{\times\times}=\Big[\frac{9\sqrt\pi}{16\,e_{3/2}(2\pi)^{1/4}}\Big]^{4/5}\beta_2^{1/5}
		=0.256\,\beta_2^{1/5}.
		\label{eq:thetaxx}
	\end{equation}
	The two crossovers are separated by $\theta_{\times\times}/\theta_\times=0.396\,\beta_2^{1/5}$,
	which exceeds $1$ only for $\beta_2\gtrsim10^2$.  Axial saturation, which pushes the equation
	of state toward three dimensions, and the geometry of the kernel, which pushes the attraction
	toward three dimensions, therefore compete within the same window of $\theta$ at the couplings of
	the planar computations, $\beta_2=100$ and $400$.  The fractional plasma problem with $p=\frac32$
	is therefore an intermediate asymptotics: it describes the reduced functional only for
	$\theta_\times\ll\theta\ll\theta_{\times\times}$, a window that requires $\beta_2^{1/5}\gg1$ and is
	not reached at the couplings studied here.  The prefactor of the thickness correction,
	$2\sqrt{2\pi}\simeq5$, makes the competition sharper than these energy crossings suggest
	(Sec.~\ref{sec:dimresults}).
	
	\subsection{Axisymmetric and three-dimensional tests}
	\label{sec:dimresults}
	
\begin{figure*}[tbp]
		\centering
		\includegraphics[width=\textwidth]{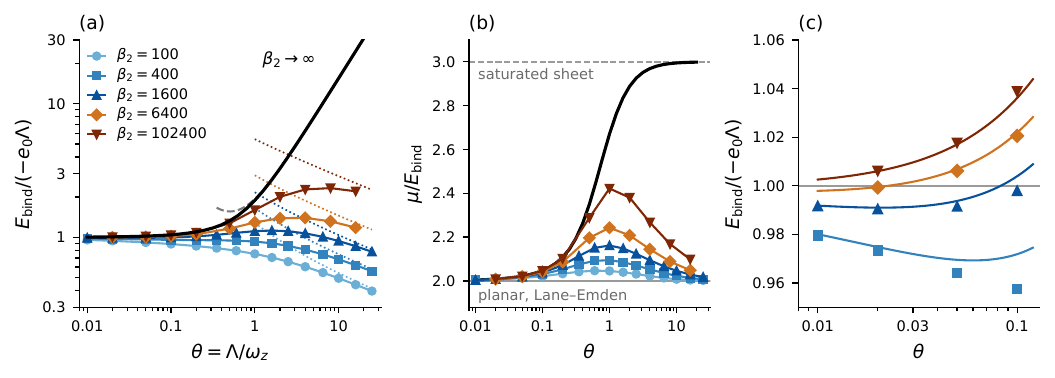}
		\caption{Dimensional crossover of the compact branch in the in-plane TF approximation.
			(a)~Binding energy per planar TF energy
			versus $\theta=\Lambda/\omega_z$ at fixed $\beta_2$ (symbols, axisymmetric solver).  Black line:
			axial saturation alone (reduced functional, $\beta_2\to\infty$); dashed: the saturated-sheet law,
			Eq.~\eqref{eq:EII}; dotted lines: the Lane--Emden bound of Fact~\ref{lem:LE} for each $\beta_2$,
			in the colors of the symbols.  (b)~The ratio $\mu/E_{\rm bind}$; the planar and Lane--Emden value
			is $2$, the saturated-sheet value $3$.  (c)~Small-$\theta$ region for $\beta_2\ge400$ with
			Eq.~\eqref{eq:twocorr} (lines), which omits the
			cross term $c_{\eta\theta}\,\eta\theta$; that term accounts for the points below the lines at
			$\theta\gtrsim0.05$.  All curves at fixed $\beta_2$; in-plane kinetic energy is not included
			(see Table~\ref{tab:axisymkin}).}
		\label{fig:crossover}
	\end{figure*}

	Figure~\ref{fig:crossover} and Table~\ref{tab:axisym} give the binding energy of the compact
	branch, $E_{\rm bind}/(-e_0\Lambda)$, as a function of $\theta=\Lambda/\omega_z$ at fixed
	$\beta_2$, from the axisymmetric solver with exact axial structure and the exact Newton kernel,
	within the in-plane TF approximation.  In these units the planar TF value is $1$ at every
	$\theta$.  The reduced functional without the thickness term ($\beta_2\to\infty$) isolates axial
	saturation: binding grows as $1+k_1\theta$, with $k_1=0.410$ as in Eq.~\eqref{eq:twocorr},
	reaches $1.890$ at $\theta=1$, and approaches the saturated-sheet law~\eqref{eq:EII} from below, as Lemma~\ref{lem:sat} requires, with
	$\mu/E\to3$.  The law exceeds the computed value by $2.6\%$ at $\theta=1$, $0.3\%$ at $\theta=2$, and $0.02\%$ at $\theta=4$, and by less than $10^{-5}$
	in relative terms at $\theta\ge10$.
	
	At finite $\beta_2$ the thickness of the attraction acts first.  Equation~\eqref{eq:twocorr} at $\theta=0.02$, in the last column of
	Table~\ref{tab:axisym}, agrees with the
	axisymmetric energies to $0.15\%$ for $\beta_2\ge400$ and to $0.4\%$ at $\beta_2=100$.  The residual, divided by $\eta\theta$, is $-12$, $-10$, and $-8$ for $\beta_2=100$, $400$, and $1600$ at
	$\theta\le0.02$ and stays between $-13$ and
	$-7$ up to $\theta=0.2$.  This is the cross term $c_{\eta\theta}\eta\theta$ that Eq.~\eqref{eq:twocorr}
	omits, with $c_{\eta\theta}\approx-10$ and the sign by which the axial swelling increases $d_p$; its
	drift with $\beta_2$ indicates higher terms of order $\eta^2\theta$, which we have not separated.  At $\beta_2=1600$ Eq.~\eqref{eq:thetastar} places the minimum at $\theta_*=0.021$ with
	the value $0.9910$; the cross term lowers it to $0.9902$, and the computed value at
	$\theta=0.02$ is $0.9904$.
	
	What happens next depends on $\beta_2$.  At $\beta_2=100$ and $400$ the binding per $\Lambda$ decreases
	monotonically.  At $\beta_2=100$ the droplet expands in the plane, its density drops, and the saturation that could compensate the
	softer attraction does not develop; at $\beta_2=400$ saturation slows the decrease without reversing it.  At $\beta_2=1600$
	saturation wins over a finite window: the binding rises above the planar value at
	$\theta\simeq0.11$ and peaks at $1.124$ near $\theta=1.6$, where the droplet has contracted to
	$\gamma R_{90}=0.266$ and its rms axial width is $1.7$ times the Gaussian one.  At $\beta_2=102400$ the binding reaches a maximum of
	$2.336$ at $\theta=8$; the droplet contracts to $\gamma R_{90}=0.119$, its rms axial width grows to
	$4.4$ times the Gaussian one, and $\mu/E$ reaches $2.42$.  The saturated-sheet behavior, $\mu/E\to3$, is approached but not reached, as expected
	from $\theta_{\times\times}/\theta_\times=4.0$ at this coupling.
	
	\emph{Energy and axial weight.}  The energy shift at small $\theta$ is not axial excitation.  For
	$\beta_2=100$--$1600$ the weight of the TF droplets outside $\chi_0$ is $5$--$7\times10^{-5}$ at
	$\theta=0.02$, $0.3$--$0.9\%$ at $\theta=0.2$, and $2$--$11\%$ at
	$\theta=1$, increasing with $\beta_2$ at each $\theta$.  At $\beta_2=100$ the energy is by contrast
	$6\%$ from its planar value at $\theta=0.02$ and $14\%$ from it at $\theta=0.2$.  The thickness of the attraction shifts the
	energy of a frozen Gaussian; the axial state itself changes only through saturation, at $\theta$ of
	order one.
	
	For larger $\theta$ every curve turns toward the volume regime.  At $\theta=25$ the energies reach
	$96\%$ of the Lane--Emden bound of Fact~\ref{lem:LE} for $\beta_2=100$, $400$, and $1600$, the remainder being the axial
	trap, and $\mu/E$ returns to $2.00$--$2.02$.  The ratio $\mu/E$ thus rises and falls across the
	crossover [Fig.~\ref{fig:crossover}(b)], with a maximum that grows with $\beta_2$ toward the
	saturated-sheet value $3$.
	
	\begin{table*}[tbp]
		\caption{Binding energy of the compact branch, $E_{\rm bind}/(-e_0\Lambda)$, with
			$\mu/E_{\rm bind}$ in parentheses, from the axisymmetric solver in the in-plane TF approximation
			(Appendix~\ref{app:axisym}; Richardson extrapolated in the axial grid, column potentials equal to
			$10^{-7}$).  The planar TF model gives $1$ ($2$) for all $\theta$.  The row $\beta_2=\infty$ is the
			reduced functional~\eqref{eq:reduced} without the thickness term.  The last column is
			Eq.~\eqref{eq:twocorr} at $\theta=0.02$, with $C_\eta=40.37$ and without the cross term.}
		\label{tab:axisym}
		\begin{ruledtabular}
			\begin{tabular}{rccccc}
				$\beta_2$ & $\theta=0.02$ & $\theta=0.1$ & $\theta=1$ & $\theta=16$ & Eq.~\eqref{eq:twocorr}\\ \hline
				$100$ & $0.9419$ ($2.006$) & $0.8914$ ($2.022$) & $0.7523$ ($2.046$) & $0.4420$ ($2.004$) & $0.9454$\\
				$400$ & $0.9733$ ($2.007$) & $0.9576$ ($2.030$) & $0.9300$ ($2.095$) & $0.6185$ ($2.014$) & $0.9748$\\
				$1600$ & $0.9904$ ($2.008$) & $0.9979$ ($2.037$) & $1.1130$ ($2.162$) & $0.8580$ ($2.029$) & $0.9910$\\
				$6400$ & $0.9993$ ($2.008$) & $1.0205$ ($2.042$) & $1.2932$ ($2.243$) & $1.1834$ ($2.049$) & $0.9995$\\
				$102400$ & $1.0061$ ($2.008$) & $1.0389$ ($2.046$) & $1.6020$ ($2.422$) & $2.2113$ ($2.098$) & $1.0060$\\
				$\infty$ & $1.0084$ ($2.008$) & $1.0452$ ($2.047$) & $1.8896$ ($2.670$) & $24.72$ ($2.998$) & $1.0082$\\
			\end{tabular}
		\end{ruledtabular}
	\end{table*}
	
	\emph{In-plane kinetic energy.}  The numbers above are TF-level statements.  At $\beta_2=100$ the
	in-plane kinetic energy alone lowers the planar binding by $7.4\%$ (Table~\ref{tab:radial}), more
	than the thickness effect at $\theta=0.02$.  Table~\ref{tab:axisymkin} repeats the comparison with
	the three-dimensional Cartesian solver of Appendix~\ref{app:cartesian}, which keeps the in-plane kinetic
	energy, the full axial structure, and the exact Newton kernel.  Its first rows reproduce the
	in-plane TF values of Table~\ref{tab:axisym} when the in-plane kinetic term is switched off, a
	check of both solvers.  The kinetic rows are to be compared with the planar values
	$A_\beta/e_0=0.9264$, $0.9779$, and $0.9937$ at $\beta_2=100$, $400$, and $1600$.  If the kinetic and
	dimensional corrections are additive to first order, the kinetic rows should equal
	$A_\beta/e_0$ times the TF rows; Table~\ref{tab:axisymkin} gives the deviation from that product.
	For $\beta_2\ge400$ it stays below $0.3\%$ of the binding energy at all three $\theta$.  At
	$\beta_2=100$ it is positive and grows from $0.3\%$ at $\theta=0.02$ to $1.1\%$ at $\theta=1$, because the
	droplet expands in the plane and its in-plane kinetic energy falls below the planar estimate.
	
	\begin{table}[tbp]
		\caption{Compact branch with and without the in-plane kinetic energy, from the
			three-dimensional Cartesian solver (trap-free, nonrotating, exact Newton kernel), as
			$E_{\rm bind}/(-e_0\Lambda)$.  ``TF'': in-plane kinetic energy switched off, to be compared with
			Table~\ref{tab:axisym}.  ``kin'': full functional.  ``dev'': kin minus $(A_\beta/e_0)\times$TF.  Grid
			$128^2\times48$ cells (Appendix~\ref{app:cartesian}).}
		\label{tab:axisymkin}
		\begin{ruledtabular}
			\begin{tabular}{rlccc}
				$\beta_2$ & & $\theta=0.02$ & $\theta=0.1$ & $\theta=1$\\ \hline
				$100$ & TF & $0.9415$ & $0.8907$ & $0.7511$\\
				& kin & $0.8752$ & $0.8295$ & $0.7031$\\
				& dev & $+0.0030$ & $+0.0044$ & $+0.0074$\\
				$400$ & TF & $0.9730$ & $0.9571$ & $0.9288$\\
				& kin & $0.9519$ & $0.9361$ & $0.9063$\\
				& dev & $+0.0004$ & $+0.0002$ & $-0.0020$\\
				$1600$ & TF & $0.9901$ & $0.9975$ & $1.1119$\\
				& kin & $0.9839$ & $0.9910$ & $1.1022$\\
				& dev & $+0.0000$ & $-0.0002$ & $-0.0026$\\
			\end{tabular}
		\end{ruledtabular}
	\end{table}
	
	\section{Loss of the last vortex}
	\label{sec:exchangesec}
	
	As $\gamma$ grows the droplet shrinks and its vortices leave until one is left.  The exchange of the vortex-rich branch of Secs.~\ref{sec:tf}
	and~\ref{sec:protect} with the compact branch of Sec.~\ref{sec:dimred} is the loss of this last vortex.
	
	\subsection{Energy of a single vortex}
	\label{sec:exchange}
	
	Split the binding energy of any state into its Landau excess and its interaction energy,
	\begin{equation}
		E_{\rm bind}=\big(K_A[\psi]-1\big)+\Big[\frac{\beta_2}{2}\intR n^2\dd\rr-\frac{G_C}{2}\Dens[n]\Big].
		\label{eq:split}
	\end{equation}
	For an axisymmetric state $\psi=\sqrt{n(r)}\,e^{im\varphi}$, with $\varphi$ the polar angle, Eq.~\eqref{eq:madelung} reads
	\begin{equation}
		K_A[\psi]=\frac12\intR|\nabla\sqrt n|^2\dd\rr+\frac12\intR\Big(\frac mr-r\Big)^2n\,\dd\rr .
		\label{eq:KAm}
	\end{equation}
	A central vortex, $m=1$, thus adds the kinetic energy $\frac12\intR r^{-2}n\,\dd\rr$ of its flow and gains $-\langle L_z\rangle=-1$, while the trap energy
	$\frac12\intR r^2n\,\dd\rr$ remains.  When the droplet is much larger than the vortex core, its density outside the core is that of the vortex-free droplet, and the
	standard TF calculation of the vortex energy~\cite{PitaevskiiStringari2016,LundhPethickSmith1997} gives, to leading order,
	\begin{align}
		E_{\rm vortex}-E_{\rm compact}&\simeq\pi n(0)\ln\frac{C\,R_{\rm edge}}{\xi}-1,\label{eq:exchange}\\
		C&=1.464\,\exp\int_0^1\Big[\frac{n(xR_{\rm edge})}{n(0)}-1\Big]\frac{\dd x}{x},\nonumber
	\end{align}
	with $n(0)$ the central density of the vortex-free droplet and $\xi=[2\beta_2n(0)]^{-1/2}$ its healing length.  The number $1.464$ is the constant of a
	uniform disk, and the integral corrects it for the density profile; for the universal profile $f$, $C=0.758$.  With $n(0)=\gamma^2f(0)$ and
	$R_{\rm edge}=0.4384/\gamma$ the ratio $CR_{\rm edge}/\xi=0.96\,\beta_2^{1/2}$ does not depend on $\gamma$.  The two states cross at
	\begin{equation}
		\gamma_c^2\simeq\frac{1}{\pi f(0)\ln(0.96\,\beta_2^{1/2})},\quad
		\Lambda_c\simeq\frac{0.0764\,\beta_2}{\ln(0.96\,\beta_2^{1/2})} .
		\label{eq:Lambdac}
	\end{equation}
	
	This is the condition that the critical angular velocity of the first vortex equals $\omega_\perp$.  A free droplet acquires a vortex only above a critical
	angular velocity, which decreases with its radius~\cite{Ghosh2002,KainLing2010,RindlerDallerShapiro2012}; at $\Omega=\omega_\perp$ the condition is one on the radius, and a droplet holds a vortex if
	$R_{\rm edge}\gtrsim0.44/\gamma_c$, i.e.\ $2.5$--$3.6$ oscillator lengths for $\beta_2$ between $100$ and $25600$.  The ratio $\gamma_c$ depends on $\beta_2$ only through the logarithm, whereas
	$\Lambda_c$ grows almost in proportion to $\beta_2$.
	
	In the opposite limit, $\Lambda_c\ll2$, both states lie in the LLL.  They are then the orbitals $\varphi_0$ and $\varphi_1$ of Sec.~\ref{sec:nocollapse}, with
	$\intR|\varphi_0|^4\dd\rr=1/2\pi$, $\intR|\varphi_1|^4\dd\rr=1/4\pi$, $\Dens[|\varphi_0|^2]=(\pi/2)^{1/2}$, and
	$\Dens[|\varphi_1|^2]=\frac{11}{16}(\pi/2)^{1/2}$, and their energies are equal at
	\begin{equation}
		\gamma_c^{\rm LLL}=\frac{4}{5\pi}\Big(\frac2\pi\Big)^{1/2}=0.203
		\label{eq:gammacLLL}
	\end{equation}
	for every $\beta_2$.  Landau-level mixing lowers the energy of the denser, vortex-free state more, and $\gamma_c$ decreases from this value as $\beta_2$ grows.
	
	For $\gamma<\gamma_c$ further vortices enter.  A vortex-free droplet pays the trap energy $0.0281/\gamma^2$ of Estimate~\ref{est:upper}, which a lattice cancels by its rotation.  The
	cancellation is incomplete, because every vortex costs energy.  Let $v(r)$ be the azimuthal velocity averaged over the lattice cells, so that the density of vortices is $(2\pi r)^{-1}d(rv)/dr$,
	and let $\pi n\mathcal L$ be the energy of one vortex, where $\mathcal L$ is the logarithm of the ratio of cell size to $\xi$ up to a constant.  At fixed $n$ and $\mathcal L$ the sum
	$\frac12\intR n(v-r)^2\dd\rr+\frac12\intR r^{-1}(rv)'\,n\mathcal L\,\dd\rr$ is stationary for
	\begin{align}
		N_v(r)&=rv=r^2+\frac{r}{2n}\frac{d(n\mathcal L)}{dr},\nonumber\\
		\langle r^2\rangle-\langle L_z\rangle&=\langle\mathcal L\rangle,
		\label{eq:deficit}
	\end{align}
	where $N_v(r)$ is the number of vortices within the radius $r$ and $\langle\cdot\rangle$ the average with weight $n$.  For constant $\mathcal L$ this is the correction found by Sheehy and Radzihovsky for
	trapped gases~\cite{SheehyRadzihovsky2004}.  The density decreases outward, so the droplet holds fewer vortices than rigid rotation requires.  With
	$\langle r^2\rangle=0.0563\,b^2/\gamma^2$ the relative deficit of $\langle L_z\rangle$ is $\langle\mathcal L\rangle\gamma^2/(0.0563\,b^2)$, which for thin vortices is of order $(\gamma/\gamma_c)^2$ by
	Eq.~\eqref{eq:Lambdac}.  The number of vortices therefore approaches $(0.4384\,b/\gamma)^2$ only for $\gamma\ll\gamma_c$, and at fixed $\gamma$ it falls with the logarithm of $\beta_2$ until the
	last vortex leaves.  In the LLL the second relation in Eq.~\eqref{eq:deficit} is exact with $\langle\mathcal L\rangle=1$.
	
	\subsection{Planar full-GPE results}
	\label{sec:exchangeresults}
	
	\emph{Intrinsic angular momentum.}  At $\Omega=1$ the energy is invariant under the magnetic translations
	$\psi(\rr)\to e^{i(a_xy-a_yx)}\psi(\rr-\mathbf a)$, so the position of a droplet is arbitrary, and a droplet that starts
	off the trap axis stays off it during the minimization.  The translation leaves $K_A$ and the density profile unchanged but adds
	$|\mathbf a|^2$ to the angular momentum about the trap axis of a droplet that was centered on it.  A stationary state is therefore characterized
	by its intrinsic angular momentum
	\begin{equation}
		\ell=\langle L_z\rangle-|\rr_{\rm cm}|^2,
		\label{eq:Lint}
	\end{equation}
	with $\rr_{\rm cm}$ the center of mass, and not by $\langle L_z\rangle$.  The distinction matters for any self-bound gas.  For bosons with attractive
	interactions in the LLL the center of mass takes up the angular momentum, and the exact states look
	fragmented~\cite{WilkinGunnSmith1998} until the center-of-mass motion is removed~\cite{PethickPitaevskii2000}.  In a harmonic trap this motion separates from the internal one, and the mean-field state localizes the center of mass;
	this changes the energy per particle only in order $1/N_{\rm at}$, with $N_{\rm at}$ the atom number.
	
\begin{figure}[t]
		\centering
		\includegraphics[width=\columnwidth]{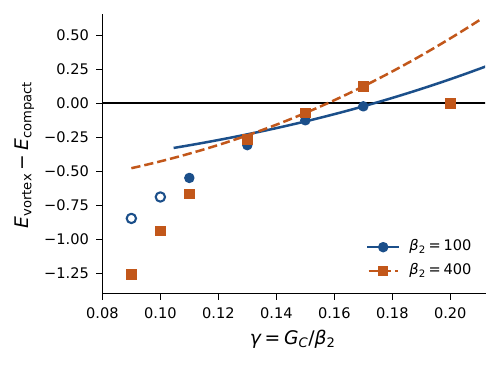}
		\caption{Energy difference between vortex and compact states, in units of $\hbar\omega_\perp$, versus
			$\gamma=G_C/\beta_2$; negative values favor the vortices.  Symbols: lattice-seeded runs of the catalog; open symbols did not
			meet the residual gate.  Lines: axisymmetric single-vortex state.}
		\label{fig:branches}
	\end{figure}

	\emph{Loss of the vortices.}  Figure~\ref{fig:branches} plots the energy difference $E_{\rm vortex}-E_{\rm compact}$ against $\gamma$
	for the lattice-seeded runs of the catalog and for the axisymmetric single-vortex state, $m=1$, computed with the radial solver of Appendix~\ref{app:numerics}.  As $\gamma$ grows the
	lattice-seeded states lose their vortices.  At $(\beta_2,\gamma)=(100,0.13)$, $\Lambda=1.7$, four vortices remain inside
	$R_{90}$, and the energy is $0.080$ below that of the single-vortex state.  At $(100,0.17)$, $(400,0.15)$, and $(400,0.17)$
	the runs end in the single-vortex state itself.  Their angular momenta about the trap axis are $5.93$, $2.78$, and $2.67$,
	but their centers of mass lie at $2.22$, $1.34$, and $1.29$ from it, and $\ell=0.998$, $0.989$, and $0.994$; the vortex sits within $0.1$ of the center of
	mass, and the energies agree with the radial solver to $9\times10^{-4}$.  At $(100,0.15)$ the run stopped, with
	$\mathcal R=9\times10^{-4}$, at a pair of vortices whose energy is $0.0085$ above that of the single-vortex state: a small residual does not
	identify the lowest state, and at this point we use the single-vortex energy.
	At $\gamma=0.20$ the lattice-seeded runs reach the compact energy to within $2\times10^{-5}$ for both couplings.
	
	\emph{Added atoms.}  Table~\ref{tab:nv} follows the lowest vortex states that we found at fixed $\gamma$, the path along which the gas moves when atoms are added.  As long as the gas is in the LLL, $\Lambda\le1$, the number
	of vortices hardly changes.  Beyond it their number falls: at $\gamma=0.10$ from $12$ inside $R_{90}$ at $\Lambda=1$ to $8$, $7$, and $5$ at $\Lambda=4$, $16$, and $64$, whereas $R_{90}$ shrinks only by
	$10\%$, as $b_{\rm eff}$ falls from $1.11$ to $1.01$.  Rigid rotation would give $R_{90}^2$, about $12$ at the last point.  The difference $\langle r^2\rangle-\ell$, with $r$ measured from the center of mass, is $1.00$ in the LLL, as
	Eq.~\eqref{eq:deficit} requires, and grows by $0.64$ between $\beta_2=1600$ and $6400$, against $\ln2=0.69$ for $\mathcal L\propto\ln\xi^{-1}$.  At $\gamma=0.05$ rigid rotation is approached more closely: $N_{90}$ is $54$ at $\Lambda=1$ and $50$ at $\Lambda=16$, where $R_{90}^2=59.0$ and $50.1$.  At equal $\Lambda$
	the difference $\langle r^2\rangle-\ell$ is nearly the same as at $\gamma=0.10$, because $\xi^{-2}\simeq2f(0)\Lambda/b^2$ depends on $\Lambda$ alone, and it is a four times smaller fraction of $\langle r^2\rangle$.
	
	\begin{table}[tbp]
		\caption{Lowest planar states found at fixed $\gamma$, for increasing $\beta_2\propto N_{\rm at}$, from the full GPE at $\Omega=1$.  $N_{90}$: number of vortices within $R_{90}$ of the center of mass; $R_{90}^2$: its
			value for rigid rotation; $\ell$: intrinsic angular momentum, Eq.~\eqref{eq:Lint}; $\langle r^2\rangle$ is taken about the center of mass.}
		\label{tab:nv}
		\begin{ruledtabular}
			\begin{tabular}{lcccccc}
				$(\beta_2,\gamma)$ & $\Lambda$ & $b_{\rm eff}$ & $R_{90}^2$ & $N_{90}$ & $\ell$ & $\langle r^2\rangle-\ell$\\ \hline
				$(25,0.10)$ & $0.25$ & $1.128$ & $15.1$ & $12$ & $6.15$ & $1.00$\\
				$(100,0.10)$ & $1$ & $1.113$ & $14.7$ & $12$ & $5.87$ & $1.02$\\
				$(400,0.10)$ & $4$ & $1.077$ & $12.2$ & $8$ & $4.72$ & $1.24$\\
				$(1600,0.10)$ & $16$ & $1.037$ & $12.0$ & $7$ & $4.15$ & $1.57$\\
				$(6400,0.10)$ & $64$ & $1.014$ & $11.8$ & $5$ & $3.40$ & $2.21$\\
				\hline
				$(100,0.05)$ & $0.25$ & $1.141$ & $61.9$ & $58$ & $27.98$ & $1.00$\\
				$(400,0.05)$ & $1$ & $1.125$ & $59.0$ & $54$ & $26.64$ & $1.02$\\
				$(1600,0.05)$ & $4$ & $1.088$ & $54.1$ & $55$ & $23.80$ & $1.17$\\
				$(6400,0.05)$ & $16$ & $1.044$ & $50.1$ & $50$ & $21.79$ & $1.52$\\
			\end{tabular}
		\end{ruledtabular}
	\end{table}
	
	\emph{Exchange.}  The single-vortex and vortex-free states cross at
	\begin{equation}
		\begin{aligned}
			\Lambda_c&=3.016\quad(\beta_2=100,\ \gamma=0.174,\ \tau=11.0),\\
			\Lambda_c&=9.94\quad\ (\beta_2=400,\ \gamma=0.158,\ \tau=4.05).
		\end{aligned}
		\label{eq:Lcplanar}
	\end{equation}
	These values are converged to $10^{-4}$ and $4\times10^{-4}$ in the radial grid.  States with two and three quanta at the center lie
	$0.26$ and $0.50$ higher at the first crossing and $0.55$ and $1.2$ higher at the second.  Both states are
	axisymmetric, so at fixed $\beta_2$ the exchange is a sharp level crossing between angular momenta $0$ and $1$.  For repulsive gases in the LLL
	transitions between vortex states occur as the rotation rate is varied~\cite{ButtsRokhsar1999}; here the rotation is fixed and the
	attraction drives them.
	
\begin{figure}[tbp]
		\centering
		\includegraphics[width=\columnwidth]{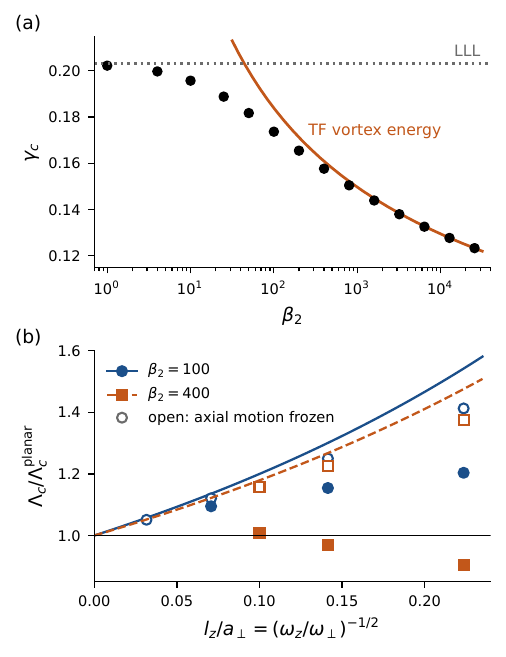}
		\caption{Loss of the last vortex.  (a)~Planar $\gamma_c$ against $\beta_2$: axisymmetric solutions (circles), Eq.~\eqref{eq:Lambdac} (line), and the
			LLL value~\eqref{eq:gammacLLL} (dotted).  (b)~$\Lambda_c$ at finite aspect ratio divided by its planar value, for $\beta_2=100$ (circles) and $400$ (squares): three-dimensional GPE
			(filled), planar states with the axial motion frozen in $\chi_0$ (open), and Eq.~\eqref{eq:thicklaw} (lines, solid for $\beta_2=100$ and dashed for $400$).}
		\label{fig:exchange}
	\end{figure}

	Figure~\ref{fig:exchange}(a) follows the crossing of the two axisymmetric states over more than four decades of $\beta_2$.  It starts from the LLL value, $\gamma_c=0.202$ at $\beta_2=1$, and
	approaches the TF law.  Equation~\eqref{eq:Lambdac} exceeds the computed $\Lambda_c$ by $12\%$, $4\%$, $1.2\%$, and $0.2\%$ at $\beta_2=100$, $400$,
	$1600$, and $6400$ and agrees with it to $0.1\%$ at $\beta_2=12800$ and $25600$, where $\gamma_c=0.128$ and $0.123$.  At $\beta_2=100$ and $400$ the lattice-seeded runs show that no other vortex state is lower
	near the crossing.  At $\beta_2=25$ and $1600$ we relaxed states with no, one centered, one displaced, two, and three vortices at three values of $\gamma$ within $5\%$ of $\gamma_c$, and in the LLL we minimized the
	energy over the first $12$ orbitals from random coefficients at six values of $\gamma$ between $0.16$ and $0.22$; no state below the lower of the two axisymmetric ones was found.  At the other couplings we compared axisymmetric states only.
	
	The decomposition~\eqref{eq:split} can be evaluated exactly on the two states
	(Table~\ref{tab:budget}).  The vortex raises the interaction energy by $0.01$--$0.15$, because its core displaces atoms from the center of the droplet, and
	lowers the Landau excess by $0.02$--$0.15$: it gains $1$ from the angular momentum and loses most of it to the kinetic energy of the flow and to the trap.  Near the
	exchange the vortex states are no longer LLL states, $K_A-1=0.06$--$0.23$.
	
	\begin{table}[tbp]
		\caption{Energy budget, Eq.~\eqref{eq:split}, of the axisymmetric single-vortex (v) and vortex-free (c) states on both sides of
			the exchange, from the radial solver.  $\Delta X=X_{\rm v}-X_{\rm c}$ for the binding energy, the interaction
			energy (bracket of Eq.~\eqref{eq:split}), and the Landau excess $K_A-1$; the last two columns
			give $K_A-1$ of the two states.  Energies in units of $\hbar\omega_\perp$.}
		\label{tab:budget}
		\setlength{\tabcolsep}{2pt}
		\begin{ruledtabular}
			\begin{tabular}{lccccc}
				$(\beta_2,\gamma)$ & $\Delta E_{\rm bind}$ & $\Delta E_{\rm int}$ & $\Delta(K_A-1)$ & v & c\\ \hline
				$(100,0.15)$ & $-0.133$ & $+0.008$ & $-0.141$ & $0.080$ & $0.221$\\
				$(100,0.17)$ & $-0.022$ & $+0.062$ & $-0.084$ & $0.064$ & $0.149$\\
				$(400,0.15)$ & $-0.071$ & $+0.081$ & $-0.152$ & $0.231$ & $0.383$\\
				$(400,0.17)$ & $+0.125$ & $+0.145$ & $-0.021$ & $0.224$ & $0.244$\\
			\end{tabular}
		\end{ruledtabular}
	\end{table}
	
	\subsection{Branch exchange at finite aspect ratio}
	\label{sec:exchangeshift}
	
	A direct test at finite aspect ratio is a three-dimensional GPE calculation at $\Omega=1$ with the Cartesian
	solver of Appendix~\ref{app:cartesian}.  At $\beta_2=100$ we first used compact and lattice seeds.  At $\omega_z=20$ the energy of the lattice-seeded state minus that
	of the compact state is $-0.0850$, $-0.0581$, $-0.0312$, and $-0.0043$ (in units of
	$\hbar\omega_\perp$) at $\Lambda=3.0$, $3.2$, $3.4$, and $3.6$; at $\omega_z=50$ it is $-0.0699$,
	$-0.0410$, $-0.0120$, and $+0.0171$.  Both sequences are linear in $\Lambda$, with slopes $0.134$ and
	$0.145$ constant to $0.5\%$, and give $\Lambda_c=3.632$ and $3.482$.
	
	The lattice-seeded states of these runs are single-vortex states.  Started from the axisymmetric seed
	$\varphi_1\otimes\chi_0$, a separate implementation of the same algorithm converges to a state with one vortex at its center and $\ell=1$.
	Its crossing with the compact droplet lies at $\Lambda_c=3.630$ and $3.481$, and at $(\omega_z,\Lambda)=(20,3.6)$ it has
	$K_A-1=0.0688$ and a weight $2.78\times10^{-3}$ outside $\chi_0$, the values of the lattice-seeded state.  The latter has
	$\langle L_z\rangle=4.17$, the same state displaced by $1.8$ from the trap axis [Eq.~\eqref{eq:Lint}].  Searches from LLL minimizers and from seeds
	with one to seven vortices found no lower state at this point (Appendix~\ref{app:cartesian}).
	At $\omega_z=200$ the lattice seeds do not converge, but the
	axisymmetric seed does.  At $\Lambda=3.2$ the single-vortex state lies $0.0160$ below the compact droplet and at $\Lambda=3.4$ it lies
	$0.0153$ above, which gives $\Lambda_c=3.30$.
	
	Table~\ref{tab:lambdac} collects the exchange couplings.  The third dimension acts on them in two ways, with opposite signs.  The thickness
	of the attraction is a repulsion (Lemma~\ref{lem:trace}) that dilutes the droplet and favors the vortex.  To first order it replaces the central density in Eq.~\eqref{eq:exchange} by
	$\gamma^2f(0)/b^2$ and the radius by $0.4384\,b/\gamma$, with $b=1+2\sqrt{2\pi}\,\gamma l_z$ from Eq.~\eqref{eq:bshift}.  The logarithm is unchanged, and the exchange moves to
	\begin{equation}
		\gamma_c(\omega_z)=\frac{\gamma_c}{1-2\sqrt{2\pi}\,\gamma_cl_z},
		\label{eq:thicklaw}
	\end{equation}
	with $\gamma_c$ the planar value.  For $\beta_2=100$ and the computed $\gamma_c=0.1737$ this gives $\Lambda_c=3.19$, $3.43$, $3.92$, and $4.65$ at $\omega_z=1000$, $200$, $50$, and $20$.  Planar states with the
	kernel $K_{l_z}$ of Appendix~\ref{app:q2d}, i.e.\ with the axial motion frozen in $\chi_0$, isolate the effect; their
	exchange lies at $3.17$, $3.38$, $3.77$, and $4.26$, and the difference comes from the higher orders in $l_z$.  Relaxation of the axial state lowers the energy.  In second
	order the gain is $2\omega_z(1-w_{\rm ax})$, which is again larger for the denser droplet and favors the vortex-free state.  At
	$(\omega_z,\Lambda)=(20,3.6)$ it differs by $0.068$ between the two states, which divided by the slope of the frozen-axis difference, $0.114$, accounts for the
	distance between $4.26$ and $3.63$ to within $6\%$.  The first shift starts as $\omega_z^{-1/2}$ and the second as $\omega_z^{-1}$, so $\Lambda_c$ is not linear in
	$\omega_z^{-1/2}$: a straight line through the values at $\omega_z=20$ and $50$ would give $3.22$ in the plane instead of $3.02$.
	
	At $\beta_2=400$ the density is higher and the two effects are both larger.  They nearly cancel at $\omega_z=100$, where $\Lambda_c=10.02$ against
	$9.94$ in the plane, and axial relaxation prevails for thicker clouds.  At $\omega_z=20$ the states
	at the exchange are no longer frozen along the axis: they have $2$--$3\%$ of their weight outside $\chi_0$, and the second-order estimate of the relaxation accounts for nine tenths of its effect on $\Lambda_c$.  The single vortex is again the lowest vortex state
	that we found: at $\Lambda=9$ a state with two vortices, reached from the LLL minimizer and from a pair seed, lies $0.04$ above both, and a three-vortex seed relaxes
	into the compact droplet.
	
	At $\beta_2=100$ neither state leaves the axial ground state at the exchange (Table~\ref{tab:lambdac}).  The two states differ in the plane.  Next to the exchange the vortex state has about $1\%$ of its weight outside
	${\rm LLL}\otimes\chi_0$, i.e.\ it is the orbital $\varphi_1\otimes\chi_0$ to that accuracy, and the compact droplet has $7.1\%$.  The vortex state thus
	stays close to the protected manifold although $\Lambda_c>\Delta=2$, where the bounds of
	Sec.~\ref{sec:protect} are no longer restrictive.
	
	\begin{table}[tbp]
		\caption{Exchange coupling $\Lambda_c$ of the single-vortex and vortex-free states.  ``Frozen'': planar states with the thin-gas
			kernel $K_{l_z}$; ``3D'': three-dimensional GPE.  $1-w_{\rm ax}$ is the weight outside $\chi_0$ of the vortex (v) and
			compact (c) states at the computed $\Lambda$ nearest to $\Lambda_c$.}
		\label{tab:lambdac}
		\setlength{\tabcolsep}{3pt}
		\begin{ruledtabular}
			\begin{tabular}{rrcccc}
				$\beta_2$ & $\omega_z$ & frozen & 3D & $1-w_{\rm ax}$ (v) & $1-w_{\rm ax}$ (c)\\ \hline
				$100$ & $\infty$ & $3.02$ & -- & -- & --\\
				& $200$ & $3.38$ & $3.30$ & $4.5\times10^{-5}$ & $7.6\times10^{-5}$\\
				& $50$ & $3.77$ & $3.48$ & $5.7\times10^{-4}$ & $9.4\times10^{-4}$\\
				& $20$ & $4.26$ & $3.63$ & $2.8\times10^{-3}$ & $4.5\times10^{-3}$\\
				$400$ & $\infty$ & $9.94$ & -- & -- & --\\
				& $100$ & $11.50$ & $10.02$ & $1.8\times10^{-3}$ & $2.3\times10^{-3}$\\
				& $50$ & $12.19$ & $9.62$ & $5.8\times10^{-3}$ & $7.3\times10^{-3}$\\
				& $20$ & $13.66$ & $8.99$ & $2.3\times10^{-2}$ & $2.8\times10^{-2}$\\
			\end{tabular}
		\end{ruledtabular}
	\end{table}

	\section{Experimental considerations}
	\label{sec:experiment}
	
	Let $a_s$ be the $s$-wave scattering length, and
	$l_z=(\hbar/m\omega_z)^{1/2}$ the axial oscillator length.  In the quasi-two-dimensional
	reduction~\cite{PitaevskiiStringari2016}, $\beta_2\simeq\sqrt{8\pi}N_{\rm at}a_s/l_z$, and an
	engineered pair interaction $U_{\rm ind}=-u/r_{\rm phys}$, with $r_{\rm phys}$ the interatomic
	distance, gives $G_C=N_{\rm at}u/(\hbar\omega_\perp a_\perp)$, so that
	\begin{equation}
		\gamma=\frac{u\,l_z}{\sqrt{8\pi}\,a_s\,\hbar\omega_\perp a_\perp},\quad
		\Lambda
		=\frac{N_{\rm at}\,u^2l_z}{\sqrt{8\pi}\,a_s\,(\hbar\omega_\perp)^2a_\perp^2} .
		\label{eq:Lambdaexp}
	\end{equation}
	At fixed $a_s$ and $u$ the ratio $\gamma$ does not depend on the atom number.  Added atoms raise the density and $\Lambda\propto N_{\rm at}$ but change the radius of the
	droplet only through $b$, which falls from $b_A$ to $1$, just as the radius of a polytrope of index $1$ does not depend on its mass~\cite{Chandrasekhar1939}.  The number of vortices stays the same in the LLL, $\Lambda\lesssim1$, and
	then decreases slowly: at $\gamma=0.1$ it falls from $12$ to $5$ within $R_{90}$ while the atom number grows by a factor of $256$ and at $\gamma=0.05$ from $58$ to $50$ for a factor of $64$ (Table~\ref{tab:nv}).  With $\gamma\lesssim0.1$ the gas therefore passes from the LLL to an array
	of thin vortices, $\Lambda\gg2$, and leaves the plane when $\Lambda\sim\omega_z$, before it becomes vortex free.  At $\gamma=0.1$ the single-vortex state lies $0.34$--$0.45\,\hbar\omega_\perp$ below the vortex-free one at $\beta_2=100$, $400$, $1600$, and
	$6400$, i.e.\ for $\Lambda$ from $1$ to $64$, and by Eq.~\eqref{eq:Lambdac} the last vortex leaves only at $\beta_2\approx5\times10^6$.  The vortices are removed by raising $\gamma$, through $u$, $a_s$, or the trap.  The natural observables are $R_{90}$, the vortex number, and the
	release energy per particle in units of $\Lambda$.  The dimensional parameters of
	Eq.~\eqref{eq:thetaeta} are
	\begin{equation}
		\theta=\Lambda\,\frac{\omega_\perp}{\omega_z}\propto N_{\rm at}\,\omega_z^{-3/2},\qquad
		\eta^2=\frac{\theta}{\beta_2}\propto\omega_z^{-2},
		\label{eq:thetaexp}
	\end{equation}
	at fixed $N_{\rm at}$, $a_s$, and $u$.  With an aspect ratio $\omega_z/\omega_\perp=100$, the
	vortex-rich states with $\Lambda\le1$ have $\theta\le0.01$ and are planar, whereas the compact droplets with $\Lambda=100$--$1600$ of
	Sec.~\ref{sec:strong} have $\theta=1$--$16$: they belong to the dimensional crossover of
	Sec.~\ref{sec:dimresults}, and the planar values of Table~\ref{tab:radial} are their
	$\omega_z\to\infty$ limits.
	
	Table~\ref{tab:feasibility} gives the parameters for two species at one trap geometry, to show
	the orders of magnitude.  The atom numbers are modest.  The gas is dilute, except that at the center of the compact $^{87}$Rb droplet the Lee--Huang--Yang correction to
	the chemical potential, $\frac{32}{3\sqrt\pi}(\rho_0a_s^3)^{1/2}$, reaches about $20\%$.  The demanding
	condition is the kernel.  The optically induced scheme produces a $1/r$ attraction only within the
	near zone, $k_Lr\lesssim1$ with $k_L$ the laser wave number~\cite{ODell2000,Giovanazzi2001}, and
	the whole droplet must lie inside it.  For a wavelength near $1\,\mu$m the compact droplets have
	$k_LR_{\rm edge}\approx3$--$5$ and the vortex-rich droplets $k_LR_{\rm edge}\approx65$--$130$; neither
	is in the near zone at this geometry.  Tighter radial confinement shrinks the compact droplet as
	$a_\perp$, so $k_LR_{\rm edge}<1$ requires $a_\perp\lesssim0.4\,\mu$m for $^{87}$Rb, i.e.\
	$\omega_\perp\gtrsim2\pi\times800\,$Hz, whereas the vortex-rich branch remains far outside the
	near zone for any realistic trap.  The vortex-rich results of this paper therefore apply to a
	$1/r$ kernel that is long ranged on the droplet scale, which the near-zone scheme does not
	provide; cavity-mediated~\cite{Vaidya2018,Mivehvar2021} and Rydberg-dressed~\cite{Honer2010}
	interactions are tunable but are not $1/r$.  For any realized kernel the structure derived here
	carries over with $e_0$ and $e_{3/2}$ recomputed for that kernel: the Landau threshold, the bound
	of Proposition~\ref{prop:bounds}, the gap bound of Proposition~\ref{prop:lllchi}(i), and, for a
	homogeneous kernel, the virial identities.  The weight bounds of Proposition~\ref{prop:uncond} carry
	over to any positive kernel that decreases with the in-plane distance, for example a screened $1/r$;
	they do not cover the oscillating retarded kernel outside the near zone.  Self-binding of a ground
	state does not by itself
	imply that the state can be prepared or is dynamically stable, and beyond-mean-field corrections
	and the Bogoliubov spectrum of the compact droplet are outside the scope of this ground-state
	study.
	
	\begin{table}[tbp]
		\caption{Order-of-magnitude parameters for $\omega_\perp=2\pi\times100\,$Hz,
			$\omega_z=2\pi\times2\,$kHz ($l_z=a_\perp/\sqrt{20}$), background scattering lengths
			($100\,a_0$ for $^{87}$Rb, $52\,a_0$ for $^{23}$Na), and $\beta_2=100$.  The vortex-rich state has
			$\Lambda=0.25$ ($\gamma=0.05$, $b=b_A$), the compact state $\Lambda=100$ ($\gamma=1$).  $u$ is the
			strength of $U_{\rm ind}=-u/r_{\rm phys}$; $\rho_0a_s^3$ is the peak gas parameter with a Gaussian
			axial profile; $k_L=2\pi/(1064\,{\rm nm})$.}
		\label{tab:feasibility}
		\setlength{\tabcolsep}{1pt}
		\begin{ruledtabular}
			\begin{tabular}{lcccc}
				& \multicolumn{2}{c}{$^{87}$Rb} & \multicolumn{2}{c}{$^{23}$Na}\\
				& vortex & compact & vortex & compact\\ \hline
				$a_\perp$ ($\mu$m) & \multicolumn{2}{c}{$1.08$} & \multicolumn{2}{c}{$2.10$}\\
				$N_{\rm at}$ & \multicolumn{2}{c}{$910$} & \multicolumn{2}{c}{$3400$}\\
				$u$ ($10^{-39}\,$J\,m) & $0.39$ & $7.9$ & $0.20$ & $4.1$\\
				$\theta$ & $0.0125$ & $5$ & $0.0125$ & $5$\\
				$\eta$ & $0.011$ & $0.22$ & $0.011$ & $0.22$\\
				$R_{\rm edge}$ ($\mu$m) & $11$ & $0.47$ & $21$ & $0.92$\\
				$k_LR_{\rm edge}$ & $65$ & $2.8$ & $126$ & $5.4$\\
				$\rho_0a_s^3$ & $2.1\times10^{-6}$ & $1.1\times10^{-3}$ & $1.5\times10^{-7}$ & $8.1\times10^{-5}$\\
				$\nu$ & $8.8$ & -- & $33$ & --\\
			\end{tabular}
		\end{ruledtabular}
	\end{table}
	
	Two further conditions concern the vortex-rich regime.  First, the mean-field description
	requires a filling factor $\nu=N_{\rm at}/N_v$ well above the value $\nu\approx6$ at which the
	vortex lattice is expected to melt into strongly correlated
	states~\cite{CooperWilkinGunn2001,Cooper2008}.  With $N_v\simeq R_{\rm edge}^2=(0.4384\,b_A/\gamma)^2$
	vortices at density $1/\pi$ and $N_{\rm at}=\beta_2l_z/(\sqrt{8\pi}a_s)$,
	\begin{equation}
		\nu\simeq\frac{\Lambda\,l_z}{\sqrt{8\pi}\,(0.4384\,b_A)^2a_s}\approx0.77\,\Lambda\,\frac{l_z}{a_s},
		\label{eq:nu}
	\end{equation}
	independent of $\beta_2$.  The LLL--TF regime $\Lambda\lesssim0.5$ is therefore a mean-field
	regime only if $\Lambda l_z/a_s\gg8$; for $^{87}$Rb at the geometry of
	Table~\ref{tab:feasibility}, $\nu\approx9$ at $\Lambda=0.25$, marginal, and $^{23}$Na with its
	smaller scattering length and larger $l_z$ gives $\nu\approx33$.  Added atoms raise $\nu$ in proportion to $\Lambda$ in the LLL, where the number of vortices stays the same, and faster beyond it, where vortices leave (Table~\ref{tab:nv}).  For $\omega_z\ge2\omega_\perp$ the condition $\Lambda\ll\Delta$ does not involve $\omega_z$, so a weaker axial confinement raises
	$l_z/a_s$ and the filling factor without leaving the planar description of this branch; the price
	is the contact shift of Eq.~\eqref{eq:bshift} and a larger axial admixture (Table~\ref{tab:corollary}).
	
	Second, experiments approach $\Omega=1$ from below; rotation rates above $0.99\,\omega_\perp$
	have been reached~\cite{Schweikhard2004}.  For $\Omega<1$ the energy of a given state
	changes by exactly $(1-\Omega)\langle L_z\rangle$, $E_\Omega=E_1+(1-\Omega)\langle L_z\rangle$.  Compact
	nonrotating droplets are unaffected.  The displacement energy $(1-\Omega)|\rr_{\rm cm}|^2$ contained in this term lifts the degeneracy under
	magnetic translations and centers the droplet on the trap axis.  An LLL state has $\langle L_z\rangle=\langle r^2\rangle-1$,
	so within the LLL--TF description the residual trap adds $\kappa_\Omega\intR s^2f\,\dd\mathbf s$
	to the scaled functional of Eq.~\eqref{eq:e0def}, with $\kappa_\Omega=(1-\Omega)b^3\tau$.  Solving
	this one-parameter problem (Appendix~\ref{app:solver}), $R_{90}$ decreases by less than $5\%$ for
	$\kappa_\Omega\le1.3$ and by $20\%$ at $\kappa_\Omega\approx10$.  The self-bound vortex-rich
	droplet of the planar model is therefore observable only for $1-\Omega\lesssim1/(b^3\tau)$.  At
	$(\beta_2,\gamma)=(100,0.05)$ this is $1-\Omega\lesssim4\times10^{-4}$, about $25$ times closer to critical
	rotation than $0.99\,\omega_\perp$; the tolerance $\beta_2\gamma^4/b^3$ grows in proportion to the atom number.  For larger $1-\Omega$ the
	residual trap, not the attraction, sets its size~\cite{AftalionBlancDalibard2005,Watanabe2004,LeNguyen2026}.  The loss of the last vortex is more robust, because the vortex state there has a single quantum of
	circulation: a detuning $1-\Omega$ lowers $\Lambda_c$ by about $(1-\Omega)/0.18$ in the planar case at $\beta_2=100$, i.e.\ by $0.06$ at
	$\Omega=0.99$.  For $\Omega>1$ the trapped functional
	is unbounded below through center-of-mass motion~\cite{Fetter2009,Nikolaou2024}.  
	
	The planar description itself tolerates a much larger detuning.  Below critical
	rotation the one-body gap of Fact~\ref{fact:spectrum} is replaced by the Landau-level
	spacing $1+\Omega$, and the LLL is no longer exactly flat: its states feel the residual potential $(1-\Omega)r^2$.  Without the attraction the TF density in this potential has
	$\beta_2n(0)=[2(1-\Omega)\beta_2/(\pi b)]^{1/2}$, so the second condition returns in the weaker form
	\begin{equation}
		\beta_2\ll\frac{\pi b\,\omega_z^2}{2(1-\Omega)}.
		\label{eq:detuned}
	\end{equation}
	At $\Omega=0.99$ and $b=b_A$ the right-hand side is $58$ times the limit $\pi\omega_z^2$ of the gas at rest.  In three-dimensional states at $\Omega=0.99$, $\beta_2=100$, and $\Lambda=0.25$ the weight outside $\chi_0$
	is $4.1\times10^{-3}$ at $\omega_z=2.5$ and $9.2\times10^{-5}$ at $\omega_z=20$ (Appendix~\ref{app:cartesian}).  This is about four times the weight at critical rotation, but $12$ and $17$ times
	less than at rest (Table~\ref{tab:control}).  At $\beta_2=400$, $\Lambda=1$, and $\omega_z=2.5$ it is $2.8\times10^{-2}$, against $1.7\times10^{-2}$ at critical rotation and $0.13$ at rest.
	
	\section{Conclusion}
	
	A Bose gas bound by a $1/r$ attraction in a trap at rest is two dimensional only if both $\Lambda=G_C^2/\beta_2\ll\omega_z$ and
	$\beta_2\ll\pi\omega_z^2$.  Rotation at the radial trap frequency cancels the trap and removes the second condition; at $0.99\,\omega_\perp$ the limit that it
	sets on $\beta_2$ is still about $60$ times higher than at rest.  At critical rotation the gas behaves as a free droplet does:
	for $\Lambda\le1$ and $\beta_2\le400$ the axial weights of the two agree to within $15\%$, while in the same trap at rest the axial weight is $6$--$68$ times as large.  The condition that remains limits the
	atom number, because $\Lambda\propto N_{\rm at}$ at fixed interaction strengths.  The rotation adds the Landau gap.  For $\Lambda\ll\Delta=\min(2,\omega_z)$ the vortex-rich branch lies in the
	LLL times the axial ground state, to within $2\%$ at $\Lambda\le1$, $\omega_z\ge2.5$, and $\beta_2\le400$.  Proposition~\ref{prop:uncond}
	bounds the weights outside $\chi_0$ and outside this manifold without a hypothesis on the interaction energy, and with the lattice states of Lemma~\ref{lem:recovery} the bounds stay finite as
	$\beta_2\to\infty$.
	The energy of the branch is the planar TF value $-e_0\Lambda/b$, with $b$ equal to the Abrikosov constant in the planar LLL limit and
	raised by the contact shift $2\sqrt{2\pi}\,\gamma l_z$ at finite thickness.
	
	The compact droplet leaves the axial ground state when
	$\theta=\Lambda/\omega_z$ is of order one, but the thickness of the attraction changes its energy much
	earlier, by $6\%$ at $\beta_2=100$ already at $\theta=0.02$.  Droplets with $\Lambda\ge10^2$ at realistic
	aspect ratios lie in the crossover, where the thickness and axial saturation compete, and the saturated sheet with $e_{3/2}$ is an intermediate
	asymptotics whose window opens only as $\beta_2^{1/5}$.
	For small $\gamma=G_C/\beta_2$ the number of vortices is set by $\gamma$.  Added atoms leave $\gamma$ unchanged but lower this number slowly, because the energy of a vortex grows
	with the logarithm of $\beta_2$.  The last vortex leaves when this energy reaches $\hbar\omega_\perp$, which happens in the plane at $\gamma_c^2=\{\pi f(0)\ln[0.96\,\beta_2^{1/2}]\}^{-1}$ for large
	$\beta_2$, i.e.\ at $\Lambda_c=3.02$ for $\beta_2=100$ and $9.94$ for $\beta_2=400$ in the computed states.  The
	thickness of the attraction raises $\Lambda_c$ and axial relaxation lowers it; the first effect prevails at $\beta_2=100$ and the second at $\beta_2=400$
	below $\omega_z\approx100$.
	
	Several questions remain open.  For $\omega_z<2\omega_\perp$ the axial gap is the smaller one, and a
	vortex lattice with a saturated axial profile~\cite{FischerBaym2003} needs a contact factor for the
	$n^{5/3}$ equation of state.  Arrays of thin vortices, $\Lambda\gg2$, were computed only in the plane; their axial structure remains to be computed.  Two proofs are missing: an analytic upper bound on
	$\mathcal F(\theta,0)$ that is sharp for $\theta\lesssim1$, which would free the limiting bounds of Sec.~\ref{sec:protect} from numerical input (Lemma~\ref{lem:sat} gives one for large $\theta$); and a derivation of the reduced
	functional~\eqref{eq:reduced} from Eq.~\eqref{eq:E3} in the spirit of
	Ref.~\cite{SchneeYngvason2007}.  The ratio $\mu/E$ and the edge exponent differ between
	the planar, saturated, and volume regimes, so collective modes should carry a dimensional
	signature; their computation, like that of the dynamical stability of the vortex states, requires the time-dependent problem.  The vortex-rich states at $\Lambda\le1$ are the lowest that we computed, not proven ground states, and the
	sequence in which the vortices leave as $\gamma$ approaches $\gamma_c$ remains to be mapped.  An experiment on the vortex-rich droplets would need, besides a kernel that is long ranged on the scale of the droplet,
	a rotation rate within a few $10^{-4}$ of critical at the couplings of Table~\ref{tab:feasibility}; the loss of the last vortex tolerates a deviation of order $10^{-2}$.
	
	\begin{acknowledgments}
		Part of the computations, among them the planar catalog, the LLL minimizations, and the lattice-seeded three-dimensional states at
		$\beta_2=100$, were performed on Kaggle GPU resources; the others were run on CPUs.  The authors used Claude (Anthropic) to draft and edit parts of the
		text, to write and check parts of the analysis code, and they take full responsibility for the content of this article.
	\end{acknowledgments}
	
	\section*{Data availability}
	The data that support the findings of this article are not publicly available.  The data, and the
	scripts that produce them, are available from the authors upon reasonable request.
	
	\appendix
	
	\section{Quasi-two-dimensional reduction}
	\label{app:q2d}
	
	Let $\Psi(\mathbf x)=\psi(\rr)\chi_0(z)$ with $\chi_0$ the axial ground state of
	Sec.~\ref{sec:3dmodel}.  Inserting this into Eq.~\eqref{eq:E3}, the axial zero-point energy
	$\omega_z/2$ separates, the rotation term acts only on $\psi$, and one obtains
	Eq.~\eqref{eq:functional} with $\beta_2=g_3\int_{\mathbb R}|\chi_0|^4\dd z=g_3/(\sqrt{2\pi}l_z)$,
	unchanged $G_C$, and the transverse-averaged kernel
	\begin{align}
		K_{l_z}(\rr)&=\iint\frac{|\chi_0(z)|^2|\chi_0(z')|^2}{\sqrt{|\rr|^2+(z-z')^2}}\dd z\,\dd z'\nonumber\\
		&=\frac{e^{x}K_0(x)}{\sqrt{2\pi}\,l_z},\qquad x=\frac{|\rr|^2}{4l_z^2},\nonumber\\
		\widehat K_{l_z}(k)&=\frac{2\pi}{k}\,e^{k^2l_z^2/2}\,{\rm erfc}\!\Big(\frac{kl_z}{\sqrt2}\Big)\nonumber\\
		&=\frac{2\pi}{k}\Big[1-\sqrt{\tfrac2\pi}kl_z+\tfrac12k^2l_z^2+O(k^3l_z^3)\Big],
		\label{eq:Keff}
	\end{align}
	with $K_0$ the modified Bessel function and $k=|\kk|$ the in-plane wave number.  The closed form
	follows from $\int_{\mathbb R}e^{-at^2}(t^2+r^2)^{-1/2}\dd t=e^{ar^2/2}K_0(ar^2/2)$, since $z-z'$ is
	Gaussian with variance $l_z^2$.  For $|\rr|\gg l_z$, $K_{l_z}\to1/|\rr|$; at the origin it diverges
	only logarithmically, and $K_{l_z}(\rr)<1/|\rr|$ everywhere.  The term linear in $kl_z$ is the
	contact shift of Eq.~\eqref{eq:bshift}, and the quadratic term gives $c_\eta$ of
	Eq.~\eqref{eq:ceta}.  The ansatz is exact on ${\rm LLL}\otimes\chi_0$
	(Proposition~\ref{prop:lllchi}); for a general state it is a variational upper bound, and the
	reduction requires $\omega_z\gg|\mu|$, i.e.\ $\theta\ll1$, and $l_z\ll R$, i.e.\ $\eta\ll1$.
	Section~\ref{sec:dimred} treats the regime where these conditions fail.
	
	\section{Numerical methods}
	\label{app:numerics}
	
	We minimize the full functional~\eqref{eq:functional} at $\Omega=1$, without LLL projection,
	using a normalized Sobolev-gradient method with an Armijo line
	search~\cite{BaoDu2004,BaoWang2006,BaoCai2013}.  Every accepted step decreases the full rotating-frame
	energy.  The potential $\Phi[n]$ is an isolated free-space convolution computed by zero padding
	and a cell-averaged singular kernel, with no neutralizing background.  The domain is the square
	$[-L,L)^2$ with $N^2$ grid points and spacing $\Delta x=2L/N$.
	
	The branch catalog contains $44$ continuation runs at $\beta_2=100$ and $400$ over
	$0.03\le\gamma\le2$, i.e.\ $0.09\le\Lambda\le1600$, on $N=512$ grids with $L$ from $50$ (most
	extended state) to $6$ (compact states).  Lattice-seeded and compact-seeded branches are
	followed through the exchange window.  We monitor the normalized residual
	$\mathcal R=\|(\mathcal H[\psi]-\mu)\psi\|_2/\max(1,|\mu|)$, where
	$\mathcal H[\psi]\psi=\delta E_1/\delta\psi^*$ and $\mu=\intR\psi^*\mathcal H[\psi]\psi\,\dd\rr$.
	Analytic checks pass with relative errors $1.59\times10^{-4}$ (Gaussian gravitational energy)
	and $3.12\times10^{-4}$ (potential at the origin), and LLL identities hold to
	$1.4\times10^{-11}$.  All compact states, and the lattice-seeded states with $\gamma\ge0.11$
	($\beta_2=100$) or $\gamma\ge0.09$ ($\beta_2=400$), reach $\mathcal R\le10^{-3}$.  The
	ten strong-coupling states, $\gamma=1$--$2$, were recomputed on boxes $L=3/\gamma$ with
	$N=512$ and $768$ and the tighter gate $\mathcal R\le10^{-5}$ (see below).  The
	eight lattice-seeded states at smaller $\gamma$ stop at
	$1.3\times10^{-3}\le\mathcal R\le5.7\times10^{-2}$.  Since every normalized iterate provides a
	variational upper bound on the exact minimum energy, these states are used only for energy
	bounds and are excluded from claims concerning converged density profiles or local vortex
	structure.  Neither continuation nor a small
	residual certifies a global minimum, as the pair of vortices at $(100,0.15)$ shows (Sec.~\ref{sec:exchangeresults}).
	
	The states of Table~\ref{tab:nv} come from a second implementation of the same functional, with a kinetic-plus-trap preconditioner and conjugate-gradient directions, on grids with
	$\Delta x=0.03$--$0.17$ and $L=5.2$--$12$.  Each run starts from the TF density with vortices imprinted on triangular arrays or at random positions: $16$ starts at $\gamma=0.10$ and $\beta_2\le1600$, $4$ at $(6400,0.10)$,
	$8$ at $\gamma=0.05$ and $\beta_2\le1600$, $3$ at $(6400,0.05)$.  At $\gamma=0.10$ and $\beta_2\le1600$ at least $8$ of the $16$ starts reach the lowest energy to $10^{-5}$; at $(6400,0.10)$ the states with four and five vortices differ by only $0.004$ in energy.  At $(100,0.05)$ and $(400,0.05)$ the energies
	agree with those of Sec.~\ref{sec:lllresults} to a relative $10^{-4}$.  The residuals of the listed states are at most $1.4\times10^{-5}$.  The scans near $\gamma_c$ at $\beta_2=25$ and $1600$ use the same code.
	
	The slow relaxation of the vortex-rich states has two causes.  The preconditioner
	$(1+\frac12|\kk|^2)^{-1}$ is matched to the kinetic energy, whereas at $\Omega=1$ the relevant
	operator is $K_A$, whose trap part $\frac12r^2$ reaches $L^2/2\sim10^3$ on the box and is
	canceled only within the LLL; and the positions of $O(10^2)$ vortices form a family of soft
	modes~\cite{AntoineLevittTang2017}.  A third limitation affects the largest clouds: in the
	symmetric gauge an LLL state at radius $r$ carries a phase gradient $|\nabla S|\simeq r$, so the
	grid must satisfy $\pi/\Delta x>R$.  At $\gamma=0.03$ the cloud extends to $R\simeq17$, whereas the
	production grid ($L=50$, $N=512$) has $\pi/\Delta x=16$; the GPE states there are under-resolved
	and are not used quantitatively.  In this regime we therefore also minimize the energy
	variationally within the LLL, where only the density enters and the phase need not be resolved.
	Every LLL state with a polynomial prefactor has the
	form $\psi(\rr)=C\,e^{-|\zeta|^2/2}\prod_{j=1}^{N_z}(\zeta-\zeta_j)$, with $\zeta=x+iy$, so with
	$K_A=1$ its binding energy $E^{\rm LLL}_{\rm bind}=\frac{\beta_2}{2}\intR n^2\dd\rr-
	\frac{G_C}{2}\Dens[n]$ is a smooth function of the $2N_z$ zero coordinates.  We minimize it by
	L-BFGS with analytic gradients, starting from triangular arrangements of density $1/\pi$ with
	$N_z\simeq(R^{\rm TF}_{\rm edge})^2=(0.4384\,b_A/\gamma)^2$ zeros, the number that fills the TF
	disk with $b=b_A$ at density $1/\pi$; zeros beyond the bulk shape the envelope.  Since LLL states
	are admissible, $1+E^{\rm LLL}_{\rm bind}$ is an upper bound on $\inf E_1$.  The minimization is
	local: it does not certify the global minimum over all LLL states, and we control it by
	restarting from different initial arrangements and zero numbers.
	
	For the nonrotating compact branch we also use an independent radial solver.  A real, radially
	symmetric state has $\langle L_z\rangle=0$, so its energy is a one-dimensional functional.  We
	discretize it on a cell-centered radial grid, evaluate $\Phi[n]$ with the angle-averaged kernel
	$\int_0^{2\pi}|\rr-\rr'|^{-1}\dd\varphi=4K(q)/(r+r')$, $q=4rr'/(r+r')^2$, with $\varphi$ the angle between $\rr$ and $\rr'$ and $K$ the complete
	elliptic integral of the first kind as a function of its parameter (the squared modulus), and relax with a backward-Euler gradient flow
	\cite{BaoDu2004} to $\mathcal R<10^{-11}$.  Grids with about $10$ and $20$ points per central
	healing length give energies that agree to $2\times10^{-6}$, and Richardson extrapolation removes
	the remaining $O(\Delta r^2)$ error.
	
	The same discretization gives the axisymmetric states $\psi=\sqrt{n(r)}\,e^{im\varphi}$ of Sec.~\ref{sec:exchangeresults} with the trap at $\Omega=1$:
	the one-body energy density becomes $\frac12(\partial_r\sqrt n)^2+\frac12(m/r-r)^2n$, $m=0,1,2,3$.  We solve the stationary equation together with the
	normalization by Newton's method, started from a short gradient flow, to $\mathcal R<10^{-11}$ on $700$ and $1400$ cells over $r<7$; the
	energies on the two grids differ by at most $3\times10^{-5}$.  For Fig.~\ref{fig:exchange}(a) the domain is at least $10\%$ larger than the droplet, with $900$--$2800$ cells, and the values of $\gamma_c$ on two
	grids agree to $10^{-5}$.  The lattice states of Lemma~\ref{lem:recovery} are evaluated on Cartesian grids of spacing at most $0.1$ by projection onto the orbitals $\varphi_\ell$.  For the frozen-axis states of Table~\ref{tab:lambdac} the
	kernel is averaged over the Gaussian distribution of $z-z'$ with $80$ quadrature points on $700$ cells.
	
	The dimensional statements of Sec.~\ref{sec:dimred} are tested with three further solvers.  The
	axial equation of state $h(\alpha)$ and the mean separation $\bar d(\alpha)$ are computed from
	the one-dimensional problem~\eqref{eq:halpha} (Appendix~\ref{app:axial}).  The reduced
	functional~\eqref{eq:reduced} and the saturated-sheet problem~\eqref{eq:e32def} are minimized with
	the radial discretization above, with the angle-averaged kernel integrated over each cell after
	the logarithmic singularity has been removed analytically, on $400$, $800$, and $1600$ cells; an
	independent Hankel-transform solver checks the planar problem and gives the constant $c_\eta$ of
	Eq.~\eqref{eq:ceta} (Appendix~\ref{app:solver}).  The axisymmetric solver of
	Appendix~\ref{app:axisym} keeps the full axial structure and the exact
	three-dimensional Newton kernel; it treats the in-plane motion in the TF approximation.
	Equation~\eqref{eq:axisymE} also gives the scaled energy with the in-plane kinetic energy
	$\frac{1}{2\beta_2}\int|\nabla_{\mathbf s}\phi|^2$ and the in-plane trap restored; we evaluate that
	form with
	the Cartesian solver of Appendix~\ref{app:cartesian}.
	
	\emph{Resolution.}  The crossover test state $(\beta_2,\gamma)=(100,0.13)$ is stable from $N=384$ to
	$640$: $R_{90}$
	changes by $2.4\times10^{-4}$ relative to $N=512$ and $\langle L_z\rangle$, measured about the trap axis, by less than
	$2.9\times10^{-4}$.  The vortex test state $(400,0.05)$ changes by $0.62\%$ in radius and $1.26\%$
	in angular momentum; $(100,0.03)$ changes by $3$--$4.5\%$ in radius, consistent with its
	residual.
	
	On the production boxes ($L=6$, $N=512$) the compact radii at $\gamma=2$ span only $7.6$--$8.1$
	grid intervals.  We therefore recomputed all ten strong-coupling states on boxes $L=3/\gamma$,
	which place $R_{90}$ on $30$--$33$ ($N=512$) and $46$--$49$ ($N=768$) grid intervals at every
	$\gamma$; the free-space kernel makes the smaller box exact for the attraction, and the trap
	energy outside $L$ is negligible.  Between $N=512$ and $768$ the binding energies agree to
	$9\times10^{-5}$ and the virial residual is below $1.1\times10^{-4}$.  Relative to the production
	values, $E_{\rm bind}$ changes by at most $0.23\%$ and $R_{90}$ by at most $1.4\%$, the largest
	changes occurring at $\gamma=2$; the production radii scatter about the exact self-similar value
	[Fig.~\ref{fig:strongscaling}(a)].  All strong-coupling numbers of
	Sec.~\ref{sec:strong} are from the resolved runs.
	
	\section{TF solver and fractional form}
	\label{app:solver}
	
	We solve Eq.~\eqref{eq:e0def} by the damped iteration
	$f\leftarrow\frac12f+\frac12[\mu+\Phi[f]]_+$, with $\mu$ fixed by $\intR f\,\dd\mathbf s=1$
	through bisection and $\Phi[f]$ evaluated with a zero-padded, cell-averaged kernel.  The energy
	is converged to $10^{-5}$ between $512^2$ and $2048^2$ grids, and the virial identity
	\eqref{eq:virial} holds to $3\times10^{-6}$.  The edge slope $s_e$ in
	Table~\ref{tab:constants} is extrapolated from fits over shrinking distances to the edge; fits
	of the radial solution with $d$, $d^{3/2}$, and $d^2$ terms, $d$ the distance to the edge, give
	$s_e=8.1\pm0.2$.  The radial discretization of Appendix~\ref{app:numerics} gives
	$e_0=1.2658271$ after Richardson extrapolation, $\gamma_bR_{90}=0.34613$,
	$\gamma_bR_{\rm edge}=0.4384$, and $\langle s^2\rangle_f=0.05626$.  An independent check uses the
	Hankel transform: $\Phi[f](s)=2\pi\int_0^\infty\hat f(k)J_0(ks)\,\dd k$ with
	$\hat f(k)=2\pi\int_0^\infty f(s)J_0(ks)s\,\dd s$, $3000$ radial points on $s<0.6$ and $4\times10^4$
	wave numbers up to $k=4000$.  It gives $e_0=1.265827$, $\intR f^3\dd\mathbf s=7.5356$,
	$\langle s^2\rangle_f=0.05626$, $f(0)=4.1647$, and $\int_0^\infty k^2|\hat f(k)|^2\dd k=77.14$, the last
	value unchanged to four digits when the cutoff is halved, which fixes $c_\eta=15.24$ in
	Eq.~\eqref{eq:ceta}.
	
	\emph{Residual trap.}  Adding $\kappa_\Omega s^2$ to the functional gives
	$f=(\mu+\Phi[f]-\kappa_\Omega s^2)_+$.  The radius ratio $R_{90}(\kappa_\Omega)/R_{90}(0)$ is
	$0.960$, $0.867$, $0.804$, and $0.731$ at $\kappa_\Omega=1$, $5$, $10$, and $20$, and the trap
	energy is $4\%$, $17\%$, $31\%$, and $55\%$ of the interaction energy.
	
	\emph{Half Laplacian and its Green function.}  For $0<s<1$ the fractional Laplacian on $\Rtwo$
	is the principal-value integral~\cite{DiNezza2012,Bucur2016}
	\begin{align}
		(-\nabla^2)^sg(\mathbf s)&=C_{2,s}\,\mathrm{P.V.}\!\intR\frac{g(\mathbf s)-g(\mathbf s')}
		{|\mathbf s-\mathbf s'|^{2+2s}}\,\dd\mathbf s',\label{eq:fraclap}\\
		C_{2,s}&=\frac{4^s\Gamma(1+s)}{\pi|\Gamma(-s)|},\nonumber
	\end{align}
	equivalently the Fourier multiplier $|\kk|^{2s}$; for $s=\frac12$, $C_{2,1/2}=1/(2\pi)$.  Its
	fundamental solution is the Riesz kernel
	$\Gamma(1-s)\,[4^s\pi\,\Gamma(s)]^{-1}|\mathbf s|^{2s-2}$, and Ref.~\cite{Bucur2016} gives the
	corresponding Green function of the ball.  For $s=\frac12$ the kernel is $1/(2\pi|\mathbf s|)$,
	i.e.\ $(-\nabla^2)^{1/2}|\mathbf s|^{-1}=2\pi\delta(\mathbf s)$, which is
	Eq.~\eqref{eq:halflap}; in Fourier space it is the statement that the transform of
	$1/|\mathbf s|$ is $2\pi/|\kk|$.  In the original variables, with
	$v=(\mu+G_C\Phi[n])/(\beta_2b)$, the Karush--Kuhn--Tucker conditions of Lemma~\ref{lem:virial}
	become the free-boundary problem $(-\nabla^2)^{1/2}v=2\pi\gamma_bv_+$, $n=v_+$, related to
	fractional obstacle problems~\cite{CaffarelliSalsaSilvestre2008}; its uniqueness is
	Lemma~\ref{lem:unique}.
	
	\emph{Local reduction.}  Applying $(-\nabla^2)^{1/2}$ to Eq.~\eqref{eq:halflap} gives
	$-\nabla^2\Phi=2\pi(-\nabla^2)^{1/2}f$ on $\Rtwo$.  Write $w=\mu+\Phi[f]$, so that $f=w_+$ and
	$w=w_+-w_-$.  On the support $\mathcal S=\{w>0\}$ one has $w_-=0$, and Eq.~\eqref{eq:fraclap} gives
	$(-\nabla^2)^{1/2}w_-(\mathbf s)=-\frac1{2\pi}\int_{\Rtwo\setminus\mathcal S}w_-(\mathbf s')\,
	|\mathbf s-\mathbf s'|^{-3}\dd\mathbf s'$.  Hence, exactly,
	\begin{align}
		-\nabla^2w-(2\pi)^2w&=-\sigma\qquad(\mathbf s\in\mathcal S),\label{eq:localred}\\
		\sigma(\mathbf s)&=\int_{\Rtwo\setminus\mathcal S}\frac{|w(\mathbf s')|}{|\mathbf s-\mathbf s'|^3}\,
		\dd\mathbf s'.\nonumber
	\end{align}
	With $u=\Phi/c$ and lengths rescaled by $2\pi$, this reads $-\nabla^2u-u=-1-\sigma/[(2\pi)^2c]$.
	Dropping $\sigma$ would give the local equation $-\nabla^2u-u=-1$, whose regular solution
	vanishing at the edge is $f\propto J_0(2\pi s)$ with $R_{\rm edge}=j_{0,1}/(2\pi)=0.3827$.  But
	$\sigma>0$ everywhere on $\mathcal S$, because $w\to\mu<0$ at infinity, and it is not small:
	for the exact profile the ratio $-\nabla^2f/[(2\pi)^2f]$ over the inner $80\%$ of the support
	has mean $0.69$ and lies between $0.33$ and $0.88$ (5th to 95th percentile), instead of being $1$.
	The truncated Bessel profile gives
	$\frac12\intR f^2\dd\mathbf s-\frac12\Dens[f]=-1.2489$, above both $-e_0=-1.2658$ and the
	parabola, with an edge radius $13\%$ smaller than $R_{\rm edge}=0.4384$.  A two-parameter
	family $f\propto[J_0(ks)-J_0(kR)]_+$ does better, $-1.2653$ at $k=5.64$ and $R=0.426$, within
	$0.04\%$ of $-e_0$; it is a convenient approximate closed form, with $k$ shifted from $2\pi$ by
	the source $\sigma$.
	
	\section{Constants in Estimate~\ref{est:upper}}
	\label{app:constants}
	
	We evaluate $E_1[\psi_\delta]$ for $\psi_\delta(\rr)=\gamma f_\delta(\gamma\rr)^{1/2}$, with
	$\mathbf s=\gamma\rr$ and $\intR f_\delta\,\dd\mathbf s=1$.
	
	\paragraph{Magnetic-kinetic energy.}  $\psi_\delta$ is real, so $\langle L_z\rangle=0$ and, by
	Eq.~\eqref{eq:KA},
	\begin{align}
		K_A[\psi_\delta]&=\frac12\intR|\nabla\psi_\delta|^2\dd\rr+\frac12\intR r^2\psi_\delta^2\dd\rr
		\nonumber\\
		&=\gamma^2\kappa_\delta+\frac{1}{2\gamma^2}\intR s^2f_\delta\,\dd\mathbf s ,
	\end{align}
	using $\dd\rr=\gamma^{-2}\dd\mathbf s$, $\nabla_{\rr}=\gamma\nabla_{\mathbf s}$, and
	$\psi_\delta^2=\gamma^2f_\delta$.  With $\gamma^2=\Lambda/\beta_2$ and
	$\intR s^2f_\delta\,\dd\mathbf s\to\langle s^2\rangle_f=0.05626$ as $\delta\to0$, the two terms are
	$(\Lambda/\beta_2)\kappa_\delta$ and $0.0281\,\beta_2/\Lambda$.
	
	\paragraph{Interaction energy.}  The same substitution gives
	$\frac{\beta_2}{2}\intR\psi_\delta^4\dd\rr=\beta_2\gamma^2\frac12\intR f_\delta^2\dd\mathbf s$ and
	$\frac{G_C}{2}\Dens[\psi_\delta^2]=G_C\gamma\frac12\Dens[f_\delta]$; since
	$\beta_2\gamma^2=G_C\gamma=\Lambda$, the sum is
	$\Lambda[\frac12\intR f_\delta^2\dd\mathbf s-\frac12\Dens[f_\delta]]=-e_0\Lambda+O(\Lambda\delta^3)$.
	The smoothing changes $f$ by $O(s_e\delta)$ on a band of width $O(\delta)$ at the edge.  Since $f$
	is stationary for Eq.~\eqref{eq:e0def} and the Karush--Kuhn--Tucker multiplier vanishes linearly
	at the edge, the first-order change is $O(\delta^3)$ per unit length of the edge, and so is the
	second-order change $\frac12\intR(\Delta f)^2\dd\mathbf s$.
	
	\paragraph{Logarithm.}  Near the edge, $f(\mathbf s)\simeq s_e\,u$ with
	$u=\gamma R_{\rm edge}-s$, so $|\nabla\sqrt f|^2=s_e/(4u)$ and
	\begin{equation}
		\kappa_\delta\simeq\frac12\,2\pi\gamma R_{\rm edge}\int_\delta\frac{s_e}{4u}\,\dd u
		=\frac{\pi\gamma R_{\rm edge}s_e}{4}\ln\frac1\delta+O(1),
	\end{equation}
	which gives $a=\pi\times0.4384\times8.1/4=2.8$, in agreement with the growth of the discrete
	$\kappa$ by $1.94$ per halving of the grid spacing ($1.94/\ln2=2.8$).  In the scaled units the
	kinetic term carries the factor $1/\beta_2$, and near the edge the TF potential is linear with
	slope $s_e$.  Balancing $\frac{1}{2\beta_2}\delta^{-2}$ against $s_e\delta$ gives the
	boundary-layer width $\delta=(2\beta_2s_e)^{-1/3}$~\cite{LundhPethickSmith1997,FetterFeder1998},
	which has the scaling $\delta\propto\beta_2^{-1/3}$ that minimizes
	$(\Lambda/\beta_2)\,a\ln(1/\delta)+O(\Lambda\delta^3)$.  Hence
	$\ln(1/\delta)=\frac13\ln\beta_2+\frac13\ln(2s_e)$.
	
	\paragraph{Relative error.}  Collecting terms,
	$E_1[\psi_\delta]-1=-e_0\Lambda+\frac{\Lambda}{\beta_2}(\frac a3\ln\beta_2+O(1))
	+0.0281\frac{\beta_2}{\Lambda}-1$.  Dividing by $-e_0\Lambda$ and using
	$\tau=\beta_2/\Lambda^2$ gives Eq.~\eqref{eq:error} with $a/(3e_0)=2.79/3.797=0.73$,
	$0.0281/e_0=0.0222$, and $1/e_0=0.790$.
	
	\section{Lower bound for the ring self-energy}
	\label{app:ring}
	
	Let $n_\ell=|\varphi_\ell|^2$.  Since $n_\ell$ is radial and $\widehat{|\rr|^{-1}}=2\pi/k$,
	$\Dens[n_\ell]=\int_0^\infty|\hat n_\ell(k)|^2\dd k$ with
	$\hat n_\ell(k)=\intR n_\ell(\rr)J_0(kr)\dd\rr=\mathbb E[J_0(k\rho)]$, where the radius
	$\rho$ is distributed with density $2\pi r\,n_\ell(r)$; $\rho^2$ is Gamma-distributed with mean
	and variance $\ell+1$, so $\mathbb E|\rho-\sqrt\ell|\le C$ uniformly in $\ell$.  Since
	$|J_0'|=|J_1|\le1$, $|\hat n_\ell(k)-J_0(k\sqrt\ell)|\le Ck$.  Hence, for any $K>0$,
	\begin{align}
		\Dens[n_\ell]&\ge\int_0^K\big[J_0(k\sqrt\ell)^2-2Ck|J_0(k\sqrt\ell)|\big]\dd k\nonumber\\
		&\ge\frac{1}{\sqrt\ell}\int_0^{K\sqrt\ell}J_0(x)^2\dd x-C'K^{3/2}\ell^{-1/4},
	\end{align}
	using $|J_0(x)|\le Cx^{-1/2}$.  As $X\to\infty$, $\int_0^XJ_0(x)^2\dd x=\pi^{-1}\ln X+O(1)$.
	Choosing $K=\ell^{-1/6}$ makes the error $O(\ell^{-1/2})$ and gives
	$\Dens[n_\ell]\ge(\frac13\ln\ell-C'')/(\pi\sqrt\ell)$, which is Eq.~\eqref{eq:ring}.
	
	\section{Axial equation of state}
	\label{app:axial}
	
	The one-dimensional problem~\eqref{eq:halpha} is solved by Newton's method on the
	Gross--Pitaevskii equation $-\frac12u''+\frac12\xi^2u+\alpha u^3=\mu_{\rm ax}u$, bordered by the
	normalization, on a uniform grid of spacing $5\times10^{-3}$ over $|\xi|\le40$, with continuation
	in $\alpha$ over $10^{-3}\le\alpha\le10^4$ ($141$ values, residual below $10^{-11}$).  The discrete
	zero-point energy of the grid is subtracted instead of $\frac12$.  The small-$\alpha$ fit gives
	$c_2=0.01096$; at $\alpha=10^4$, $h+\frac12$ and $\mu_{\rm ax}+\frac12$ agree with the axial TF values
	$\frac3{10}(3\alpha/2)^{2/3}$ and $\frac12(3\alpha/2)^{2/3}$ to $2\times10^{-5}$ and $4\times10^{-6}$,
	and the mean separation $\bar d$ is within $1.3\times10^{-5}$ of $\frac{18}{35}(3\alpha/2)^{1/3}$, the
	value for a parabola.  Here $\mu_{\rm ax}$ is the axial chemical potential above the zero point.
	Below the tabulated range $h$ and $\mu_{\rm ax}$ are linear in $\alpha$; above it they are the axial TF values minus $\frac12$, plus the
	difference at the end point, scaled as $\alpha^{-2/3}$.  The
	reduced functional~\eqref{eq:reduced} is minimized with the radial discretization of
	Appendix~\ref{app:numerics}, by the damped iteration
	$f\leftarrow\frac12f+\frac12(\epsilon')^{-1}(\mu+\Phi[f])$, where $\epsilon(f)$ is the local energy
	density of Eq.~\eqref{eq:reduced} and $(\epsilon')^{-1}$ is tabulated; $\epsilon$ is convex, so the
	inverse exists.  For use in Eqs.~\eqref{eq:uncond2} and~\eqref{eq:axial2}, $\mathcal F(\theta,0)=1.0084$, $1.0216$, $1.0452$, $1.0994$, $1.2405$, $1.4256$, $1.6455$, $1.8896$, $2.7014$, and $3.2761$ at
	$\theta=0.02$, $0.05$, $0.1$, $0.2$, $0.4$, $0.6$, $0.8$, $1$, $1.6$, and $2$.  The limits of the axial weight quoted in Sec.~\ref{sec:protect} are averages of the weight of the
	minimizer $u$ of Eq.~\eqref{eq:halpha} outside the Gaussian over the density of these minimizers.
	
	\section{Axisymmetric solver}
	\label{app:axisym}
	
	In the scaled variables $\mathbf s=\gamma\rr$, $\xi=z/l_z$, and $\rho=\gamma^2l_z^{-1}\phi^2$, with
	$\int\phi^2\,2\pi s\,\dd s\,\dd\xi=1$, the energy~\eqref{eq:E3} of a real, nonrotating state
	($\langle L_z\rangle=0$) in units of $\Lambda$, measured from $E_0=1+\omega_z/2$, is
	\begin{align}
		\frac{E_{\rm bind}}{\Lambda}={}&\frac{1}{2\beta_2}\int|\nabla_{\mathbf s}\phi|^2
		+\frac{\tau}{2}\int s^2\phi^2-\frac1\Lambda\nonumber\\
		&+\frac1\theta\int\Big[\tfrac12|\partial_\xi\phi|^2+\tfrac12\xi^2\phi^2\Big]
		-\frac1{2\theta}+\frac{\sqrt{2\pi}}{2}\int\phi^4\nonumber\\
		&-\frac12\iint\frac{\phi^2\phi'^2}{[\,|\mathbf s-\mathbf s'|^2+\eta^2(\xi-\xi')^2]^{1/2}}.
		\label{eq:axisymE}
	\end{align}
	The first line contains the in-plane kinetic energy, the in-plane trap, and the Landau offset; for
	the trap-free compact problem, whose energy per $\Lambda$ is the slope $A_\beta$ of
	Eq.~\eqref{eq:linearfit}, the second and third terms are absent.  The axisymmetric solver drops
	the first line, i.e.\ it keeps the three-dimensional Newton kernel and the full axial structure
	with the TF approximation in the plane, so that $(\theta,\eta)$, or $(\theta,\beta_2)$, are the only
	parameters.  As $\theta\to0$ with the first line kept, the trap-free energy tends
	to the planar value $-A_\beta\Lambda$, e.g.\ $A_\beta/e_0=0.9264$ at $\beta_2=100$.  The potential is the
	angle-integrated kernel $4K(q)/[(s+s')^2+\eta^2\Delta\xi^2]^{1/2}$,
	$q=4ss'/[(s+s')^2+\eta^2\Delta\xi^2]$, averaged over each source cell with Gauss--Legendre
	quadrature ($8\times8$ points within two cells of the target, $2\times2$ elsewhere) after the
	logarithmic singularity $-\frac12\ln[(s-s')^2+\eta^2\Delta\xi^2]$ has been integrated
	analytically in $s'$; the convolution in $\xi$ is done by zero-padded fast Fourier transforms.
	The potential of a three-dimensional Gaussian is reproduced to $6\times10^{-4}$ on a $96\times96$
	grid, independently of $\eta$.  This is a pointwise error of the potential; because the energy is
	stationary, its error is of second order in the density error, and the energy accuracy of
	Table~\ref{tab:axisym} is fixed by the grid comparison at the end of this appendix.
	
	Each column $\phi(s,\cdot)$ evolves by the backward-Euler gradient flow
	\begin{equation}
		\big[1+\Delta t\,(\mathcal A+\sqrt{2\pi}\,\phi_n^2-U_n+\max U_n)\big]\phi_{n+1}^*=\phi_n,
	\end{equation}
	with $\mathcal A=\theta^{-1}(-\frac12\partial_\xi^2+\frac12\xi^2)$ and $U_n$ the potential of
	$\phi_n^2$, followed by global normalization~\cite{BaoDu2004}.  Treating $U$ implicitly, with a
	constant shift for positivity, makes every fixed point an eigenfunction of the same nonlinear
	column operator, so that the column chemical potentials are equal at convergence; a scheme with
	$U$ explicit converges to states whose column potentials differ at first order in $\Delta t$.
	Converged states have column potentials equal to $10^{-7}$ or better over the columns holding
	$99.5\%$ of the mass.  The axial discretization error is $O(h_\xi^2)$ amplified by $1/\theta$, and is
	removed by Richardson extrapolation between $64$ and $128$ axial points at $96$ radial points;
	the discrete zero-point energy replaces $\frac1{2\theta}$.  The boxes adapt to the support.
	Two checks fix the accuracy.  At $\theta=0.1$ and $\eta=10^{-3}$ the solver gives
	$E_{\rm bind}/(-e_0\Lambda)=1.038745$, against $1.038678$ from the reduced
	functional~\eqref{eq:reduced} at the same $(\theta,\eta)$.  For $\theta\to\infty$ the functional
	reduces to the trap-free three-dimensional TF problem, whose minimum is
	$-\pi^{-1/2}(2\pi)^{-1/4}\eta^{-1/2}$ by Fact~\ref{lem:LE}; the solver gives $-0.503961$ and
	$-0.251969$ at $\eta=0.5$ and $2$, against $-0.503959$ and $-0.251979$, with $\mu=2E$ to four
	digits.
	
	\emph{Convergence.}  The values of Table~\ref{tab:axisym} are
	Richardson extrapolated in the axial grid ($64$ and $128$ cells).  Refining the radial grid from
	$96$ to $144$ and $192$ cells, on the same box, changes the entry $(\beta_2,\theta)=(100,1)$ by
	$-9\times10^{-6}$ and $-1\times10^{-7}$, and the entry $(400,0.1)$ by $-2.3\times10^{-5}$ and
	$-8\times10^{-6}$; the radial discretization is negligible.  The axial extrapolation moves the same
	entries by $+2.9\times10^{-4}$ and $+7.4\times10^{-4}$ relative to the $128$-cell values, and is the
	dominant numerical correction.  The Cartesian solver, independent of both discretizations, gives
	$0.7511$ and $0.9571$ for these two entries, lower by $0.16\%$ and $0.05\%$; we take this as the
	accuracy with which the two solvers agree.
	
	\emph{Axial weights.}  The weights outside $\chi_0$ quoted in Secs.~\ref{sec:regimes}
	and~\ref{sec:dimresults} were evaluated on minimizers of the same functional on $200$ radial and $64$
	axial cells, without extrapolation; their energies lie within $0.25\%$ of the extrapolated values of
	this appendix.
	
	\section{Three-dimensional Cartesian solver}
	\label{app:cartesian}
	
	The Cartesian solver minimizes Eq.~\eqref{eq:E3}, or its scaled form~\eqref{eq:axisymE} without
	assuming axial symmetry, in double precision on a single GPU unless stated otherwise, on a uniform
	grid with spectral derivatives.  The Newton potential is a
	free-space convolution with zero padding by a factor two in every direction and the exact cell
	average of $1/|\mathbf x|$ over each grid cell, evaluated in closed form from the antiderivative
	of $1/|\mathbf x|$ over a rectangular box; this handles strongly anisotropic cells,
	$\Delta z\ll\Delta x$, without special treatment of the origin.  The minimization is a
	preconditioned nonlinear conjugate-gradient method on the unit sphere with an Armijo line
	search~\cite{AntoineLevittTang2017}, with the kinetic preconditioner
	$(\sigma+\frac12|\kk|^2)^{-1}$, $\sigma>0$.  Validation: the Newton energy of an anisotropic Gaussian is
	reproduced to a relative error of $6.5\times10^{-4}$ or better, and with the in-plane kinetic
	energy switched off the solver gives $0.7511$ and $0.9571$ for the axisymmetric entries $(100,1)$
	and $(400,0.1)$ of Table~\ref{tab:axisym}, differences of $-0.0012$ and $-0.0005$; all nine TF
	entries of Table~\ref{tab:axisymkin} agree with the axisymmetric solver to $0.03$--$0.17\%$.
	The grids are $128^2\times48$ for the droplets of Table~\ref{tab:axisymkin} and $128^2\times32$, with half-widths $7$ in the plane and $7l_z$ along $z$, for the rotating
	states of Sec.~\ref{sec:exchangeshift}.  For the rotating states the iteration stops at a residual
	$\|H\psi-\mu\psi\|$ of $10^{-8}$,
	after $3\times10^4$ iterations, or after $1500\,$s; the states at $\omega_z\le50$ end at $4\times10^{-6}$
	or less, and the lattice-seeded states at $\omega_z=200$, which we do not use, at $10^{-2}$--$7\times10^{-2}$.  Changing the grid
	to $160^2\times40$ at $(\omega_z,\Lambda)=(20,3.6)$ moves the energies by $2$--$3\times10^{-3}$ and the
	vortex--compact difference by $5\times10^{-4}$, i.e.\ $\Lambda_c$ by $0.004$.  At $\Lambda=3.8$ the lattice
	seed relaxes into the compact droplet for $\omega_z=20$ and $50$.
	
	The states of Table~\ref{tab:corollary} at $\beta_2=100$ were computed on grids of $224^2\times24$
	($\Lambda=0.25$) and $128^2\times24$ ($\Lambda=1$), with in-plane half-widths $17.2$ and $12.1$ and
	axial half-width $6l_z$, from LLL-lattice and compact seeds, and checked on $288^2\times36$ and
	$160^2\times36$ grids.  They use the same Polak--Ribi\`ere$^+$ conjugate-gradient iteration with an
	Armijo line search (quadratic interpolation), restarted every $200$ iterations and renormalized
	after each step, with a block preconditioner: on the Landau-level blocks ${\rm LL}_j\otimes\chi_k$
	($j\le2$, $k\le4$)
	it multiplies by $(s_0+2j+\omega_zk)^{-1}$, with $s_0=2e_0\Lambda/b_A$ ($0.546$ at $\Lambda=0.25$ and
	$2.183$ at $\Lambda=1$), and on the complement $Q=1-P$ of their joint projection $P$ it acts as
	$Q(\sigma+\frac12|\kk|^2)^{-1}Q$ with $\sigma=1$.  The LLL product state that defines $b'$ is
	minimized over its LLL coefficients by L-BFGS with a strong-Wolfe line search.  Iterations stopped
	when the residual fell below $10^{-6}$, when it stagnated at round-off, or after $600\,$s; the
	compact-seeded runs ended on the time limit except at $(\Lambda,\omega_z)=(1,5)$, with residuals of
	$1.4\times10^{-5}$--$5\times10^{-3}$.  On the finer grids the weights of the LLL-seeded states change in the third digit or less.  At $(\Lambda,\omega_z)=(1,20)$ the
	LLL-seeded run ended at $E_{\rm bind}=-1.0383$ with a residual below $10^{-6}$, higher than the compact-seeded state,
	$-1.0401$, and a further search from $20$ LLL starts with $13$--$39$ zeros,
	of which $16$ reached the same LLL minimum, gave $-1.0391$ after GPE relaxation to a residual of $7\times10^{-4}$.  The three energies lie within $0.2\%$ of each other
	and the weights outside ${\rm LLL}\otimes\chi_0$ within $2\%$, so which of them is lowest does not affect Table~\ref{tab:corollary}.  The weights $w_0$ and $w_{\rm ax}$ are the
	squared norms of the projections onto ${\rm LLL}\otimes\chi_0$ and onto $\chi_0$, and $b'$ is
	evaluated on the LLL product state of Corollary~\ref{cor:weight}.  The states at $\beta_2=400$ were
	computed with a CPU implementation of the same algorithm restricted to states even in $z$, a
	symmetry that the seeds have and the iteration preserves, on a $224^2\times24$ grid of half-widths
	$17.2$ and $6l_z$, from the LLL seed.  For the LLL-seeded case $(\beta_2,\Lambda,\omega_z)=(100,1,5)$ it
	reproduces $E_{\rm bind}=-0.97871$, $1-w_0=4.27\times10^{-3}$, and the Landau part
	$1.22\times10^{-3}$ of the original runs in all digits given.  These runs were stopped after
	$1100\,$s at residuals of $1$--$2\times10^{-4}$, when $E_{\rm bind}$ changed by about $10^{-6}$ over
	the last
	few hundred iterations.  Two of them were repeated.  The LLL product state was minimized from eight arrangements with $95$--$116$ zeros at $\omega_z=20$, all of which gave the same energy to $10^{-9}$, and from three at $\omega_z=2.5$, whose energies
	lie within $1.2\times10^{-5}$; the lowest was used.  The GPE state was then interpolated to a $288^2\times32$ grid in the same box and relaxed further, to residuals of
	$1\times10^{-5}$ and $1\times10^{-4}$.  This changes $E_{\rm bind}$ by $-2.8\times10^{-4}$ and $-5.6\times10^{-4}$, and $1-w_0$ from
	$1.9005$ to $1.9023\times10^{-3}$ and from $18.658$ to $18.672\times10^{-3}$, respectively.
	
	The axisymmetric seeds $\varphi_1\otimes\chi_0$ and $\varphi_0\otimes\chi_0$ of Sec.~\ref{sec:exchangeshift} were relaxed with this CPU
	implementation, at $\beta_2=100$ on $128^2\times32$ grids of half-widths $7$ and $6l_z$ and at $\beta_2=400$ on $128^2\times28$ grids of
	half-widths $6$ and $6l_z$.  The iteration stops at a residual of $10^{-5}$ or at round-off; the final residuals are below $2\times10^{-5}$ except
	for one state, at $(\beta_2,\Lambda,\omega_z)=(400,9.5,50)$, with $2\times10^{-4}$.  At $(\beta_2,\Lambda,\omega_z)=(400,9,20)$ a $160^2\times32$ grid changes the
	vortex--compact difference from $+0.0006$ to $+0.0010$, which moves $\Lambda_c$ by $0.005$.  The searches for
	lower states at $(\beta_2,\Lambda,\omega_z)=(100,3.6,20)$ and $(400,9,20)$ used $96^2\times24$ grids of half-widths $9.7$ and $7$ in the plane and $6l_z$, and the search at $(100,1,20)$
	the grid of Table~\ref{tab:corollary}; energies are compared only between runs on the same grid.  At $(100,3.6,20)$ the LLL minimization from six starts with $4$--$18$ zeros always ended in the single vortex.  Of
	seven GPE seeds with one to seven vortices two converged to the single vortex; the other five were stopped by the time limit at higher
	energies.
	
	The states at rest of Table~\ref{tab:control} were computed with the same CPU implementation, with
	$K_A$ replaced by the kinetic plus the trap energy, which it equals for a real state, and with the
	kinetic preconditioner, from Gaussian seeds, on $96^2\times24$ grids of half-widths $8$ in the plane
	($7$ for the last two rows) and $6l_z$ along $z$.  Residuals are below $10^{-6}$, and $1.1\times10^{-5}$ at
	$\omega_z=50$.  Next to the exchange they reproduce the weights outside $\chi_0$ of the compact states of
	Sec.~\ref{sec:exchangeshift} to all digits given and their energies to $3\times10^{-3}$.  The free droplets were computed in the same way without the in-plane trap, on
	$96^2\times24$ grids of half-widths $8.0$ ($\gamma=0.1$) and $14.5$ ($\gamma=0.05$), on $112^2\times24$ for the last two rows, and on $128^2\times24$ with half-width $27.5$ at $\beta_2=1600$, to residuals below $10^{-6}$.  Enlarging the box by $30\%$ and
	refining the grid to $144^2\times32$ changes the axial weight by less than $0.7\%$ in the four cases tested.
	
	A third implementation, with four or five even Hermite functions along $z$ and a Fourier grid in the plane, shares no code with the other two.  It reproduces the weights outside ${\rm LLL}\otimes\chi_0$ of
	six of the nine rows of Table~\ref{tab:corollary} to within $3\%$, those outside $\chi_0$ of the gas at rest and of the free droplet at $(\beta_2,\Lambda)=(100,1)$ and $\omega_z=2.5$ and $20$ to within $2\%$, and four of the values of $\Lambda_c$ in Table~\ref{tab:lambdac} to within
	$0.3\%$.  The states at $\Omega=0.99$ of Sec.~\ref{sec:experiment} were computed with it on grids of spacing $0.21$, from lattice-seeded solutions of the planar problem, to residuals of at most $4\times10^{-4}$.
	
	\bibliography{selfgrav_droplet_PRA_v26}
	
\end{document}